\documentclass[longauth]{aa}  
\pdfoutput=1

\usepackage{graphicx}
\usepackage{txfonts}

\usepackage{pdflscape}
\usepackage{verbatim}
\usepackage{xspace}
\usepackage{adjustbox}
\usepackage{booktabs}

\usepackage{natbib,twoopt}
\usepackage{amsmath} \usepackage[breaklinks=true]{hyperref} \bibpunct{(}{)}{;}{a}{}{,} \makeatletter
\newcommandtwoopt{\citeads}[3][][]{\href{http://adsabs.harvard.edu/abs/#3}{\def\hyper@linkstart##1##2{}\let\hyper@linkend\@empty\citealp[#1][#2]{#3}}}
\newcommandtwoopt{\citepads}[3][][]{\href{http://adsabs.harvard.edu/abs/#3}{\def\hyper@linkstart##1##2{}\let\hyper@linkend\@empty\citep[#1][#2]{#3}}}
\newcommandtwoopt{\citetads}[3][][]{\href{http://adsabs.harvard.edu/abs/#3}{\def\hyper@linkstart##1##2{}\let\hyper@linkend\@empty\citet[#1][#2]{#3}}}
\newcommandtwoopt{\citeyearads}[3][][]{\href{http://adsabs.harvard.edu/abs/#3}
{\def\hyper@linkstart##1##2{}\let\hyper@linkend\@empty\citeyear[#1][#2]{#3}}}
\makeatother

\usepackage{color}
\definecolor{mygreen}{RGB}{0,128,0}

\hypersetup{colorlinks=true,linkcolor=blue,citecolor=blue,urlcolor=blue}

\usepackage{etoolbox}

\newcommand{\gacs}[1]{{\footnotesize\texttt{#1}}}
\renewcommand{\degr}{\ensuremath{^\circ}}

\newcommand{\muasyr}{\ensuremath{\,\mu\text{as\,yr}^{-1}}}

\newcommand{\mssquared}{\ensuremath{\,\mathrm{m\,s^{-2}}}}

\newcommand{\Myr}{\,\text{Myr}}

\newcommand{\gaia}{\textit{Gaia}\xspace}

\newcommand{\gcrf}{\textit{Gaia}-CRF}

\newcommand{\gdr}[1]{{\gaia~DR#1}}
\newcommand{\gedr}[1]{{\gaia~EDR#1}}

\let\ve=\vec

\providecommand{\kms}{{\,\mathrm{km\,s^{-1}}}}
\providecommand{\kmsMyr}{\kms\Myr^{-1}}

\usepackage{wasysym}

\newcommand{\orcit}[1]{\protect\href{https://orcid.org/#1}{\protect\includegraphics[width=8pt]{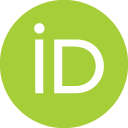}}}

\makeatletter
\ifaa@referee

\else

\fi
\makeatother

\begin{document}

   \title{\textit{Gaia} Data Release 4}
   \subtitle{Global patterns in the quasar proper motions}

\author{
{\it Gaia} Collaboration
\and S.A.~Klioner\orcit{0000-0003-4682-7831}\inst{\ref{inst:0001}}
\and E.~Gerlach\orcit{0000-0002-9533-2168}\inst{\ref{inst:0001}}
\and L.~Lindegren\orcit{0000-0002-5443-3026}\inst{\ref{inst:0003}}
\and F.~Mignard\orcit{0000-0002-9525-6505}\inst{\ref{inst:0004}}
\and R.~Geyer\orcit{0000-0001-6967-8707}\inst{\ref{inst:0001}}
\and U.~Bastian\orcit{0000-0002-8667-1715}\inst{\ref{inst:0006}}
\and J.~Meichsner\orcit{0000-0002-9900-7864}\inst{\ref{inst:0001}}
\and H.~Steidelm\"{u}ller\inst{\ref{inst:0001}}
\and I.~Dolgakov\orcit{0009-0009-8144-3789}\inst{\ref{inst:0001}}
\and J.~Hern\'{a}ndez\orcit{0000-0002-0361-4994}\inst{\ref{inst:0010}}
\and D.~Teyssier\orcit{0000-0002-6261-5292}\inst{\ref{inst:0010},\ref{inst:0012}}
\and A.~Bombrun\inst{\ref{inst:0013}}
\and C.~Crowley\orcit{0000-0002-9391-9360}\inst{\ref{inst:0014}}
\and M.~Ramos-Lerate\orcit{0009-0005-4677-8031}\inst{\ref{inst:0012}}
\and J.~Casta\~{n}eda\orcit{0000-0001-7820-946X}\inst{\ref{inst:0016},\ref{inst:0017},\ref{inst:0018}}
\and M.~Davidson\orcit{0000-0001-9271-4411}\inst{\ref{inst:0019}}
\and N.~Rowell\orcit{0000-0003-3809-1895}\inst{\ref{inst:0019}}
\and A.~de Torres\inst{\ref{inst:0014}}
\and A.~Delgado\inst{\ref{inst:0022}}
\and J.~Sahlmann\orcit{0000-0001-9525-3673}\inst{\ref{inst:0010}}
\and D.~Hobbs\orcit{0000-0002-2696-1366}\inst{\ref{inst:0003}}
\and F.~Torra\orcit{0000-0002-8429-299X}\inst{\ref{inst:0022},\ref{inst:0017},\ref{inst:0018}}
\and M.~Biermann\orcit{0000-0002-5791-9056}\inst{\ref{inst:0006}}
\and U.~Lammers\orcit{0000-0001-8309-3801}\inst{\ref{inst:0010}}
\and I.~Ortiz de Landaluce\orcit{0000-0003-4899-1184}\inst{\ref{inst:0012}}
\and N.~Gaillard\orcit{0009-0007-9914-4109}\inst{\ref{inst:0010},\ref{inst:0032}}
\and A.G.A.~Brown\orcit{0000-0002-7419-9679}\inst{\ref{inst:0033}}
\and A.~Vallenari\orcit{0000-0003-0014-519X}\inst{\ref{inst:0034}}
\and J.H.J.~de Bruijne\orcit{0000-0001-6459-8599}\inst{\ref{inst:0035}}
\and T.~Prusti\orcit{0000-0003-3120-7867}\inst{\ref{inst:0036},\ref{inst:0035}}
\and F.~Arenou\orcit{0000-0003-2837-3899}\inst{\ref{inst:0038},\ref{inst:0039}}
\and C.~Babusiaux\orcit{0000-0002-7631-348X}\inst{\ref{inst:0040}}
\and J.~Bakker\inst{\ref{inst:0010}}
\and A.~Barbier\orcit{0009-0004-0983-931X}\inst{\ref{inst:0042}}
\and O.L.~Creevey\orcit{0000-0003-1853-6631}\inst{\ref{inst:0004}}
\and C.~Ducourant\orcit{0000-0003-4843-8979}\inst{\ref{inst:0044}}
\and D.W.~Evans\orcit{0000-0002-6685-5998}\inst{\ref{inst:0045}}
\and L.~Eyer\orcit{0000-0002-0182-8040}\inst{\ref{inst:0046}}
\and C.~Jordi\orcit{0000-0001-5495-9602}\inst{\ref{inst:0017},\ref{inst:0018},\ref{inst:0049}}
\and X.~Luri\orcit{0000-0001-5428-9397}\inst{\ref{inst:0017},\ref{inst:0051},\ref{inst:0018}}
\and S.~Randich\orcit{0000-0003-2438-0899}\inst{\ref{inst:0053}}
\and P.~Sartoretti\orcit{0000-0002-6574-7565}\inst{\ref{inst:0038},\ref{inst:0039}}
\and R.~Smiljanic\orcit{0000-0003-0942-7855}\inst{\ref{inst:0056}}
\and P.~Tanga\orcit{0000-0002-2718-997X}\inst{\ref{inst:0004},\ref{inst:0053}}
\and N.A.~Walton\orcit{0000-0003-3983-8778}\inst{\ref{inst:0045}}
\and C.~Aerts\orcit{0000-0003-1822-7126}\inst{\ref{inst:0060},\ref{inst:0061},\ref{inst:0062}}
\and C.A.L.~Bailer-Jones\inst{\ref{inst:0062}}
\and M.~Cropper\orcit{0000-0003-4571-9468}\inst{\ref{inst:0064}}
\and R.~Drimmel\orcit{0000-0002-1777-5502}\inst{\ref{inst:0065}}
\and A.~Hutton\inst{\ref{inst:0010}}
\and F.~Jansen\inst{\ref{inst:0067}}
\and D.~Katz\orcit{0000-0001-7986-3164}\inst{\ref{inst:0039}}
\and M.G.~Lattanzi\orcit{0000-0003-0429-7748}\inst{\ref{inst:0065},\ref{inst:0070}}
\and C.~Nicolas\inst{\ref{inst:0042}}
\and C.~Soubiran\orcit{0000-0003-3304-8134}\inst{\ref{inst:0044}}
\and F.~Th\'{e}venin\orcit{0000-0002-5032-2476}\inst{\ref{inst:0004}}
\and F.~van Leeuwen\orcit{0000-0003-1781-4441}\inst{\ref{inst:0045}}
\and R.~Andrae\orcit{0000-0001-8006-6365}\inst{\ref{inst:0062},\ref{inst:0076}}
\and M.~Audard\orcit{0000-0003-4721-034X}\inst{\ref{inst:0046}}
\and R.~Blomme\orcit{0000-0002-2526-346X}\inst{\ref{inst:0078}}
\and F.~De Angeli\orcit{0000-0003-1879-0488}\inst{\ref{inst:0045}}
\and C.~Fabricius\orcit{0000-0003-2639-1372}\inst{\ref{inst:0018},\ref{inst:0017},\ref{inst:0051}}
\and M.~Fouesneau\orcit{0000-0001-9256-5516}\inst{\ref{inst:0062}}
\and Y.~Fr\'{e}mat\orcit{0000-0002-4645-6017}\inst{\ref{inst:0078}}
\and L.~Galluccio\orcit{0000-0002-8541-0476}\inst{\ref{inst:0004},\ref{inst:0086}}
\and A.~Guerrier\orcit{0009-0009-8218-5670}\inst{\ref{inst:0042}}
\and U.~Heiter\orcit{0000-0001-6825-1066}\inst{\ref{inst:0088}}
\and E.~Masana\orcit{0000-0002-4819-329X}\inst{\ref{inst:0018},\ref{inst:0017},\ref{inst:0051}}
\and R.~Messineo\inst{\ref{inst:0092}}
\and K.~Nienartowicz\orcit{0000-0001-5415-0547}\inst{\ref{inst:0093},\ref{inst:0094}}
\and F.~Pailler\orcit{0000-0002-4834-481X}\inst{\ref{inst:0042}}
\and P.~Panuzzo\orcit{0000-0002-0016-8271}\inst{\ref{inst:0038},\ref{inst:0039}}
\and W.~Roux\orcit{0000-0002-7816-1950}\inst{\ref{inst:0042}}
\and G.M.~Seabroke\orcit{0000-0003-4072-9536}\inst{\ref{inst:0064}}
\and R.~Sordo\orcit{0000-0003-4979-0659}\inst{\ref{inst:0034}}
\and G.~Gracia-Abril\orcit{0009-0002-3537-2982}\inst{\ref{inst:0101},\ref{inst:0006}}
\and A.~Mora\inst{\ref{inst:0012}}
\and J.~Portell\orcit{0000-0002-8886-8925}\inst{\ref{inst:0016},\ref{inst:0017},\ref{inst:0018}}
\and M.~Altmann\orcit{0000-0002-0530-0913}\inst{\ref{inst:0006},\ref{inst:0108}}
\and K.~Benson\inst{\ref{inst:0064}}
\and J.~Berthier\orcit{0000-0003-1846-6485}\inst{\ref{inst:0108}}
\and P.W.~Burgess\orcit{0009-0002-6668-4559}\inst{\ref{inst:0045}}
\and D.~Busonero\orcit{0000-0002-3903-7076}\inst{\ref{inst:0065}}
\and G.~Busso\orcit{0000-0003-0937-9849}\inst{\ref{inst:0045}}
\and H.~C\'{a}novas\orcit{0000-0001-7668-8022}\inst{\ref{inst:0012}}
\and J.M.~Carrasco\orcit{0000-0002-3029-5853}\inst{\ref{inst:0051},\ref{inst:0017},\ref{inst:0018}}
\and B.~Carry\orcit{0000-0001-5242-3089}\inst{\ref{inst:0004}}
\and A.~Cellino\orcit{0000-0002-6645-334X}\inst{\ref{inst:0065}}
\and N.~Cheek\inst{\ref{inst:0120}}
\and G.~Clementini\orcit{0000-0001-9206-9723}\inst{\ref{inst:0121}}
\and Y.~Damerdji\orcit{0000-0002-3107-4024}\inst{\ref{inst:0122},\ref{inst:0123},\ref{inst:0124}}
\and P.~de Teodoro\inst{\ref{inst:0010}}
\and L.~Delchambre\orcit{0000-0003-2559-408X}\inst{\ref{inst:0123}}
\and A.~Dell'Oro\orcit{0000-0003-1561-9685}\inst{\ref{inst:0053}}
\and E.~Fraile Garcia\orcit{0000-0001-7742-9663}\inst{\ref{inst:0022}}
\and D.~Garabato\orcit{0000-0002-7133-6623}\inst{\ref{inst:0129},\ref{inst:0130}}
\and P.~Garc\'{i}a-Lario\orcit{0000-0003-4039-8212}\inst{\ref{inst:0010}}
\and N.~Garralda Torres\inst{\ref{inst:0132}}
\and P.~Gavras\orcit{0000-0002-4383-4836}\inst{\ref{inst:0022}}
\and R.~Haigron\inst{\ref{inst:0038},\ref{inst:0039}}
\and N.C.~Hambly\orcit{0000-0002-9901-9064}\inst{\ref{inst:0019}}
\and D.L.~Harrison\orcit{0000-0001-8687-6588}\inst{\ref{inst:0045}}
\and D.~Hatzidimitriou\orcit{0000-0002-5415-0464}\inst{\ref{inst:0138}}
\and S.T.~Hodgkin\orcit{0000-0002-5470-3962}\inst{\ref{inst:0045}}
\and B.~Holl\orcit{0000-0001-6220-3266}\inst{\ref{inst:0046},\ref{inst:0094}}
\and S.~Jamal\orcit{0000-0002-3929-6668}\inst{\ref{inst:0062}}
\and G.~Jevardat de Fombelle\orcit{0000-0001-6166-8221}\inst{\ref{inst:0046}}
\and S.~Jordan\orcit{0000-0001-6316-6831}\inst{\ref{inst:0006}}
\and A.~Krone-Martins\orcit{0000-0002-2308-6623}\inst{\ref{inst:0145},\ref{inst:0146}}
\and A.C.~Lanzafame\orcit{0000-0002-2697-3607}\inst{\ref{inst:0147},\ref{inst:0148}}
\and A.~Lobel\orcit{0000-0001-5030-019X}\inst{\ref{inst:0078}}
\and W.~L\"{o}ffler\orcit{0009-0003-1319-5601}\inst{\ref{inst:0006}}
\and A.~Lorca\orcit{0000-0002-7985-250X}\inst{\ref{inst:0151}}
\and O.~Marchal\orcit{0000-0001-7461-8928}\inst{\ref{inst:0152}}
\and P.M.~Marrese\orcit{0000-0002-8162-3810}\inst{\ref{inst:0086},\ref{inst:0154}}
\and A.~Moitinho\orcit{0000-0003-0822-5995}\inst{\ref{inst:0155},\ref{inst:0156}}
\and P.~Montegriffo\orcit{0000-0001-5013-5948}\inst{\ref{inst:0121}}
\and K.~Muinonen\orcit{0000-0001-8058-2642}\inst{\ref{inst:0158},\ref{inst:0159}}
\and M.~Nu\~{n}ez Campos\inst{\ref{inst:0151}}
\and I.~Oreshina-Slezak\inst{\ref{inst:0004}}
\and P.~Osborne\orcit{0000-0003-4482-3538}\inst{\ref{inst:0045}}
\and E.~Pancino\orcit{0000-0003-0788-5879}\inst{\ref{inst:0053}}
\and T.~Pauwels\inst{\ref{inst:0078}}
\and A.~Recio-Blanco\orcit{0000-0002-6550-7377}\inst{\ref{inst:0004}}
\and M.~Riello\orcit{0000-0002-3134-0935}\inst{\ref{inst:0045}}
\and A.C.~Robin\orcit{0000-0001-8654-9499}\inst{\ref{inst:0167}}
\and T.~Roegiers\orcit{0000-0002-1231-4440}\inst{\ref{inst:0168}}
\and L.M.~Sarro\orcit{0000-0002-5622-5191}\inst{\ref{inst:0169}}
\and C.~Siopis\orcit{0000-0002-6267-2924}\inst{\ref{inst:0170},\ref{inst:0171}}
\and M.~Smith\inst{\ref{inst:0064}}
\and A.~Sozzetti\orcit{0000-0002-7504-365X}\inst{\ref{inst:0065}}
\and E.~Utrilla\inst{\ref{inst:0174}}
\and K.~Weingrill\orcit{0000-0002-8163-2493}\inst{\ref{inst:0175}}
\and H.~Zhao\orcit{0000-0003-2645-6869}\inst{\ref{inst:0176}}
\and U.~Abbas\orcit{0000-0002-5076-766X}\inst{\ref{inst:0065}}
\and P.~\'{A}brah\'{a}m\orcit{0000-0001-6015-646X}\inst{\ref{inst:0178},\ref{inst:0179}}
\and A.~Abreu Aramburu\orcit{0000-0003-3959-0856}\inst{\ref{inst:0180}}
\and S.~Ahmed\orcit{0000-0001-8304-5586}\inst{\ref{inst:0045}}
\and V.S.~Akhmetov\orcit{0000-0001-8824-9385}\inst{\ref{inst:0065},\ref{inst:0183},\ref{inst:0184}}
\and B.~Alessi\orcit{0000-0003-3900-0254}\inst{\ref{inst:0155}}
\and D.~Almeida\orcit{0009-0007-7230-1434}\inst{\ref{inst:0155},\ref{inst:0156},\ref{inst:0188}}
\and G.~Altavilla\orcit{0000-0002-9934-1352}\inst{\ref{inst:0086},\ref{inst:0154}}
\and M.A.~\'{A}lvarez\orcit{0000-0002-6786-2620}\inst{\ref{inst:0129},\ref{inst:0130}}
\and R.I.~Anderson\orcit{0000-0001-8089-4419}\inst{\ref{inst:0193}}
\and E.~Anglada Varela\orcit{0000-0001-7563-0689}\inst{\ref{inst:0151}}
\and T.~Antoja\orcit{0000-0003-2595-5148}\inst{\ref{inst:0017},\ref{inst:0051},\ref{inst:0018}}
\and S.~Baig\orcit{0009-0004-8992-680X}\inst{\ref{inst:0198}}
\and D.~Baines\orcit{0000-0002-6923-3756}\inst{\ref{inst:0010}}
\and S.G.~Baker\orcit{0000-0002-6436-1257}\inst{\ref{inst:0064}}
\and L.~Balaguer-N\'{u}\~{n}ez\orcit{0000-0001-9789-7069}\inst{\ref{inst:0018},\ref{inst:0017},\ref{inst:0051}}
\and Z.~Balog\orcit{0000-0003-1748-2926}\inst{\ref{inst:0006}}
\and C.~Barache\inst{\ref{inst:0108}}
\and A.~Barbieri\orcit{0009-0004-8303-0076}\inst{\ref{inst:0206},\ref{inst:0034},\ref{inst:0046}}
\and M.A.~Barstow\orcit{0000-0002-7116-3259}\inst{\ref{inst:0209}}
\and S.~Bartolom\'{e}\orcit{0000-0002-6290-6030}\inst{\ref{inst:0016},\ref{inst:0017},\ref{inst:0018}}
\and D.~Bashi\orcit{0000-0002-9035-2645}\inst{\ref{inst:0213},\ref{inst:0214},\ref{inst:0045}}
\and J.-L.~Bassilana\inst{\ref{inst:0216}}
\and N.~Baudeau\orcit{0009-0002-9116-3296}\inst{\ref{inst:0217}}
\and U.~Becciani\orcit{0000-0002-4389-8688}\inst{\ref{inst:0147}}
\and M.~Bellazzini\orcit{0000-0001-8200-810X}\inst{\ref{inst:0121}}
\and W.~Beordo\orcit{0000-0002-5094-1306}\inst{\ref{inst:0065},\ref{inst:0221}}
\and M.~Bernet\orcit{0000-0001-7503-1010}\inst{\ref{inst:0017},\ref{inst:0051},\ref{inst:0018}}
\and C.~Bertolotto\inst{\ref{inst:0092}}
\and S.~Bertone\orcit{0000-0001-9885-8440}\inst{\ref{inst:0065},\ref{inst:0227}}
\and L.~Bianchi\orcit{0000-0002-7999-4372}\inst{\ref{inst:0228}}
\and A.~Binnenfeld\orcit{0000-0002-9319-3838}\inst{\ref{inst:0229}}
\and J.~Bland-Hawthorn\orcit{0000-0001-7516-4016}\inst{\ref{inst:0230}}
\and T.~Boch\orcit{0000-0001-5818-2781}\inst{\ref{inst:0152}}
\and C.~Boeche\inst{\ref{inst:0034}}
\and F.~Boix Duran\orcit{0009-0000-6092-1256}\inst{\ref{inst:0018},\ref{inst:0017},\ref{inst:0051}}
\and D.~Bossini\orcit{0000-0002-9480-8400}\inst{\ref{inst:0206},\ref{inst:0034}}
\and S.~Bouquillon\inst{\ref{inst:0108}}
\and J.~Braine\orcit{0000-0003-1740-1284}\inst{\ref{inst:0044}}
\and L.~Bramante\inst{\ref{inst:0092}}
\and E.~Breedt\orcit{0000-0001-6180-3438}\inst{\ref{inst:0045}}
\and N.~Brouillet\orcit{0000-0002-3274-7024}\inst{\ref{inst:0044}}
\and B.~Bucciarelli\orcit{0000-0002-5303-0268}\inst{\ref{inst:0065},\ref{inst:0221}}
\and A.G.~Butkevich\orcit{0000-0002-4098-3588}\inst{\ref{inst:0065}}
\and R.~Buzzi\orcit{0000-0001-9389-5701}\inst{\ref{inst:0065}}
\and I.~Caballero\orcit{0000-0001-7675-7956}\inst{\ref{inst:0247}}
\and D.~Cabezas\inst{\ref{inst:0120}}
\and E.~Caffau\orcit{0000-0001-6011-6134}\inst{\ref{inst:0039}}
\and R.~Cancelliere\orcit{0000-0002-9120-3799}\inst{\ref{inst:0250}}
\and T.~Cantat-Gaudin\orcit{0000-0001-8726-2588}\inst{\ref{inst:0062}}
\and C.~Cantero Mitjans\orcit{0000-0003-2073-782X}\inst{\ref{inst:0046}}
\and D.~Capilla Guilarte\inst{\ref{inst:0045}}
\and R.~Carballo\orcit{0000-0001-7412-2498}\inst{\ref{inst:0254}}
\and T.~Carlucci\inst{\ref{inst:0255}}
\and M.I.~Carnerero\orcit{0000-0001-5843-5515}\inst{\ref{inst:0065}}
\and L.~Casamiquela\orcit{0000-0001-5238-8674}\inst{\ref{inst:0039}}
\and A.R.~Casey\orcit{0000-0003-0174-0564}\inst{\ref{inst:0258},\ref{inst:0259}}
\and M.~Castellani\orcit{0000-0002-7650-7428}\inst{\ref{inst:0086}}
\and A.~Castro-Ginard\orcit{0000-0002-9419-3725}\inst{\ref{inst:0051},\ref{inst:0017},\ref{inst:0018}}
\and V.~Cesare\orcit{0000-0003-1119-4237}\inst{\ref{inst:0264}}
\and S.~Chamarthi\inst{\ref{inst:0045}}
\and P.~Charlot\orcit{0000-0002-9142-716X}\inst{\ref{inst:0044}}
\and C.~Chaudet\orcit{0000-0003-2535-0202}\inst{\ref{inst:0094}}
\and L.~Chemin\orcit{0000-0002-3834-7937}\inst{\ref{inst:0268},\ref{inst:0152}}
\and A.~Chiavassa\orcit{0000-0003-3891-7554}\inst{\ref{inst:0004}}
\and N.~Chornay\orcit{0000-0002-8767-3907}\inst{\ref{inst:0094}}
\and D.~Chosson\orcit{0009-0009-2092-5514}\inst{\ref{inst:0038},\ref{inst:0039}}
\and M.~Chritin\inst{\ref{inst:0046}}
\and W.J.~Cooper\orcit{0000-0003-3501-8967}\inst{\ref{inst:0198},\ref{inst:0065}}
\and T.~Cornez\inst{\ref{inst:0216}}
\and A.~Couanon\inst{\ref{inst:0216}}
\and S.~Cowell\inst{\ref{inst:0045}}
\and N.~Cristi-Cambiaso\orcit{0009-0005-2053-1671}\inst{\ref{inst:0004},\ref{inst:0281}}
\and M.~Crosta\orcit{0000-0003-4369-3786}\inst{\ref{inst:0065},\ref{inst:0283}}
\and M.~Cruz Reyes\orcit{0000-0003-2443-173X}\inst{\ref{inst:0284}}
\and C.~Dafonte\orcit{0000-0003-4693-7555}\inst{\ref{inst:0129},\ref{inst:0130}}
\and M.~Dal Ponte\orcit{0000-0003-1056-2747}\inst{\ref{inst:0034}}
\and M.~David\orcit{0000-0002-4172-3112}\inst{\ref{inst:0288}}
\and P.~de Laverny\orcit{0000-0002-2817-4104}\inst{\ref{inst:0004}}
\and R.~De March\orcit{0000-0003-0567-842X}\inst{\ref{inst:0092}}
\and G.~De Somma\orcit{0000-0002-5819-3461}\inst{\ref{inst:0291},\ref{inst:0292}}
\and R.~de Souza\orcit{0009-0007-7669-0254}\inst{\ref{inst:0293}}
\and E.F.~del Peloso\inst{\ref{inst:0006}}
\and M.~Delbo\orcit{0000-0002-8963-2404}\inst{\ref{inst:0004}}
\and J.-B.~Delisle\orcit{0000-0001-5844-9888}\inst{\ref{inst:0046}}
\and L.~Denglos\inst{\ref{inst:0042}}
\and T.E.~Dharmawardena\orcit{0000-0002-9583-5216}\inst{\ref{inst:0062},\ref{inst:0259},\ref{inst:0258}}
\and F.~Di Giacomo\orcit{0000-0002-9180-1019}\inst{\ref{inst:0034}}
\and C.~Diener\inst{\ref{inst:0045},\ref{inst:0303}}
\and E.~Distefano\orcit{0000-0002-2448-2513}\inst{\ref{inst:0147}}
\and C.~Dolding\orcit{0009-0003-7199-6108}\inst{\ref{inst:0064}}
\and K.~Dsilva\orcit{0000-0002-1476-9772}\inst{\ref{inst:0170},\ref{inst:0171}}
\and K.~El-Badry\orcit{0000-0002-6871-1752}\inst{\ref{inst:0308},\ref{inst:0062}}
\and H.~Enke\orcit{0000-0002-2366-8316}\inst{\ref{inst:0175}}
\and J.J.~Escribano\inst{\ref{inst:0012}}
\and P.~Esquej\inst{\ref{inst:0022}}
\and M.~Fabrizio\orcit{0000-0001-5829-111X}\inst{\ref{inst:0086},\ref{inst:0154}}
\and S.~Faes\orcit{0009-0005-3013-7774}\inst{\ref{inst:0038}}
\and J.K.~Faherty\orcit{0000-0001-6251-0573}\inst{\ref{inst:0316}}
\and S.~Faigler\orcit{0000-0002-8368-5724}\inst{\ref{inst:0317}}
\and M.~Fatovi\'{c}\orcit{0000-0003-1911-4326}\inst{\ref{inst:0318},\ref{inst:0319},\ref{inst:0291}}
\and G.~Fedorets\orcit{0000-0002-8418-4809}\inst{\ref{inst:0321}}
\and A.~Fernandez Centeno\inst{\ref{inst:0120}}
\and J.~Fern\'{a}ndez-Hern\'{a}ndez\inst{\ref{inst:0022}}
\and P.~Fernique\orcit{0000-0002-3304-2923}\inst{\ref{inst:0152}}
\and A.~Fienga\orcit{0000-0002-4755-7637}\inst{\ref{inst:0325},\ref{inst:0326}}
\and F.~Figueras\orcit{0000-0002-3393-0007}\inst{\ref{inst:0017},\ref{inst:0051},\ref{inst:0018}}
\and L.~Filipello\orcit{0009-0004-1059-5316}\inst{\ref{inst:0065},\ref{inst:0221}}
\and C.~Fouron\inst{\ref{inst:0217}}
\and M.~Gai\orcit{0000-0001-9008-134X}\inst{\ref{inst:0065}}
\and M.~Galinier\orcit{0000-0001-7920-0133}\inst{\ref{inst:0334}}
\and A.~Garcia-Serrano\orcit{0009-0001-7124-2766}\inst{\ref{inst:0018},\ref{inst:0017},\ref{inst:0051}}
\and A.~Garofalo\orcit{0000-0002-5907-0375}\inst{\ref{inst:0121}}
\and P.~Giacobbe\orcit{0000-0001-7034-7024}\inst{\ref{inst:0065}}
\and G.~Gilmore\orcit{0000-0003-4632-0213}\inst{\ref{inst:0045},\ref{inst:0341}}
\and S.~Girona\orcit{0000-0002-1975-1918}\inst{\ref{inst:0342}}
\and G.~Giuffrida\orcit{0000-0002-8979-4614}\inst{\ref{inst:0086}}
\and A.~Gomboc\orcit{0000-0002-0908-914X}\inst{\ref{inst:0344}}
\and A.~Gomez\orcit{0000-0002-3796-3690}\inst{\ref{inst:0129}}
\and J.~Gonz\'{a}lez-N\'{u}\~{n}ez\orcit{0000-0001-5311-5555}\inst{\ref{inst:0120},\ref{inst:0347}}
\and E.~Gosset\inst{\ref{inst:0123}}
\and M.~Granvik\orcit{0000-0002-5624-1888}\inst{\ref{inst:0158},\ref{inst:0350}}
\and V.~Gregori Barrera\inst{\ref{inst:0018},\ref{inst:0017},\ref{inst:0051}}
\and B.~Grieger\orcit{0000-0002-9420-4295}\inst{\ref{inst:0151}}
\and R.~Guerra\orcit{0000-0002-9850-8982}\inst{\ref{inst:0010}}
\and R.~Guti\'{e}rrez-S\'{a}nchez\orcit{0009-0003-1500-4733}\inst{\ref{inst:0356}}
\and S.~Harnqvist\orcit{0000-0002-6315-5531}\inst{\ref{inst:0019}}
\and M.~Haywood\orcit{0000-0003-0434-0400}\inst{\ref{inst:0039}}
\and A.~Helmi\orcit{0000-0003-3937-7641}\inst{\ref{inst:0359}}
\and S.L.~Hidalgo\orcit{0000-0002-0002-9298}\inst{\ref{inst:0360},\ref{inst:0361}}
\and T.~Hilger\orcit{0000-0003-1646-0063}\inst{\ref{inst:0001}}
\and C.~Hottier\orcit{0000-0002-3498-3944}\inst{\ref{inst:0038}}
\and H.E.~Huckle\inst{\ref{inst:0064}}
\and P.~Huijse\orcit{0000-0003-3541-1697}\inst{\ref{inst:0060},\ref{inst:0366}}
\and J.~Hurtado Moreno\inst{\ref{inst:0016},\ref{inst:0017},\ref{inst:0018}}
\and M.~Illingworth\inst{\ref{inst:0019}}
\and \'{O}.~Jim\'{e}nez-Arranz\orcit{0000-0001-7434-5165}\inst{\ref{inst:0003}}
\and A.~Jorissen\orcit{0000-0002-1883-4578}\inst{\ref{inst:0170},\ref{inst:0171}}
\and J.~Juaristi Campillo\inst{\ref{inst:0006}}
\and T.~Juhasz\inst{\ref{inst:0178}}
\and Z.~Kaczmarek\orcit{0009-0007-4089-5012}\inst{\ref{inst:0006}}
\and I.N.~Kallimanis\orcit{0009-0003-9842-7087}\inst{\ref{inst:0034},\ref{inst:0206}}
\and P.~Kervella\orcit{0000-0003-0626-1749}\inst{\ref{inst:0039},\ref{inst:0380}}
\and S.~Khanna\orcit{0000-0002-2604-4277}\inst{\ref{inst:0065}}
\and G.~Kordopatis\orcit{0000-0002-9035-3920}\inst{\ref{inst:0004}}
\and A.J.~Korn\orcit{0000-0002-3881-6756}\inst{\ref{inst:0088}}
\and \'{A}.~K\'{o}sp\'{a}l\orcit{0000-0001-7157-6275}\inst{\ref{inst:0178}}
\and Z.~Kostrzewa-Rutkowska\inst{\ref{inst:0033},\ref{inst:0132}}
\and K.~Kruszy\'{n}ska\orcit{0000-0002-2729-5369}\inst{\ref{inst:0387},\ref{inst:0388}}
\and V.~Lainey\orcit{0000-0003-1618-4281}\inst{\ref{inst:0108}}
\and S.~Lambert\orcit{0000-0001-6759-5502}\inst{\ref{inst:0390}}
\and A.F.~Lanza\orcit{0000-0001-5928-7251}\inst{\ref{inst:0147}}
\and C. F. P.~Laporte\inst{\ref{inst:0039},\ref{inst:0393}}
\and A.~Latorre\inst{\ref{inst:0017}}
\and J.-F.~Le Campion\inst{\ref{inst:0044}}
\and Y.~Lebreton\orcit{0000-0002-4834-2144}\inst{\ref{inst:0039},\ref{inst:0397}}
\and T.~Lebzelter\orcit{0000-0002-0702-7551}\inst{\ref{inst:0179}}
\and S.~Leccia\orcit{0000-0001-5685-6930}\inst{\ref{inst:0291}}
\and N.~Leclerc\orcit{0009-0001-5569-6098}\inst{\ref{inst:0038},\ref{inst:0039}}
\and I.~Lecoeur-Taibi\orcit{0000-0003-0029-8575}\inst{\ref{inst:0094}}
\and G.~Lecoutre\inst{\ref{inst:0167}}
\and S.~Liao\orcit{0000-0002-9346-0211}\inst{\ref{inst:0070},\ref{inst:0065},\ref{inst:0406}}
\and L.~Liberato\orcit{0000-0003-3433-6269}\inst{\ref{inst:0004}}
\and E.~Licata\orcit{0000-0002-5203-0135}\inst{\ref{inst:0065}}
\and T.A.~Lister\orcit{0000-0002-3818-7769}\inst{\ref{inst:0387}}
\and Z.~Liu\orcit{0009-0004-6815-5794}\inst{\ref{inst:0108}}
\and J.~L\'{o}pez-Miralles\orcit{0000-0002-6187-2713}\inst{\ref{inst:0247}}
\and C.~Loup\inst{\ref{inst:0152}}
\and M.~Madar\'{a}sz\orcit{0009-0005-4037-5506}\inst{\ref{inst:0178},\ref{inst:0414}}
\and L.~Mahy\orcit{0000-0003-0688-7987}\inst{\ref{inst:0078}}
\and K.~Makan\orcit{0000-0003-3157-1191}\inst{\ref{inst:0175}}
\and H.~Manche\inst{\ref{inst:0108}}
\and R.~Manick\orcit{0000-0001-7633-7038}\inst{\ref{inst:0038}}
\and R.G.~Mann\orcit{0000-0002-0194-325X}\inst{\ref{inst:0019}}
\and M.~Manteiga\orcit{0000-0002-7711-5581}\inst{\ref{inst:0129},\ref{inst:0130}}
\and C.P.~Marcellino\orcit{0009-0004-1508-1218}\inst{\ref{inst:0147}}
\and J.M.~Marchant\orcit{0000-0002-3678-3145}\inst{\ref{inst:0423}}
\and M.~Marconi\orcit{0000-0002-1330-2927}\inst{\ref{inst:0291}}
\and D.~Mar\'{i}n Pina\orcit{0000-0001-6482-1842}\inst{\ref{inst:0017},\ref{inst:0018},\ref{inst:0427}}
\and S.~Marinoni\orcit{0000-0001-7990-6849}\inst{\ref{inst:0086},\ref{inst:0154}}
\and D.J.~Marshall\orcit{0000-0003-3956-3524}\inst{\ref{inst:0430}}
\and J.~Mart\'{i}n Lozano\orcit{0009-0001-2435-6680}\inst{\ref{inst:0120}}
\and L.~Martin Polo\inst{\ref{inst:0120}}
\and J.M.~Mart\'{i}n-Fleitas\orcit{0000-0002-8594-569X}\inst{\ref{inst:0151}}
\and G.~Marton\orcit{0000-0002-1326-1686}\inst{\ref{inst:0178}}
\and C.~Mas\inst{\ref{inst:0046}}
\and D.~Mascarenhas\orcit{0000-0003-1574-4304}\inst{\ref{inst:0216}}
\and A.~Masip\orcit{0000-0003-1419-0020}\inst{\ref{inst:0016},\ref{inst:0017},\ref{inst:0018}}
\and S.~Massalkhi\orcit{0000-0002-7387-9787}\inst{\ref{inst:0440}}
\and T.~Mazeh\orcit{0000-0002-3569-3391}\inst{\ref{inst:0317}}
\and P.J.~McMillan\orcit{0000-0002-8861-2620}\inst{\ref{inst:0209}}
\and J.~Merc\orcit{0000-0001-6355-2468}\inst{\ref{inst:0443},\ref{inst:0360}}
\and S.~Messina\orcit{0000-0002-2851-2468}\inst{\ref{inst:0147}}
\and Sz.~M\'{e}sz\'{a}ros\orcit{0000-0001-8237-5209}\inst{\ref{inst:0178},\ref{inst:0447}}
\and N.R.~Millar\inst{\ref{inst:0045}}
\and A.~Mints\orcit{0000-0002-8440-1455}\inst{\ref{inst:0175}}
\and D.~Mohamed\inst{\ref{inst:0450}}
\and A.~Mohandasan\orcit{0000-0001-5182-0330}\inst{\ref{inst:0167}}
\and D.~Molina\orcit{0000-0003-4814-0275}\inst{\ref{inst:0051},\ref{inst:0017},\ref{inst:0018}}
\and R.~Molinaro\orcit{0000-0003-3055-6002}\inst{\ref{inst:0291}}
\and L.~Moln\'{a}r\orcit{0000-0002-8159-1599}\inst{\ref{inst:0178},\ref{inst:0457}}
\and G.~Monari\orcit{0000-0002-6863-0661}\inst{\ref{inst:0152}}
\and M.~Mongui\'{o}\orcit{0000-0002-4519-6700}\inst{\ref{inst:0017},\ref{inst:0460}}
\and A.~Montero\inst{\ref{inst:0120}}
\and L.~Monti\orcit{0000-0002-2087-0535}\inst{\ref{inst:0121}}
\and S.~Moreira\orcit{0009-0008-5421-9979}\inst{\ref{inst:0155},\ref{inst:0156}}
\and D.~Morris\orcit{0000-0002-1952-6251}\inst{\ref{inst:0019}}
\and N.~Mowlavi\orcit{0000-0003-1578-6993}\inst{\ref{inst:0046}}
\and R.~Mudimadugula\inst{\ref{inst:0175}}
\and T.~Muraveva\orcit{0000-0002-0969-1915}\inst{\ref{inst:0121}}
\and C.~Murphy\inst{\ref{inst:0010}}
\and I.~Musella\orcit{0000-0001-5909-6615}\inst{\ref{inst:0291}}
\and Z.~Nagy\orcit{0000-0002-3632-1194}\inst{\ref{inst:0178}}
\and N.~Nardetto\orcit{0000-0002-7399-0231}\inst{\ref{inst:0004}}
\and C.~Navarrete\orcit{0000-0002-4777-9934}\inst{\ref{inst:0004},\ref{inst:0474}}
\and B.~O'Brien\orcit{0009-0004-2026-9952}\inst{\ref{inst:0019}}
\and A.~Ogden\inst{\ref{inst:0045}}
\and J.~Oliveira\inst{\ref{inst:0247}}
\and C.~Ordenovic\inst{\ref{inst:0004}}
\and O.~Orenstein\orcit{0009-0008-5052-6226}\inst{\ref{inst:0317},\ref{inst:0480}}
\and C.~Pagani\orcit{0000-0001-5477-4720}\inst{\ref{inst:0209}}
\and I.~Pagano\orcit{0000-0001-9573-4928}\inst{\ref{inst:0147}}
\and J.~Palacios Calatayud\inst{\ref{inst:0120}}
\and L.~Palaversa\orcit{0000-0003-3710-0331}\inst{\ref{inst:0319}}
\and P.A.~Palicio\orcit{0000-0002-7432-8709}\inst{\ref{inst:0004},\ref{inst:0360},\ref{inst:0361}}
\and L.~Pallas-Quintela\orcit{0000-0001-9296-3100}\inst{\ref{inst:0129},\ref{inst:0130}}
\and M.~Pawlak\orcit{0000-0002-5632-9433}\inst{\ref{inst:0003}}
\and S.~Payne-Wardenaar\inst{\ref{inst:0006}}
\and S.~Pearson\inst{\ref{inst:0033}}
\and A.~Penttil\"{a}\orcit{0000-0001-7403-1721}\inst{\ref{inst:0158}}
\and X.~P\'{e}rez-Couto\orcit{0000-0001-5797-252X}\inst{\ref{inst:0129},\ref{inst:0130}}
\and S.~Perina\orcit{0000-0001-6189-3883}\inst{\ref{inst:0065}}
\and J.~Phillips\inst{\ref{inst:0045}}
\and M.~Pinamonti\orcit{0000-0002-4445-1845}\inst{\ref{inst:0065}}
\and F.-X.~Pineau\orcit{0000-0002-2335-4499}\inst{\ref{inst:0152}}
\and E.~Plachy\orcit{0000-0002-5481-3352}\inst{\ref{inst:0178}}
\and G.~Plum\inst{\ref{inst:0501}}
\and E.~Poggio\orcit{0000-0003-3793-8505}\inst{\ref{inst:0065}}
\and A.~Polidoro\inst{\ref{inst:0216}}
\and D.~Pourbaix$^\dagger$\orcit{0000-0002-3020-1837}\inst{\ref{inst:0170},\ref{inst:0505}}
\and A.~Pr\v{s}a\orcit{0000-0002-1913-0281}\inst{\ref{inst:0506}}
\and L.~Pulone\orcit{0000-0002-5285-998X}\inst{\ref{inst:0086}}
\and M.~Rainer\orcit{0000-0002-8786-2572}\inst{\ref{inst:0508}}
\and C.M.~Raiteri\orcit{0000-0003-1784-2784}\inst{\ref{inst:0065}}
\and P.~Ramos\orcit{0000-0002-5080-7027}\inst{\ref{inst:0510},\ref{inst:0017},\ref{inst:0018}}
\and M.~Ratajczak\orcit{0000-0002-3218-2684}\inst{\ref{inst:0388}}
\and P.~Re Fiorentin\orcit{0000-0002-4995-0475}\inst{\ref{inst:0065}}
\and C.~Reyl\'{e}\orcit{0000-0003-2258-2403}\inst{\ref{inst:0167}}
\and L.~Rimoldini\orcit{0000-0002-0306-585X}\inst{\ref{inst:0094}}
\and C.~Rios Diaz\inst{\ref{inst:0022}}
\and V.~Ripepi\orcit{0000-0003-1801-426X}\inst{\ref{inst:0291}}
\and A.~Riva\orcit{0000-0002-6928-8589}\inst{\ref{inst:0065}}
\and H.-W.~Rix\orcit{0000-0003-4996-9069}\inst{\ref{inst:0062}}
\and G.~Rixon\orcit{0000-0003-4399-6568}\inst{\ref{inst:0045}}
\and N.~Robichon\orcit{0000-0003-4545-7517}\inst{\ref{inst:0039}}
\and C.~Robin\inst{\ref{inst:0216}}
\and M.~Romero-G\'{o}mez\orcit{0000-0003-3936-1025}\inst{\ref{inst:0017},\ref{inst:0051},\ref{inst:0018}}
\and D.~Ruz Mieres\orcit{0000-0002-9455-157X}\inst{\ref{inst:0045}}
\and K.A.~Rybicki\orcit{0000-0002-9326-9329}\inst{\ref{inst:0388}}
\and G.~Sadowski\orcit{0000-0002-3411-1003}\inst{\ref{inst:0170},\ref{inst:0171}}
\and A.~S\'{a}ez N\'{u}\~{n}ez\orcit{0009-0001-6078-0868}\inst{\ref{inst:0018},\ref{inst:0017},\ref{inst:0051}}
\and A.~Sagrist\`{a} Sell\'{e}s\orcit{0000-0001-6191-2028}\inst{\ref{inst:0006}}
\and L.~Sairam\orcit{0000-0001-8102-3033}\inst{\ref{inst:0045}}
\and J.~Saiz Santos\inst{\ref{inst:0022}}
\and V.~Sanchez Gimenez\orcit{0000-0003-1797-3557}\inst{\ref{inst:0018},\ref{inst:0017},\ref{inst:0051}}
\and N.~Sanna\orcit{0000-0001-9275-9492}\inst{\ref{inst:0053}}
\and T.~Santana-Ros\orcit{0000-0002-0143-9440}\inst{\ref{inst:0541},\ref{inst:0017}}
\and M.~Sarasso\orcit{0000-0001-5121-0727}\inst{\ref{inst:0065}}
\and M.~Sch\"{o}lch\orcit{0009-0001-3227-2145}\inst{\ref{inst:0017},\ref{inst:0051},\ref{inst:0018}}
\and M.~Schultheis\orcit{0000-0002-6590-1657}\inst{\ref{inst:0004}}
\and E.~Sciacca\orcit{0000-0002-5574-2787}\inst{\ref{inst:0147}}
\and D.~S\'{e}gransan\orcit{0000-0003-2355-8034}\inst{\ref{inst:0046}}
\and M.~Semczuk\orcit{0000-0002-8191-8918}\inst{\ref{inst:0017},\ref{inst:0051},\ref{inst:0018}}
\and E.~Serpell\orcit{0009-0005-2537-1793}\inst{\ref{inst:0553}}
\and S.~Shahaf\orcit{0000-0001-9298-8068}\inst{\ref{inst:0554}}
\and A.~Siebert\orcit{0000-0001-8059-2840}\inst{\ref{inst:0152},\ref{inst:0556}}
\and L.~Siltala\orcit{0000-0002-6938-794X}\inst{\ref{inst:0158},\ref{inst:0558}}
\and E.~Slezak\inst{\ref{inst:0004}}
\and R.L.~Smart\orcit{0000-0002-4424-4766}\inst{\ref{inst:0065},\ref{inst:0198}}
\and O.N.~Snaith\orcit{0000-0003-1414-1296}\inst{\ref{inst:0501},\ref{inst:0563},\ref{inst:0564}}
\and E.~Solano\orcit{0000-0003-1885-5130}\inst{\ref{inst:0356}}
\and T.~Soler-Terricabras\orcit{0009-0004-1989-9754}\inst{\ref{inst:0017},\ref{inst:0051},\ref{inst:0018}}
\and F.~Solitro\inst{\ref{inst:0092}}
\and D.~Souami\orcit{0000-0003-4058-0815}\inst{\ref{inst:0039},\ref{inst:0571}}
\and F.~Spoto\orcit{0000-0001-7319-5847}\inst{\ref{inst:0572}}
\and L.A.~Squillante\orcit{0009-0007-6460-9279}\inst{\ref{inst:0092}}
\and I.A.~Steele\orcit{0000-0001-8397-5759}\inst{\ref{inst:0423}}
\and M.~Stuhlinger\inst{\ref{inst:0120}}
\and L.~Szabados\orcit{0000-0002-2046-4131}\inst{\ref{inst:0178}}
\and M.~Szil\'{a}gyi\orcit{0000-0002-3648-433X}\inst{\ref{inst:0178}}
\and F.~Taris\inst{\ref{inst:0108}}
\and M.B.~Taylor\orcit{0000-0002-4209-1479}\inst{\ref{inst:0579}}
\and R.~Teixeira\orcit{0000-0002-6806-6626}\inst{\ref{inst:0293}}
\and T.~Tepper-Garcia\orcit{0000-0002-1081-883X}\inst{\ref{inst:0230}}
\and W.~Thuillot\orcit{0000-0002-5203-6932}\inst{\ref{inst:0108}}
\and L.~Tolomei\orcit{0000-0002-3541-3230}\inst{\ref{inst:0092}}
\and N.~Tonello\orcit{0000-0003-0550-1667}\inst{\ref{inst:0342}}
\and G.~Torralba Elipe\orcit{0000-0001-8738-194X}\inst{\ref{inst:0129},\ref{inst:0586},\ref{inst:0130}}
\and M.~Trabucchi\orcit{0000-0002-1429-2388}\inst{\ref{inst:0206},\ref{inst:0034},\ref{inst:0046}}
\and E.~Trentin\orcit{0000-0002-3899-566X}\inst{\ref{inst:0291}}
\and M.~Tsantaki\orcit{0000-0002-0552-2313}\inst{\ref{inst:0053}}
\and C.~Turon\orcit{0000-0003-1236-5157}\inst{\ref{inst:0039}}
\and A.~Ulla\orcit{0000-0001-6424-5005}\inst{\ref{inst:0594},\ref{inst:0595}}
\and N.~Unger\orcit{0000-0003-3993-7127}\inst{\ref{inst:0046}}
\and M.~van Leeuwen\orcit{0000-0001-9698-2392}\inst{\ref{inst:0045}}
\and O.~Vanel\orcit{0000-0002-7898-0454}\inst{\ref{inst:0038},\ref{inst:0039}}
\and A.~Vecchiato\orcit{0000-0003-1399-5556}\inst{\ref{inst:0065}}
\and M.~Dirk\orcit{0009-0000-5181-7924}\inst{\ref{inst:0601},\ref{inst:0065}}
\and D.~Vicente\orcit{0000-0002-1584-1182}\inst{\ref{inst:0342}}
\and E.~Villar\orcit{0009-0004-9526-4224}\inst{\ref{inst:0132},\ref{inst:0017},\ref{inst:0018}}
\and S.~Voutsinas\inst{\ref{inst:0019}}
\and M.~Weiler\inst{\ref{inst:0018},\ref{inst:0017},\ref{inst:0051}}
\and M.~Wicker\orcit{0009-0006-7642-0943}\inst{\ref{inst:0388}}
\and \L{}.~Wyrzykowski\orcit{0000-0002-9658-6151}\inst{\ref{inst:0388},\ref{inst:0613}}
\and A.~Yoldas\inst{\ref{inst:0045}}
\and J.~Zorec\orcit{0000-0003-1257-6915}\inst{\ref{inst:0615}}
\and S.~Zucker\orcit{0000-0003-3173-3138}\inst{\ref{inst:0616},\ref{inst:0317}}
\and A.~\v{Z}upi\'{c}\orcit{0009-0002-0811-2931}\inst{\ref{inst:0129},\ref{inst:0130}}
}
\institute{
Lohrmann Observatory, Technische Universit\"{a}t Dresden, Mommsenstra{\ss}e 13, 01062 Dresden, Germany\label{inst:0001}
\and Lund Observatory, Division of Astrophysics, Department of Physics, Lund University, Box 118, 22100 Lund, Sweden\label{inst:0003}
\and Universit\'{e} C\^{o}te d'Azur, Observatoire de la C\^{o}te d'Azur, CNRS, Laboratoire Lagrange, Bd de l'Observatoire, CS 34229, 06304 Nice Cedex 4, France\label{inst:0004}
\and Astronomisches Rechen-Institut, Zentrum f\"{u}r Astronomie der Universit\"{a}t Heidelberg, M\"{o}nchhofstr. 12-14, 69120 Heidelberg, Germany\label{inst:0006}
\and European Space Agency (ESA), European Space Astronomy Centre (ESAC), Camino bajo del Castillo, s/n, 28692 Villanueva de la Ca\~{n}ada, 28692 Madrid, Spain\label{inst:0010}
\and Telespazio UK S.L. for European Space Agency (ESA), European Space Astronomy Centre (ESAC), Camino bajo del Castillo, s/n, 28692 Villanueva de la Ca\~{n}ada, 28692 Madrid, Spain\label{inst:0012}
\and bombrunbecker GmbH, Bergstr. 6, 69120 Heidelberg, Germany\label{inst:0013}
\and HE Space Operations BV for European Space Agency (ESA), European Space Astronomy Centre (ESAC), Camino bajo del Castillo, s/n, 28692 Villanueva de la Ca\~{n}ada, 28692 Madrid, Spain\label{inst:0014}
\and DAPCOM Data Services, Vilabella, 5-7, 08500 Vic, Barcelona, Spain\label{inst:0016}
\and Institut de Ci\`{e}ncies del Cosmos (ICCUB), Universitat  de  Barcelona  (UB), Mart\'{i} i  Franqu\`{e}s  1, 08028 Barcelona, Spain\label{inst:0017}
\and Institut d'Estudis Espacials de Catalunya (IEEC), c. Esteve Terradas 1, 08860 Castelldefels (Barcelona), Spain\label{inst:0018}
\and Institute for Astronomy, University of Edinburgh, Royal Observatory, Blackford Hill, Edinburgh EH9 3HJ, United Kingdom\label{inst:0019}
\and Starion for European Space Agency (ESA), European Space Astronomy Centre (ESAC), Camino bajo del Castillo, s/n, 28692 Villanueva de la Ca\~{n}ada, 28692 Madrid, Spain\label{inst:0022}
\and Forest, Nature and Landscape Unit, KU Leuven, Celestijnenlaan 200E, 3001 Leuven-Heverlee, Belgium\label{inst:0032}
\and Leiden Observatory, Leiden University, Einsteinweg 55, 2333 CC Leiden, The Netherlands\label{inst:0033}
\and INAF - Osservatorio astronomico di Padova, Vicolo Osservatorio 5, 35122 Padova, Italy\label{inst:0034}
\and European Space Agency (ESA), European Space Research and Technology Centre (ESTEC), Keplerlaan 1, 2201AZ Noordwijk, The Netherlands\label{inst:0035}
\and Department of Theoretical Physics and Astrophysics, Faculty of Science, Masaryk University, Kotl\'{a}\v{r}sk\'{a} 2, 611 37 Brno, Czechia\label{inst:0036}
\and UNIDIA, Observatoire de Paris, Universit\'{e} PSL, CNRS, 5 Place Jules Janssen, 92190 Meudon, France\label{inst:0038}
\and LIRA, Observatoire de Paris, Universit\'{e} PSL, Sorbonne Universit\'{e}, Universit\'{e} Paris Cit\'{e}, CY Cergy Paris Universit\'{e}, CNRS, 5 Place Jules Janssen, 92190 Meudon, France\label{inst:0039}
\and Univ. Grenoble Alpes, CNRS, IPAG, 38000 Grenoble, France\label{inst:0040}
\and CNES Centre Spatial de Toulouse, 18 avenue Edouard Belin, 31401 Toulouse Cedex 9, France\label{inst:0042}
\and Laboratoire d'astrophysique de Bordeaux, Univ. Bordeaux, CNRS, B18N, all{\'e}e Geoffroy Saint-Hilaire, 33615 Pessac, France\label{inst:0044}
\and Institute of Astronomy, University of Cambridge, Madingley Road, Cambridge CB3 0HA, United Kingdom\label{inst:0045}
\and Department of Astronomy, University of Geneva, Chemin Pegasi 51, 1290 Versoix, Switzerland\label{inst:0046}
\and Institut d'Estudis Catalans (IEC), c. del Carme 47, 08001 Barcelona, Spain\label{inst:0049}
\and Departament de F\'{i}sica Qu\`{a}ntica i Astrof\'{i}sica (FQA), Universitat de Barcelona (UB), c. Mart\'{i} i Franqu\`{e}s 1, 08028 Barcelona, Spain\label{inst:0051}
\and INAF - Osservatorio Astrofisico di Arcetri, Largo Enrico Fermi 5, 50125 Firenze, Italy\label{inst:0053}
\and Nicolaus Copernicus Astronomical Center, Polish Academy of Sciences, ul. Bartycka 18, 00-716 Warsaw, Poland\label{inst:0056}
\and Institute of Astronomy, KU Leuven, Celestijnenlaan 200D, 3001 Leuven, Belgium\label{inst:0060}
\and Department of Astrophysics/IMAPP, Radboud University, P.O.Box 9010, 6500 GL Nijmegen, The Netherlands\label{inst:0061}
\and Max Planck Institute for Astronomy, K\"{o}nigstuhl 17, 69117 Heidelberg, Germany\label{inst:0062}
\and Mullard Space Science Laboratory, University College London, Holmbury St Mary, Dorking, Surrey RH5 6NT, United Kingdom\label{inst:0064}
\and INAF - Osservatorio Astrofisico di Torino, via Osservatorio 20, 10025 Pino Torinese (TO), Italy\label{inst:0065}
\and European Space Agency (ESA, retired), European Space Research and Technology Centre (ESTEC), Keplerlaan 1, 2201AZ Noordwijk, The Netherlands\label{inst:0067}
\and Shanghai Astronomical Observatory, Chinese Academy of Sciences, 80 Nandan Road, Shanghai 200030, People's Republic of China\label{inst:0070}
\and Deutsches Zentrum f\"{u}r Astrophysik, Postplatz 1, 02826 G\"{o}rlitz, Germany\label{inst:0076}
\and Royal Observatory of Belgium, Ringlaan 3, 1180 Brussels, Belgium\label{inst:0078}
\and INAF - Osservatorio Astronomico di Roma, Via Frascati 33, 00078 Monte Porzio Catone (Roma), Italy\label{inst:0086}
\and Observational Astrophysics, Division of Astronomy and Space Physics, Department of Physics and Astronomy, Uppsala University, Box 524, 751 20 Uppsala, Sweden\label{inst:0088}
\and ALTEC S.p.a, Corso Marche, 79,10146 Torino, Italy\label{inst:0092}
\and Sednai S\`{a}rl, Geneva, Switzerland\label{inst:0093}
\and Department of Astronomy, University of Geneva, Chemin d'Ecogia 16, 1290 Versoix, Switzerland\label{inst:0094}
\and Gaia DPAC Project Office, ESAC, Camino bajo del Castillo, s/n, Urbanizaci\'{o}n Villafranca del Castillo, Villanueva de la Ca\~{n}ada, 28692 Madrid, Spain\label{inst:0101}
\and LTE, Observatoire de Paris, Universit\'{e} PSL, Sorbonne Universit\'{e}, Universit\'{e} de Lille, LNE, CNRS, 61 avenue de l'Observatoire, Paris, 75014, France\label{inst:0108}
\and Serco Gesti\'{o}n de Negocios for European Space Agency (ESA), European Space Astronomy Centre (ESAC), Camino bajo del Castillo, s/n, 28692 Villanueva de la Ca\~{n}ada, 28692 Madrid, Spain\label{inst:0120}
\and INAF - Osservatorio di Astrofisica e Scienza dello Spazio di Bologna, via Piero Gobetti 93/3, 40129 Bologna, Italy\label{inst:0121}
\and CRAAG - Centre de Recherche en Astronomie, Astrophysique et G\'{e}ophysique, Route de l'Observatoire Bp 63 Bouzareah 16340 Algiers, Algeria\label{inst:0122}
\and Institut d'Astrophysique et de G\'{e}ophysique, Universit\'{e} de Li\`{e}ge, 19c, All\'{e}e du 6 Ao\^{u}t, B-4000 Li\`{e}ge, Belgium\label{inst:0123}
\and Research Center in Applied Mathematics, CRMA. Sidi Abdellah Scientific and Technological Hub, Algeria\label{inst:0124}
\and Universidade da Coru\~{n}a (UDC), Department of Computer Science and Information Technologies, Campus de Elvi\~{n}a s/n, 15071, A Coru\~{n}a, Galicia, Spain\label{inst:0129}
\and CIGUS CITIC, Centre for Information and Communications Technologies Research, Universidade da Coru\~{n}a, Campus de Elvi\~{n}a s/n, 15071 A Coru\~{n}a, Galicia, Spain\label{inst:0130}
\and ATG Europe for European Space Agency (ESA), European Space Astronomy Centre (ESAC), Camino bajo del Castillo, s/n, 28692 Villanueva de la Ca\~{n}ada, 28692 Madrid, Spain\label{inst:0132}
\and Department of Physics, Section of Astrophysics, Astronomy and Mechanics, National and Kapodistrian University of Athens, University Campus Zografos, GR 15784, Athens, Greece\label{inst:0138}
\and Donald Bren School of Information and Computer Sciences, University of California, Irvine, CA 92697, USA\label{inst:0145}
\and Instituto de Astrof\'{i}sica e Ci\^{e}ncias do Espa\c{c}o, Faculdade de Ci\^{e}ncias, Universidade de Lisboa, Campo Grande, 1749-016 Lisboa, Portugal\label{inst:0146}
\and INAF - Osservatorio Astrofisico di Catania, via S. Sofia 78, 95123 Catania, Italy\label{inst:0147}
\and Dipartimento di Fisica e Astronomia "Ettore Majorana", Universit\`{a} di Catania, Via S. Sofia 64, 95123 Catania, Italy\label{inst:0148}
\and Aurora Technology for European Space Agency (ESA), European Space Astronomy Centre (ESAC), Camino bajo del Castillo, s/n, 28692 Villanueva de la Ca\~{n}ada, 28692 Madrid, Spain\label{inst:0151}
\and Universit\'{e} de Strasbourg, CNRS, Observatoire astronomique de Strasbourg, UMR 7550,  11 rue de l'Universit\'{e}, 67000 Strasbourg, France\label{inst:0152}
\and Space Science Data Center - ASI, Via del Politecnico SNC, 00133 Roma, Italy\label{inst:0154}
\and Universidade de Lisboa - Faculdade de Ci\^{e}ncias, Campo Grande, 1749-016 Lisboa, Portugal\label{inst:0155}
\and LIP, Laboratory for Instrumentation and Experimental Particle Physics, Av. Prof. Gama Pinto 2, Lisbon 1649-003, Portugal\label{inst:0156}
\and Department of Physics, University of Helsinki, P.O. Box 64, 00014 Helsinki, Finland\label{inst:0158}
\and Finnish Geospatial Research Institute FGI, Vuorimiehentie 5, 02150 Espoo, Finland\label{inst:0159}
\and Universit\'{e} Marie et Louis Pasteur, CNRS, Observatoire des Sciences de l’Univers THETA Franche-Comt\'{e} Bourgogne, Institut UTINAM, Observatoire de Besan\c{c}on, BP~1615, 25010 Besan\c{c}on Cedex, France\label{inst:0167}
\and HE Space Operations BV for European Space Agency (ESA), European Space Research and Technology Centre (ESTEC), Keplerlaan 1, 2201AZ Noordwijk, The Netherlands\label{inst:0168}
\and Dpto. de Inteligencia Artificial, UNED, c/ Juan del Rosal 16, 28040 Madrid, Spain\label{inst:0169}
\and Institut d'Astronomie et d'Astrophysique, Universit\'{e} Libre de Bruxelles CP 226, Avenue Franklin Roosevelt 50, 1050 Brussels, Belgium\label{inst:0170}
\and Brussels Laboratory of the Universe (BLU-ULB), Universit\'{e} libre de Bruxelles, Brussels, Belgium\label{inst:0171}
\and Aurora Technology for European Space Agency (ESA), European Space Astronomy Centre (ESAC), Camino bajo del Castillo, s/n, 28692 Villanueva de la Ca\~{n}ada, 28692 Madrid, Spain\label{inst:0174}
\and Leibniz Institute for Astrophysics Potsdam (AIP), An der Sternwarte 16, 14482 Potsdam, Germany\label{inst:0175}
\and Institute of Astronomy and Physics, Inner Mongolia University, Hohhot 010021, People's Republic of China\label{inst:0176}
\and Konkoly Observatory, HUN-REN Research Centre for Astronomy and Earth Sciences, MTA Centre of Excellence, H-1121, Konkoly Thege Mikl\'os \'ut 15-17, Budapest, Hungary\label{inst:0178}
\and University of Vienna, Department of Astrophysics, T\"{u}rkenschanzstra{\ss}e 17, A1180 Vienna, Austria\label{inst:0179}
\and Universidad Complutense de Madrid, Av. Complutense, s/n, Moncloa - Aravaca, 28040 Madrid, Spain\label{inst:0180}
\and Main Astronomical Observatory, National  Academy of Sciences of Ukraine, 27 Akademika Zabolotnoho St, 03143 Kyiv, Ukraine\label{inst:0183}
\and Institute of Astronomy, V.N.Karazin Kharkiv National University, Svobody sq. 4, 61022, Kharkiv, Ukraine\label{inst:0184}
\and CENTRA - Centro de Astrof\'{i}sica e Gravita\c{c}\~{a}o, IST, Universidade de Lisboa, 1049-001 Lisboa, Portugal\label{inst:0188}
\and Institut f\"ur Astrophysik und Geophysik, Georg-August-Universit\"at G\"ottingen, Friedrich-Hund-Platz 1, 37077 G\"ottingen, Germany\label{inst:0193}
\and Centre for Astrophysics Research, University of Hertfordshire, College Lane, AL10 9AB, Hatfield, United Kingdom\label{inst:0198}
\and Department of Physics and Astronomy G. Galilei, University of Padova, Vicolo dell'Osservatorio 3, 35122, Padova, Italy\label{inst:0206}
\and School of Physics and Astronomy, University of Leicester, University Road, Leicester LE1 7RH, United Kingdom\label{inst:0209}
\and Astrophysics Group, Cavendish Laboratory, University of Cambridge, JJ Thomson Avenue, Cambridge CB3 0HE, United Kingdom\label{inst:0213}
\and Department of Physics, Bar-Ilan University, Ramat Gan 5290002, Israel\label{inst:0214}
\and Thales Services for CNES Centre Spatial de Toulouse, 18 avenue Edouard Belin, 31401 Toulouse Cedex 9, France\label{inst:0216}
\and Telespazio for CNES Centre Spatial de Toulouse, 18 avenue Edouard Belin, 31401 Toulouse Cedex 9, France\label{inst:0217}
\and University of Turin, Department of Physics, Via Pietro Giuria 1, 10125 Torino, Italy\label{inst:0221}
\and University of Maryland, College Park, MD, USA\label{inst:0227}
\and EURIX S.r.l., Corso Vittorio Emanuele II 61, 10128, Torino, Italy\label{inst:0228}
\and Institute of Physics, Ecole Polytechnique F\'ed\'erale de Lausanne (EPFL), Observatoire de Sauverny, 1290 Versoix, Switzerland\label{inst:0229}
\and Sydney Institute for Astronomy, School of Physics, University of Sydney, NSW 2006, Australia\label{inst:0230}
\and SSC Space for European Space Agency (ESA), European Space Astronomy Centre (ESAC), Camino bajo del Castillo, s/n, 28692 Villanueva de la Ca\~{n}ada, 28692 Madrid, Spain\label{inst:0247}
\and University of Turin, Department of Computer Sciences, Corso Svizzera 185, 10149 Torino, Italy\label{inst:0250}
\and Dpto. de Matem\'{a}tica Aplicada y Ciencias de la Computaci\'{o}n, Univ. de Cantabria, ETS Ingenieros de Caminos, Canales y Puertos, Avda. de los Castros s/n, 39005 Santander, Spain\label{inst:0254}
\and DIO, Observatoire de Paris, Universit\'{e} PSL, CNRS, 61 avenue de
l'Observatoire, 75014 Paris, France\label{inst:0255}
\and Monash University, 10 College Walk, Monash University, Clayton, VIC 3800, Australia\label{inst:0258}
\and Center for Computational Astrophysics, Flatiron Institute, 162 Fifth Ave, New York, NY 10010, USA\label{inst:0259}
\and IRA, Medicina Radio Astronomical Station, INAF, Via Fiorentina 3513, 40059, Medicina (BO), Italy\label{inst:0264}
\and Universidad Andres Bello, Facultad de Ciencias Exactas, Departamento de Ciencias F\'{\i}sicas - Instituto de Astrof\'{\i}sica, Fernandez Concha 700, Las Condes, Santiago, Chile\label{inst:0268}
\and Centre d’Etudes et de Recherche de Grasse (CERGA), ACRI-ST, Avenue Nicolas Copernic, Grasse, 06130, Provence-Alpes-C\^{o}te-d’Azur, France\label{inst:0281}
\and University of Turin, Mathematical Department "G.Peano", Via Carlo Alberto 10, 10123 Torino, Italy\label{inst:0283}
\and Department of Physics and Astronomy, Johns Hopkins University, Baltimore, MD 21218, USA\label{inst:0284}
\and University of Antwerp, Onderzoeksgroep Toegepaste Wiskunde, Middelheimlaan 1, 2020 Antwerp, Belgium\label{inst:0288}
\and INAF - Osservatorio Astronomico di Capodimonte, Via Moiariello 16, 80131, Napoli, Italy\label{inst:0291}
\and Istituto Nazionale di Fisica Nucleare (INFN) -- Sezione di Napoli, Complesso Universitario di Monte Sant'Angelo, Edificio G, Via Cinthia, 80126 Napoli, Italy\label{inst:0292}
\and Instituto de Astronomia, Geof\`{i}sica e Ci\^{e}ncias Atmosf\'{e}ricas, Universidade de S\~{a}o Paulo, Rua do Mat\~{a}o, 1226, Cidade Universitaria, 05508-900 S\~{a}o Paulo, SP, Brazil\label{inst:0293}
\and State Secretariat for Education, Research and Innovation (SERI), Switzerland\label{inst:0303}
\and Department of Astronomy, California Institute of Technology, 1200 E. California Blvd., Pasadena, CA 91125, USA\label{inst:0308}
\and Department of Astrophysics, American Museum of Natural History, New York, NY, USA\label{inst:0316}
\and School of Physics and Astronomy, Tel Aviv University, Tel Aviv 6997801, Israel\label{inst:0317}
\and Dipartimento di Fisica "Ettore Pancini'', Universit\`{a} di Napoli Federico II, Via Cintia 80126, Naples, Italy\label{inst:0318}
\and Ru{\dj}er Bo\v{s}kovi\'{c} Institute, Bijeni\v{c}ka cesta 54, 10000 Zagreb, Croatia\label{inst:0319}
\and Finnish Centre for Astronomy with ESO, University of Turku, FI-20014 Turku, Finland\label{inst:0321}
\and Universit\'{e} C\^{o}te d'Azur, Observatoire de la C\^{o}te d'Azur, CNRS, Laboratoire G\'{e}oazur, Bd de l'Observatoire, CS 34229, 06304 Nice Cedex 4, France\label{inst:0325}
\and IMCCE, Observatoire de Paris, Universit\'{e} PSL, CNRS, Sorbonne Universit{\'e}, Univ. Lille, 77 av. Denfert-Rochereau, 75014 Paris, France\label{inst:0326}
\and Istituto di Astrofisica e Planetologia Spaziali, Istituto Nazionale di Astrofisica, via del Fosso del Cavaliere, 100, Rome, Italy\label{inst:0334}
\and Institute of Astrophysics, FORTH, Crete, Greece\label{inst:0341}
\and Barcelona Supercomputing Center (BSC), Pla\c{c}a Eusebi G\"{u}ell 1-3, 08034-Barcelona, Spain\label{inst:0342}
\and Center for Astrophysics and Cosmology, University of Nova Gorica, Vipavska 13, 5000 Nova Gorica, Slovenia\label{inst:0344}
\and Escola de Enxe\~{n}ar\'{i}a de Telecomunicaci\'{o}n, Universidade de Vigo, Campus Lagoas-Marcosende, 36310 Vigo, Galicia, Spain\label{inst:0347}
\and Asteroid Engineering Laboratory, Lule\aa{} University of Technology, Box 848, 981 28 Kiruna, Sweden\label{inst:0350}
\and Departamento de Astrof\'{i}sica, Centro de Astrobiolog\'{i}a (CSIC-INTA), ESA-ESAC. Camino Bajo del Castillo s/n. 28692 Villanueva de la Ca\~{n}ada, Madrid, Spain\label{inst:0356}
\and Kapteyn Astronomical Institute, University of Groningen, Landleven 12, 9747 AD Groningen, The Netherlands\label{inst:0359}
\and IAC - Instituto de Astrofisica de Canarias, Via L\'{a}ctea s/n, 38200 La Laguna S.C., Tenerife, Spain\label{inst:0360}
\and Department of Astrophysics, University of La Laguna, Via L\'{a}ctea s/n, 38200 La Laguna S.C., Tenerife, Spain\label{inst:0361}
\and Millennium Institute of Astrophysics, Nuncio Monse\~{n}or Sotero Sanz 100, Of. 104, Providencia, Santiago, Chile\label{inst:0366}
\and French-Chilean Laboratory for Astronomy, IRL 3386, CNRS and U. de Chile, Casilla 36-D, Santiago, Chile\label{inst:0380}
\and Las Cumbres Observatory, 6740 Cortona Drive Suite 102, Goleta, CA 93117, USA\label{inst:0387}
\and Astronomical Observatory, University of Warsaw, Al. Ujazdowskie 4, 00-478 Warszawa, Poland\label{inst:0388}
\and SYRTE, Observatoire de Paris, Universit\'{e} PSL, CNRS, Sorbonne Universit\'{e}, LNE, 61 avenue de l'Observatoire 75014 Paris, France\label{inst:0390}
\and Kavli IPMU (WPI), UTIAS, The University of Tokyo, Kashiwa, Chiba 277-8583, Japan\label{inst:0393}
\and Universit\'{e} Rennes, CNRS, IPR (Institut de Physique de Rennes) - UMR 6251, 35000 Rennes, France\label{inst:0397}
\and University of Chinese Academy of Sciences, No.19(A) Yuquan Road, Shijingshan District, Beijing 100049, People's Republic of China\label{inst:0406}
\and Department of Experimental Physics, Institute of Physics, University of Szeged, D\'{o}m t\'{e}r 9, 6720 Szeged, Hungary\label{inst:0414}
\and Astrophysics Research Institute, Liverpool John Moores University, 146 Brownlow Hill, Liverpool L3 5RF, United Kingdom\label{inst:0423}
\and Institut f\"{u}r Theoretische Astrophysik, Zentrum f\"{u}r Astronomie der Universit\"{a}t Heidelberg, M\"{o}nchhofstr. 12-14, 69120 Heidelberg, Germany\label{inst:0427}
\and Institut de Recherche en Astrophysique et Plan\'{e}tologie (IRAP), CNRS, CNES, Universit\'{e} de Toulouse, France\label{inst:0430}
\and Quasar Science Resources, S.L. for European Space Agency (ESA), European Space Astronomy Centre (ESAC), Camino bajo del Castillo, s/n, 28692 Villanueva de la Ca\~{n}ada, 28692 Madrid, Spain\label{inst:0440}
\and Astronomical Institute, Faculty of Mathematics and Physics, Charles University, V Hole\v{s}ovi\v{c}k{\'a}ch 2, 180 00 Prague, Czech Republic\label{inst:0443}
\and ELTE E\"{o}tv\"{o}s Lor\'and University, Gothard Astrophysical Observatory, 9700, Szombathely, Szent Imre H. st. 112, Hungary\label{inst:0447}
\and SII for CNES Centre Spatial de Toulouse, 18 avenue Edouard Belin, 31401 Toulouse Cedex 9, France\label{inst:0450}
\and Institute of Physics and Astronomy, ELTE E\"{o}tv\"{o}s Lor\'and University, H-1117, P\'azm\'any P\'eter s\'et\'any 1A, Budapest, Hungary\label{inst:0457}
\and Dribia Data Research S.L., Pg. de Gr\`acia, 55, 3r 4a, 08007 Barcelona\label{inst:0460}
\and Departamento de F\'{i}sica, Universidad T\'{e}cnica Federico Santa Mar\'{i}a, Vicu\~{n}a Mackenna 3939, San Joaqu\'{i}n, Santiago de Chile, Chile\label{inst:0474}
\and Department of Computer Science and Applied Mathematics, Weizmann Institute of Science, Rehovot 7610001, Israel\label{inst:0480}
\and GEPI, Observatoire de Paris, Universit\'{e} PSL, CNRS, 5 Place Jules Janssen, 92190 Meudon, France\label{inst:0501}
\and F.R.S.-FNRS, Rue d'Egmont 5, 1000 Brussels, Belgium\label{inst:0505}
\and Villanova University, Department of Astrophysics and Planetary Science, 800 E Lancaster Avenue, Villanova PA 19085, USA\label{inst:0506}
\and INAF - Osservatorio Astronomico di Brera, via E. Bianchi, 46, 23807 Merate (LC), Italy\label{inst:0508}
\and National Astronomical Observatory of Japan, 2-21-1 Osawa, Mitaka, Tokyo 181-8588, Japan\label{inst:0510}
\and Departamento de F\'{\i}sica, Ingenier\'{\i}a de Sistemas y Teor\'{\i}a de la Se\~{n}al, Universidad de Alicante, Carr. San Vicente del Raspeig, s/n, 03690 San Vicente del Raspeig, Alicante, Spain\label{inst:0541}
\and Telespazio Germany for European Space Agency (ESA), European Space Operations Centre (ESOC), Robert-Bosch Strasse 5, 64293 Darmstadt, Germany\label{inst:0553}
\and Department of Particle Physics and Astrophysics, Weizmann Institute of Science, Rehovot 7610001, Israel\label{inst:0554}
\and Centre de Donn\'{e}es Astronomique de Strasbourg, Strasbourg, France\label{inst:0556}
\and Department of Systems Innovation, University of Tokyo, Tokyo, 113-8656, Japan\label{inst:0558}
\and Research Software Engineering, Newcastle University, Newcastle upon Tyne,  NE4 5TG, England, United Kingdom\label{inst:0563}
\and Astrophysics Group, Department of Physics and Astronomy, University of Exeter, Exeter EX4 4QL, United Kingdom\label{inst:0564}
\and naXys, Department of Mathematics, University of Namur, Rue de Bruxelles 61, 5000 Namur, Belgium\label{inst:0571}
\and Harvard-Smithsonian Center for Astrophysics, 60 Garden St., MS 15, Cambridge, MA 02138, USA\label{inst:0572}
\and H H Wills Physics Laboratory, University of Bristol, Tyndall Avenue, Bristol BS8 1TL, United Kingdom\label{inst:0579}
\and Escuela Superior de Ingenier\'{i}a y Tecnolog\'{i}a - Universidad Internacional de la Rioja, Spain\label{inst:0586}
\and Applied Physics Department, Universidade de Vigo, 36310 Vigo, Spain\label{inst:0594}
\and Centro de Investigaci\~{o}n Mari\~{n}a, Universidade de Vigo, CIM/GEOMA, 36310 Vigo, Galicia, Spain\label{inst:0595}
\and University of Hertfordshire, Hertfordshire, United Kingdom\label{inst:0601}
\and Astrophysics Division, National Centre for Nuclear Research, Pasteura 7, 02-093, Warsaw, Poland\label{inst:0613}
\and Sorbonne Universit\'{e}, CNRS, UMR7095, Institut d'Astrophysique de Paris, 98bis bd. Arago, 75014 Paris, France\label{inst:0615}
\and Department of Earth and Planetary Sciences, Tel Aviv University, Tel Aviv 6997801, Israel\label{inst:0616}
}
\vfill
 
   \date{ }

\abstract
{
\gaia Data Release 4 (DR4) includes \gcrf4, a catalogue of 2\,827\,696 quasars with high-quality 
astrometric data that define the celestial reference frame of \gdr{4}. The measured parallaxes and 
proper motions of quasars are important indicators of possible systematic errors in the \gaia 
astrometry, but could also encode interesting astrophysical information.
   }
{
We examine the proper motions of the \gcrf4 sources for three possible global patterns: 
the pattern due to the acceleration of the Solar System barycentre with respect to the rest frame of 
the Universe; the pattern of distance-dependent cosmological proper motions caused by the 
motion of the Solar System relative to the Cosmic Microwave Background;
and the pattern due to long-period gravitational waves.
    }
{
The patterns may be revealed by a general fit of vector spherical harmonics (VSH) to the vector field of proper motions (together with some ad hoc parameters for the distance-dependent terms). We demonstrate the consistency of the results with respect to the maximum VSH degree of the fit, as well as with respect to the magnitudes and colours of the sources.
    }
{
      Our best estimate of the acceleration of the Solar System with respect to the rest-frame of quasars derived from \gdr4 astrometry is $(2.69 \pm 0.06)\times 10^{-10}\,{\rm m}\,{\rm s}^{-2}$ towards $\alpha=268.5\degr\pm2.3\degr$, $\delta=-32.2\degr\pm1.6\degr$. This corresponds to a proper motion amplitude of $5.83\pm0.14\,\mu{\rm as}\,{\rm yr}^{-1}$. Cosmological proper motions are still beyond the reach of \gaia astrometry, but we demonstrate that this effect does not bias our estimate of the Solar System's acceleration. For the unlikely case that a single source of gravitational waves dominates the proper motions of quasars, the 95\% confidence upper limit for the response-weighted energy density component accessible through proper motions is $h_{70}^2\,{\overline\Omega}^s_{\rm gw}\le0.0028$. For the Stochastic Gravitational Wave Background, the 95\% confidence upper limit for the response-weighted energy density is \hbox{$h_{70}^2\,{\overline\Omega}_{\rm gw}\le0.0073$}. Both bounds are valid for GW frequencies $\lesssim6.00$\,nHz.
    }
{}


   \titlerunning{{\textit{Gaia}} Data Release 4 -- Global patterns} 
   \authorrunning{Gaia Collaboration et al.}

   \maketitle
\nolinenumbers

\section{Introduction}
\label{sect-introduction}

An important product of \gaia Data Release 4 (DR4) is \gaia Celestial Reference Frame 4 
(\gcrf{4}), a new catalogue of approximately 2.8 million astrometrically well-behaved 
quasar-like sources \citep{DR4-DPACP-229}. As was the case in the previous \gaia data 
releases \citepads[e.g.][]{2022A&A...667A.148G}, the catalogue of quasars plays several roles. 
It defines the \gaia Celestial Reference Frame by fixing the orientation and rotational state 
of the whole \gaia astrometric catalogue. Quasar astrometry also provides valuable
indications of systematic errors in the parallaxes and proper motions. Finally, global
patterns in the proper motions could encode important astrophysical information, as
discussed by several authors (e.g., \citeads{2016A&A...589A..71B}; \citeads{2021FrASS...8....9K}; 
Sect.~8 of \citeads{2021A&A...649A...9G}). Although the expected patterns have very small 
amplitudes, some of these effects could, at least in principle, be detectable in \gcrf{4}. 

For the present study we have chosen to investigate three global patterns in the quasar
proper motions, namely:
(i) the global spherical dipole due to the acceleration of the Solar System relative to the rest 
frame of remote quasars (\citeads{2011A&A...529A..91T}; \citeads{2021A&A...649A...9G});
(ii) the distance-dependent spherical dipole due to the cosmological proper motions 
(\citeads{1986SvA....30..501K}; \citeads{2020ApJ...890..146P}); 
and (iii) a specific quadrupole-like pattern that can be related to possible low-frequency 
gravitational waves (\citeads{1997ApJ...485...87G}). 
All these patterns have been studied previously using both VLBI and earlier releases of
\gaia astrometry, but the significant improvements brought by \gcrf{4} clearly motivates 
a re-analysis. This will at the same time provide additional insights into the quality and
limitations of the \gdr4 astrometry.

Our analysis of the Solar System acceleration closely follows the framework established in 
\citetads{2021A&A...649A...9G}. The high quality of the \gdr4 astrometry allows us to 
sharpen considerably the various consistency checks of the data compared to what was
possible in \gedr3. The readers should consult \citetads{2021A&A...649A...9G} for a 
historical review and the results obtained by other authors using VLBI astrometry. 
Several authors have investigated a possible dependence of the \gcrf3 proper motions 
on additional parameters, such as redshift, and put some efforts into improving the 
statistical inference concerning the Solar System acceleration, thus looking for hidden 
systematic errors in the data (\citeads{2025NatAs...9.1396M}; \citeads{2026JCAP...06..034K}, \citeads{2026A&A...714A.263N}). These efforts are expected to continue after \gdr4, but 
remain beyond the scope of our current study.

Cosmological proper motion (\citeads{1986SvA....30..501K}; \citeads{2016A&A...589A..71B}), 
sometimes referred to as `secular extragalactic parallax' \citepads{2020ApJ...890..146P}, 
is the expected reflex proper motion of an extragalactic source due to the Solar System's 
motion relative to the Cosmic Microwave Background. Whereas this effect is expected to be 
negligible for distant QSOs, it may be observable for nearby galaxies. The effect was 
discussed in detail already for \gdr2 data \citepads{2020ApJ...890..146P}. A detection of this 
effect could be useful for the calibration of the extragalactic distance scale and to constrain 
the Hubble parameter (\citeads{2019MNRAS.486..145H}; \citeads{2020ApJ...890..146P}; \citeads{2022MNRAS.515.4990F}). Our goal here is to make a first assessment of what can 
be done with the \gcrf4 data and draw the perspective for the final \gdr5, and to assess 
whether the effect could bias the determination of the acceleration of the Solar System.

It is well known that a gravitational wave (GW) propagating through the location of an
observer causes periodic variations in the observed positions of astrometric sources  
(\citeads{1990NCimB.105.1141B}; \citeads{1996ApJ...465..566P}; \citeads{1997ApJ...485...87G}; 
\citeads{2011PhRvD..83b4024B}; \citeads{2018CQGra..35d5005K}; 
\citeads{2018PhRvD..98l4036B}; \citeads{2019PhRvD..99f3002Q}). Based on the seminal 
work of \citetads{1997ApJ...485...87G}, the effect has been used to put constraints on the 
energy density of the Stochastic Gravitational Wave Background (SGWB) using both VLBI and 
\gaia astrometry ({\citeads{2011A&A...529A..91T}; \citeads{2018ApJ...861..113D}; 
\citeads{2023MNRAS.524.3609J}; \citeads{2025ApJ...982L..46D}; \citeads{2026A&A...714A.249A}). 
Recently, the interaction between a GW signal and a \gaia-like astrometric solution has 
been investigated in great detail (\citeads{2025A&A...695A.172G}; 
\citeads{2026PhRvD.113d3021G}; \citealt{GeyerGW2026}). The goal of the present discussion 
of possible GW signals in the quasar proper motions is to give an upper estimate of the GW 
energy density from the \gcrf4 data, in which the effects of the \gaia astrometric solution
are taken into account. This aspect was not considered in the theoretical publications cited above.

The paper is organised as follows. Section~\ref{sect-selection} describes the \gcrf4 sources 
used in this study and summarises their main characteristics. Section~\ref{sect-vsh} gives a 
brief overview of the mathematical framework of the vector spherical harmonics (VSH) that are used 
for the main calculations in this study. Section~\ref{sect-acceleration} is devoted to the 
measurement of the Solar System acceleration using the \gcrf4 data. Both the strict quantitative 
results of the VSH fits and simple illustrative statistics are discussed.  
Cosmological proper motion is discussed in Sect.~\ref{sect-cp}, where we 
argue that the effect, while still unreachable in \gdr4, does not bias our 
fit of the acceleration of the Solar System. In Sect.~\ref{sect-gw} we discuss the detection 
of the proper motion patterns due to possible low-frequency gravitational waves in the \gcrf4 data. 
Conclusions are formulated in Sect.~\ref{sect-conclusions}.
Two appendices provide additional information. In Appendix~\ref{sect-badfiltering} we illustrate
how an inappropriate filtering of the data could easily bias the fitting parameters, even though
they are well below the data noise level. In Appendix~\ref{sect-gwpms} we discuss the astrometric
effects in the quasar proper motions due to a GW signal. Appendix~\ref{sect-noise} describes
statistical inference procedures for estimating the GW energy density, based on proper motion measurements.

\section{Selection of quasars for this study}
\label{sect-selection}

\begin{figure*}[h!]
\begin{center}
\includegraphics[width=0.48\hsize]{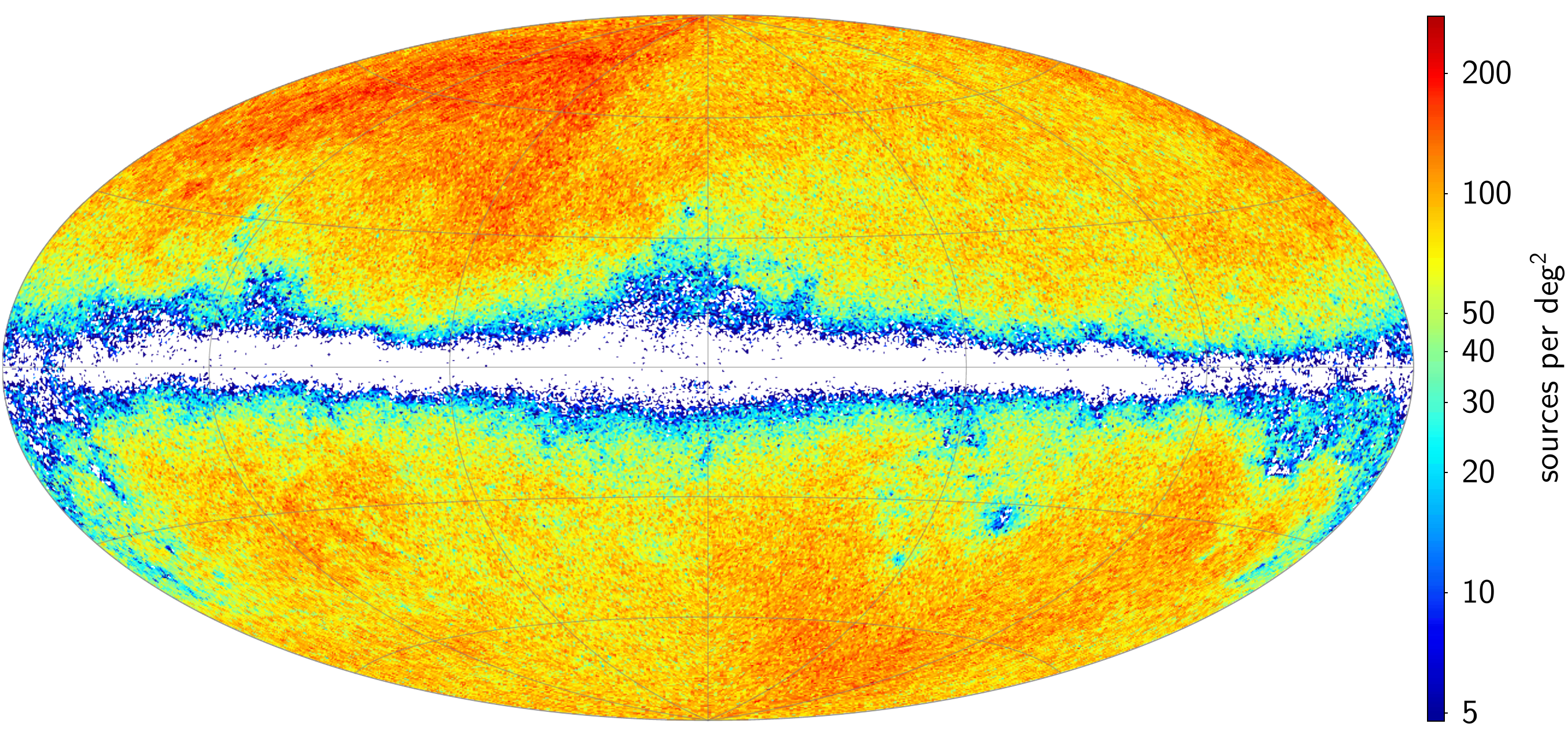}
  \hbox to 5mm{}
\includegraphics[width=0.48\hsize]{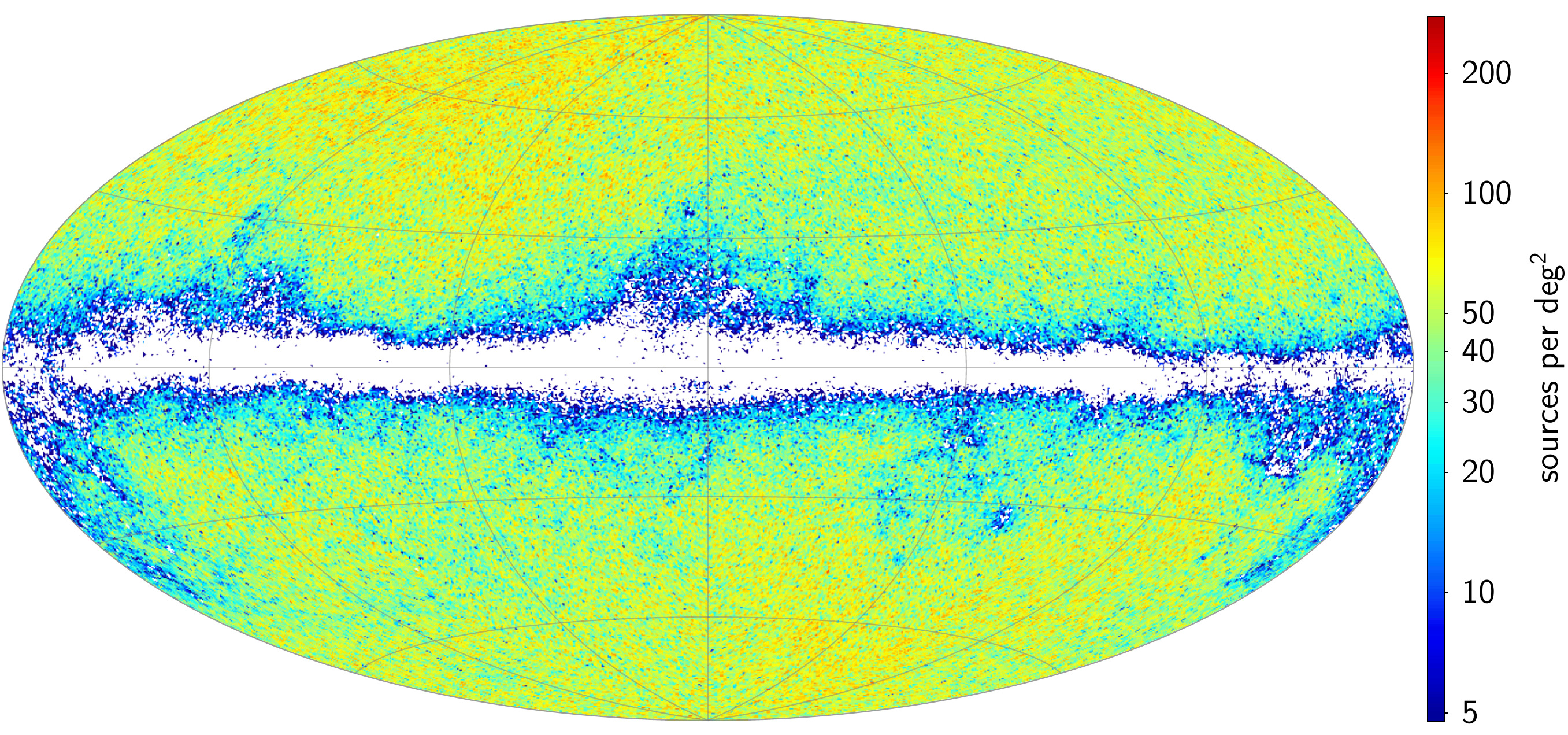}  
  \caption{Sky distribution of the \gcrf{4} sources. The plots show the density of sources 
  per square degree computed at HEALPix level 7 (pixel size $\simeq 0.210$\,deg$^2$). 
  \textit{Left:} density of all 2\,827\,696 \gcrf{4} sources. \textit{Right:} density of the 
  1\,677\,317 sources with $G^*\le20.5$. These and all following full-sky maps use a 
  Hammer--Aitoff projection in galactic coordinates with $l = b = 0$ at the centre,
  north up, and $l$ increasing from right to left.}
\label{fig:all-density-galactic}
\end{center}
\end{figure*}

\begin{figure*}[h!]
\begin{center}
\includegraphics[width=0.48\hsize]{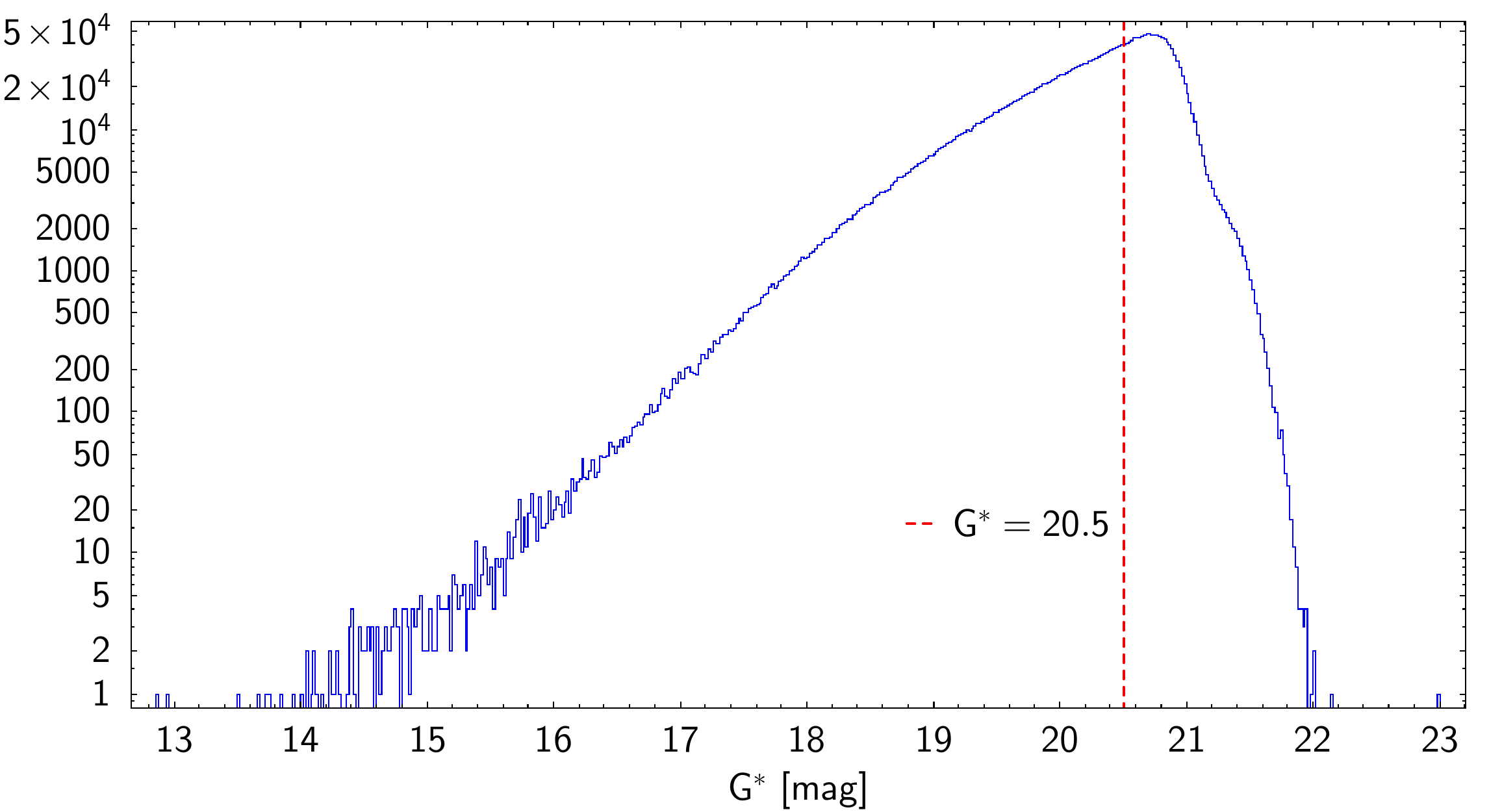}
  \hbox to 3mm{}
\includegraphics[width=0.48\hsize]{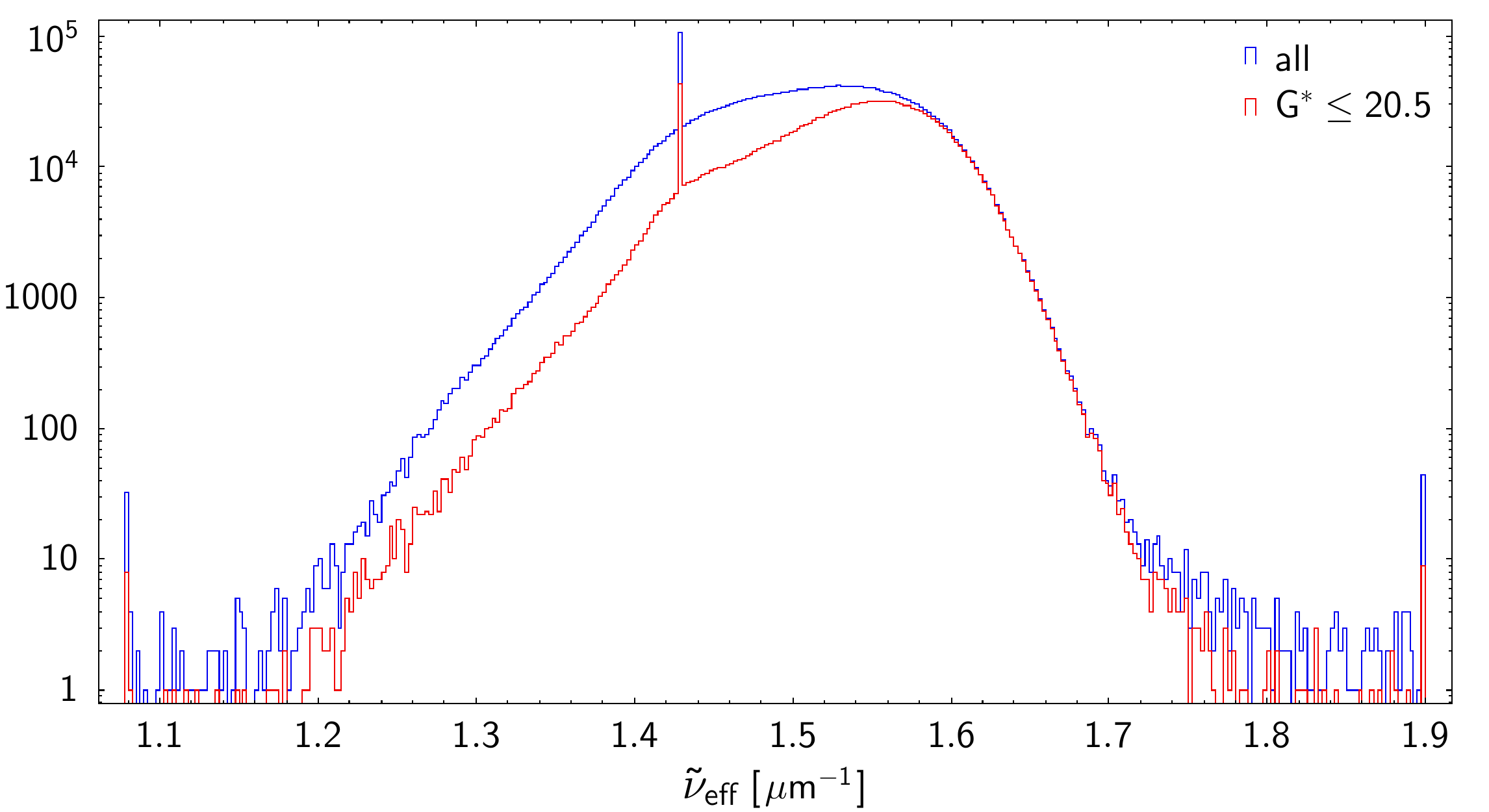}
\caption{\textit{Left:} histogram of the magnitudes ($G^*$) of the \gcrf{4} sources.
    \textit{Right:} histograms of the colours (expressed as the effective
    wavenumber $\tilde\nu_{\rm eff}=\gacs{nu\_eff\_used\_in\_astrometry}$ used in the
    astrometric processing) of the \gcrf{4} sources. 
    The peak at $\tilde\nu_{\rm eff}=1.43\,\mu{\rm m}^{-1}$ 
    corresponds to the sources for which the default value $1.43\,\mu{\rm m}^{-1}$ was used.}
\label{fig:gstar-pseudocolour-hist}
\end{center}
\end{figure*}

\begin{table*}
  \caption{Characteristics of the \gcrf{4}\ sources.   
\label{tab:gaiacrf4-characteristics}}
\footnotesize\setlength{\tabcolsep}{6pt}
\begin{center}
\begin{tabular}{lrrrrrr}
\hline\hline
\noalign{\smallskip}
quantity & unit & {\rm min} & $Q_{0.25}$ & $Q_{0.50}$ & $Q_{0.75}$ & ${\rm max}$ \\[2pt]
\hline
\noalign{\medskip}
\multicolumn{7}{l}{all: 2\,827\,696 sources }\\[5pt]
$G^*$ & mag                             & 12.87 & 19.83 & 20.36 & 20.70 & 22.99 \\
$\tilde\nu_{\rm eff}$ & $\mu{\rm m}^{-1}$ & 1.080 & 1.462 & 1.512 & 1.555 & 1.900 \\
$\sigma_{\mu_{\alpha*}}$ & $\mu$as/yr        & 0.32 & 145.72 & 257.78 & 496.38 & 18185.05 \\
$\sigma_{\mu_{\delta}}$ & $\mu$as/yr       & 0.40 & 134.09 & 232.95 & 452.28 & 17067.30\\
$\rho_{\mu_{\alpha*},\ \mu_\delta}$ & -- & $-$0.995 & $-$0.154 & 0.017 & 0.197 & 0.998\\[1pt]
$\gacs{astrometric\_gof\_al}$ & --          & $-$21.322 & $-$0.317 & 0.428 & 1.424 & 521.710 \\[5pt]
\hline
\noalign{\smallskip}
\multicolumn{7}{l}{$G^*\le20.5$: 1\,677\,317 sources}  \\[5pt]
$G^*$ & mag                             & 12.87 & 19.47 & 19.95 & 20.26 & 20.50 \\
$\tilde\nu_{\rm eff}$ & $\mu{\rm m}^{-1}$ & 1.080 & 1.496 & 1.539 & 1.573 & 1.900 \\
$\sigma_{\mu_{\alpha*}}$ & $\mu$as/yr        & 0.32 & 108.15 & 164.02 & 238.80 & 14128.73 \\
$\sigma_{\mu_{\delta}}$ & $\mu$as/yr       & 0.40 & 100.67 & 149.88 & 209.22 & 12502.92\\ $\rho_{\mu_{\alpha*},\ \mu_\delta}$ & -- & $-$0.991 & $-$0.128 & 0.019 & 0.178 & 0.987 \\[1pt]
$\gacs{astrometric\_gof\_al}$ & --          & $-$21.322 & $-$0.311 & 0.367 & 1.215 & 521.710 \\[2pt] 
\noalign{\smallskip}
\hline
\end{tabular}
\tablefoot{
Here $Q_p$ is the corresponding quantile. We show the quartiles as well as the minimal and maximal values of the corresponding distributions of the magnitude $G^*$, the effective wavenumber $\tilde\nu_{\rm eff}$ used in the IDU processing, the uncertainties $\sigma_{\mu_{\alpha*}}$ and $\sigma_{\mu_{\delta}}$ of the proper motions components in equatorial coordinates, the correlations between these components $\rho_{\mu_{\alpha*},\ \mu_\delta}$, as well as the astrometric quality indicator $\gacs{astrometric\_gof\_al}$ (see Appendix C.1 of \citet{DR4-DPACP-208} for further details). The first group of lines (`all') gives the values for the whole set of \gcrf{4} sources, while the second group of lines shows the same characteristics for sources with $G^*\le20.5$.}
\end{center}
\end{table*}

\begin{figure}[h!]
\begin{center}
\includegraphics[width=1\hsize]{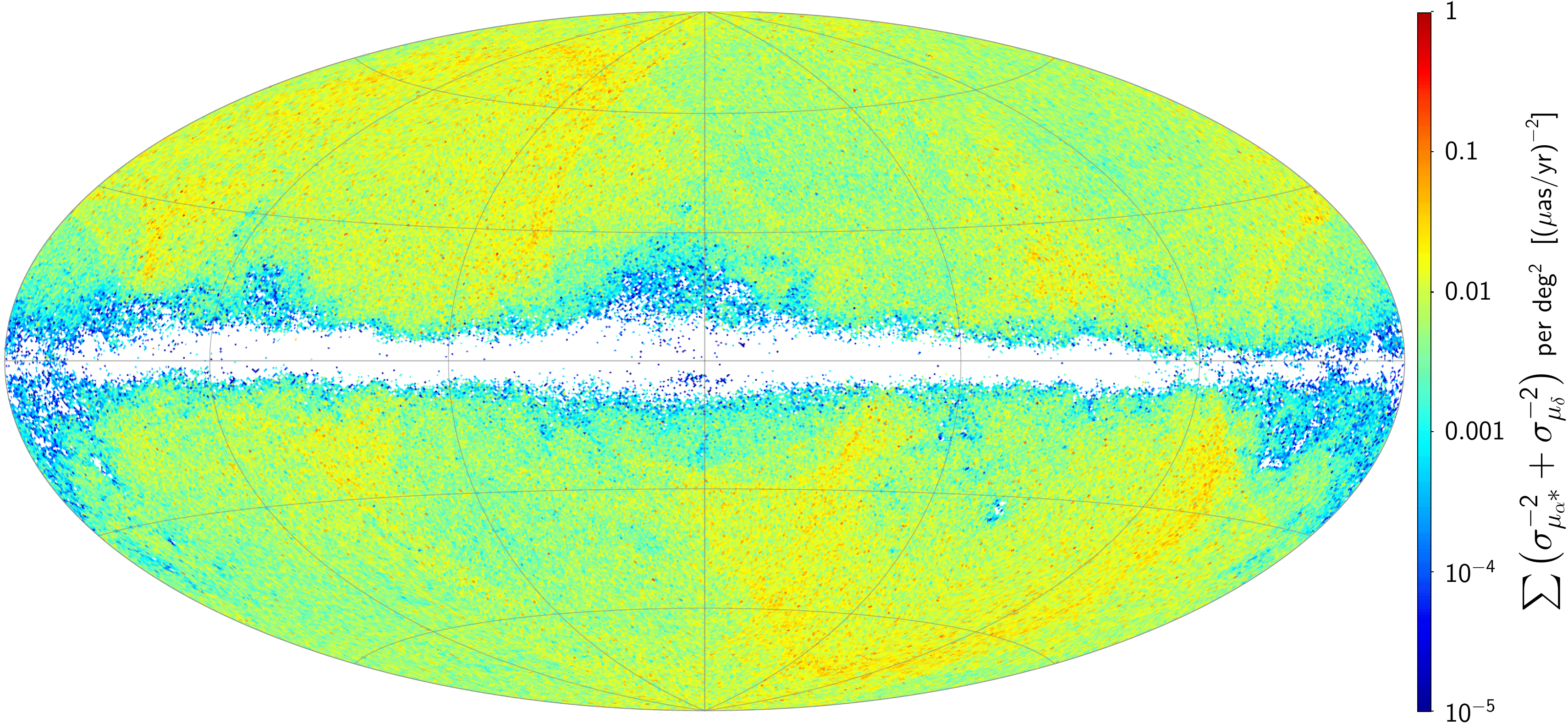}
\caption{Distribution of the statistical weights of the proper motions of the \gaia-CRF4 sources. Statistical weight is calculated as the sum of $\sigma_{\mu_{\alpha*}}^{-2}+\sigma_{\mu_\delta}^{-2}$ in pixels at HEALPix level 7 (pixel size $\sim0.210$ deg$^2$) and normalized to represent the values per square degree.}
\label{fig:all-weight-galactic}
\end{center}
\end{figure}

\gaia Celestial Reference Frame 4 (\gcrf{4}) is a set of sources believed to be quasars with
best-quality astrometric solutions in \gdr4. A detailed description and analysis of \gaia-CRF4 will
be published elsewhere \citep{DR4-DPACP-229}. Here we only briefly discuss the properties 
of the \gcrf4 sources that are important for the purposes of this paper.

In the construction of \gcrf{4} we considered only sources for which the astrometry
was derived in the core astrometric processing pipeline (IDU-AGIS) of \gdr{4}
\citet{DR4-DPACP-208}. In the \gaia Archive\footnote{\url{https://gea.esac.esa.int/archive/}} 
they are available in the table \gacs{gaiadr4.all\_source\_astrometry} with 
$\gacs{astro\_pipeline}=3$. Moreover, only sources with high-confidence, full six-parameters 
astrometric solutions were considered, as given by the additional conditions 
$\gacs{quality\_flag}=0$ and $\gacs{astrometric\_params\_solved}=95$. 

The \gaia-CRF4 sources used in this study can be retrieved from the \gaia Archive 
using the ADQL (astronomical data query language) query:
{\small
\begin{verbatim}
SELECT source_id FROM gaiadr4.gaia_crf4 
   WHERE in_crf4 = 'true'
\end{verbatim}
}
\noindent
which returns the \gdr{4} source identifiers of all 2\,827\,696 sources belonging to \gaia-CRF4. 
These sources were selected from the results of \gaia-internal classifiers as published in \gdr{4} 
(\citealt{DR4-DPACP-205,DR4-DPACP-258,DR4-DPACP-267,DR4-DPACP-237}; see also 
\citeads{2026A&A...711A..62J} and the online documentation of \gdr{4}), as well as from 
the cross-matches of the main \gdr{4} astrometric solution with a large number of external 
quasar catalogues. The candidate sources were filtered using \gdr{4} astrometry in a two-stage 
astrometric filtering similar to that used for \gaia-CRF3 \citepads{2022A&A...667A.148G}, 
but with several improvements and innovations (see \citealt{DR4-DPACP-229} for a detailed description).

The \gaia Archive table~\gacs{gaiadr4.gaia\_crf4} contains additional information on the 
\gcrf{4} sources, 
for example which \gaia classifiers and/or which external catalogues contain a particular source. 
The additional table \gacs{gaiadr4.gaia\_crf4\_external\_names} gives the names under which 
each source is known in other catalogues. Astrometric and photometric information for the 
\gcrf{4} sources can be obtained using the queries
{\small
\begin{verbatim}
SELECT asa.*, crf.*
    FROM gaiadr4.all_source_astrometry AS asa
    JOIN gaiadr4.gaia_crf4 AS crf
    USING (source_id)
\end{verbatim}
}
\noindent
and
{\small
\begin{verbatim}
SELECT asp.*
   FROM gaiadr4.all_source_photometry AS asp
   JOIN gaiadr4.gaia_crf4 AS crf
   USING (source_id)
\end{verbatim}
}
\noindent
The resulting tables can obviously be merged. Below we use the magnitude and colour of 
the sources for illustrations and statistical purposes. For the magnitude, we use $G^*$ as 
defined in Sect.~7.1 of \citet{DR4-DPACP-208}: $G^*$ is equal to $\gacs{phot\_g\_mean\_mag}$ 
when available with $\gacs{unreliable\_g} = \text{false}$ in the 
$\gacs{gaiadr4.all\_source\_photometry}$ table, and equal to $\gacs{raw\_g\_mean\_mag}$ 
from the $\gacs{gaiadr4.all\_source\_astrometry}$ table for all other sources. 
(Only 1144 \gcrf{4} sources have $\gacs{unreliable\_g} = {\rm true}$). 
Colour information is provided by the parameter $\gacs{nu\_eff\_used\_in\_astrometry}$,
which is the effective wavenumber $\tilde\nu_{\rm eff}$ used in the IDU processing 
(see Sect.~2.3 of \citealt{DR4-DPACP-208}). 86\,616 \gcrf{4} sources have the default
value $\tilde\nu_{\rm eff}=1.43\,\mu{\rm m}^{-1}$.

We now present some statistics of the properties of the \gcrf{4} sources. We consider 
the full set of 2\,827\,696 sources and the subset of 1\,677\,317 sources with
$G^*\le20.5$. The motivation for selecting this subset separately will become clear below.
The sky density of the \gcrf{4} sources is shown in Fig.~\ref{fig:all-density-galactic}. The 
density can reach $\sim$200 sources per square degree but with strong variations. 
The low-density regions agree well with the areas of high galactic extinction. Yet \gcrf{4} has significantly more sources near the galactic plane than \gcrf{3}: 14\,510 sources have 
$\left|\,\sin b\,\right|<0.1$ (where $b$ is the galactic latitude), compared with 293 sources
in \gcrf{3}. 
Figure~\ref{fig:gstar-pseudocolour-hist} shows the distributions of the magnitude 
and effective wavenumber of the samples. Additional numerical 
characteristics are given in Table~\ref{tab:gaiacrf4-characteristics}. 
Comparing the median values of $\sigma_{\mu_{\alpha*}}$ and $\sigma_{\mu_\delta}$ in 
Table~\ref{tab:gaiacrf4-characteristics} with the values given in Table~1 of 
\citet{2021A&A...649A...9G} for \gcrf3, it is seen that the uncertainties in proper motion 
have been improved by more than a factor 2 (given that 90\% of the \gcrf{3} sources 
have $G<20.8$). This opens new possibilities to explore the proper motion patterns 
discussed above.

Although the VSHs are mathematically orthogonal on the sphere, the VSH coefficients obtained 
in a least-squares fit to a finite set of vectors on the sphere are in general correlated. 
The correlations depend strongly on the distribution of statistical weight over the sky, and 
for inhomogeneous data they increase rapidly in magnitude with the VSH degree. 
A roughly homogeneous weight distribution is thus desirable, but in practice impossible 
to achieve in the optical. Figure~\ref{fig:all-weight-galactic} shows the distribution of the 
statistical weight in proper motion for the \gcrf{4} sources. Comparing with the 
corresponding Fig.~4 of \citet{2021A&A...649A...9G} it is clear that the homogeneity 
has improved since \gcrf{3}. The VSH fits using the \gcrf{4} data 
are therefore expected to be more stable than was the case with the \gcrf{3} data, for example 
in terms of the sensitivity to the choice of the maximal degree of the VSH expansion. 
It can be noted that the relative contribution in weight from quasars with $G^*>20.5$ 
is very small: their statistical weight per square degree does not exceed 
0.0035\,$(\mu{\rm as}\,{\rm yr}^{-1})^{-2}$, which is virtually invisible in 
Fig.~\ref{fig:all-weight-galactic}.


\section{Mathematical tools}
\label{sect-vsh}

To study the global patterns in the proper motions of quasars, we use the expansion of the vector field of proper motions into vector spherical harmonics (VSH). Here we summarize the main features of this method. The theory of the VSH expansion is discussed in great details in \citetads{2012A&A...547A..59M}. We use the notations and definitions given in that work. The real-valued vector field of proper motions is defined as $\vec{\mu}(\alpha,\delta)=\mu_{\alpha*}\,\vec{e}_\alpha+\mu_\delta\,\vec{e}_\delta$, where $\vec{e}_\alpha$ and $\vec{e}_\delta$ are unit vectors in the
local triad as in Fig.~1 of \citetads{2012A&A...547A..59M}. The VSH representation of this vector field reads
\begin{equation}\label{Vexpandreal}
\begin{split}
 \vec{\mu}(\alpha,\delta) &=  \sum_{l=1}^{l_{\rm max}}\,\Biggl(
t_{l0} \vec{T}_{l0} + s_{l0} \vec{S}_{l0}\\
&\quad
+ 2\sum_{m=1}^{l}\, \left(t^{\Re}_{lm} \vec{T}^{\Re}_{lm} -  t^{\Im}_{lm} \vec{T}^{\Im}_{lm}
+s^{\Re}_{lm} \vec{S}^{\Re}_{lm} -  s^{\Im}_{lm} \vec{S}^{\Im}_{lm}
\right)\Biggr)\,,
\end{split}
\end{equation}
\noindent
where $\vec{T}_{lm}(\alpha,\delta)$ and $\vec{S}_{lm}(\alpha,\delta)$ are the toroidal and 
spheroidal VSH of degree $l$ and order $m$, while $t_{lm}$ and $s_{lm}$ are the corresponding 
coefficients; superscripts $\Re$ and $\Im$ denote the real and imaginary parts of the 
corresponding complex quantities. \citetads{2012A&A...547A..59M} give further details on 
the definitions of all these quantities. The coefficients $t_{lm}^\Re$, $t_{lm}^\Im$, $s_{lm}^\Re$, 
and $s_{lm}^\Im$ are real numbers that should be fitted to the data using a least-squares fit 
(we note that $t_{l0}=t_{l0}^\Re$ and $t_{l0}^\Im=0$, and analogously for the spheroidal 
coefficients $s_{l0}$). For degree $l$ there are $2\,(2l+1)$ coefficients and for all degrees 
$l\le l_{\rm max}$ there are $2 l_{\rm max} ( l_{\rm max}+2)$ coefficients to determine. 
The least-squares determination of the coefficients takes into account both the statistical 
uncertainties of the proper motion components and the correlations between these components. 
The mathematical details of the VSH fit are given in Appendix~E of \citet{2022A&A...667A.148G}. 
In particular, Appendix~E.3 of that paper describes the algorithm for outlier detection and 
elimination that was also used here. This algorithm has a `clip limit' parameter $\kappa$, 
which is always set to $\kappa=3$ in the VSH fits discussed in this work (see, however, 
Appendix~\ref{sect-badfiltering} for its effect on the estimates of the glide).

Two coordinate systems play a role in our analysis: equatorial (ICRS) coordinates 
$(\alpha,\delta)$,
which are the primary coordinates for the \gaia products, and galactic coordinates $(l,b)$, 
important for the galactic dynamics and in which the \gcrf{4} sources have a more 
symmetric distribution. For the transformation between the ICRS and galactic 
coordinates we adopt the rotation given in Sect.~1.5.3, Vol.~1 of \citetads{ESA1997}:
\begin{equation}
\begin{pmatrix}f_X\\ f_Y\\ f_Z\end{pmatrix}=\ve{R}_g\,\begin{pmatrix}f_x\\ f_y\\ f_z\end{pmatrix}\,,
\end{equation}
where
\begin{equation}
\ve{R}_g=\ve{R}_z(-l_\Omega)\,\ve{R}_x(\pi/2-\delta_G)\,\ve{R}_z(\pi/2+\alpha_G)\,.
\end{equation}
Here, $(f_x,f_y,f_z)$ and $(f_X,f_Y,f_Z)$ are the components of a vector $\ve{f}$ in equatorial 
and galactic coordinates, and $\ve{R}_x$ and $\ve{R}_z$ are the standard rotational matrices 
around axes $x$ and $z$,
\begin{eqnarray}
  &&\ve{R}_x(\epsilon)=\begin{pmatrix}1&0&0\\
0&\cos\epsilon&\sin\epsilon\\
0&-\sin\epsilon&\cos\epsilon \end{pmatrix}\,,
\label{rotation-x}
  \\
  &&\ve{R}_z(\epsilon)=\begin{pmatrix}\cos\epsilon& \sin\epsilon&0\\
-\sin\epsilon&\cos\epsilon&0\\
0&0&1\end{pmatrix}\,.
  \label{rotation-z}
\end{eqnarray}
$\alpha_G=192.85948\degr$ and $\delta_G=+27.12825\degr$ are the ICRS coordinates 
of the north galactic pole and $l_\Omega =32.93192\degr$ is the galactic longitude of 
the ascending node of the galactic equatorial plane on the ICRS equator. 
The three angles are defining constants and their values should be considered as exact.

Given a set of VSH coefficients of degree $l$ in equatorial coordinates, one can transform 
them into the corresponding set of VSH coefficients of the same degree, but in galactic 
coordinates. This involves the Wigner matrices described in Sect.~3 of 
\citetads{2012A&A...547A..59M}. The covariance matrix for the VSH coefficients obtained 
from the least-squares fit in equatorial coordinates can similarly be transformed into 
a covariance matrix in galactic coordinates using the standard transformation rules for 
covariance matrices. However, we prefer another way to achieve the very same results. 
We transform the proper motions and their covariance matrix into galactic coordinates 
and then fit the VSH expansion directly to these data (obviously, we also need the 
positions of the sources in galactic coordinates).

Whereas the VSH coefficients thus depend on the coordinate system used, the toroidal, 
spheroidal and total powers $P_l^{\rm T}$, $P_l^{\rm S}$, and $P_l=P_l^{\rm T}+P_l^{\rm S}$ 
of degree $l$ are rotationally invariant (see Sect.~5.2 of \citeads{2012A&A...547A..59M}) 
and read:
\begin{eqnarray}
  \label{Pt}
P^{\rm T}_l&=&t_{l0}^2 +2 \sum_{m=1}^{l} \left((t_{lm}^{\Re})^2+(t_{lm}^{\Im})^2\right)\,,  
\\
\label{Ps}
P^{\rm S}_l &=&s_{l0}^2+2 \sum_{m=1}^{l}\ \left(\,(s_{lm}^{\Re})^2+(s_{lm}^{\Im})^2 \right)\,.
\end{eqnarray}
When the VSH coefficients are obtained from a least-squares fit to noisy data, the powers 
computed from Eqs.~(\ref{Pt})--(\ref{Ps}) are biased (overestimated), as discussed in 
Sect.~3.4 of \citetads{2022A&A...667A.148G}. Unbiased estimates of the powers are
obtained as
\begin{eqnarray}
\label{hat-P-l-t}
&&\hat P_l^{\rm T}=P_l^{\rm T}-N_l^{\rm T}\,,\\
\label{hat-P-l-s}
&&\hat P_l^{\rm S}=P_l^{\rm S}-N_l^{\rm S}\,,
\end{eqnarray}  
and the unbiased estimate of the total power is $\hat P_l=\hat P_l^{\rm T}+\hat P_l^{\rm S}$.  
The corrections $N_l^{\rm T}$ and $N_l^{\rm S}$ should be computed using the same 
formulas as for $P_l^{\rm T}$ and $P_l^{\rm S}$, but replacing the VSH coefficients by their 
standard (root-mean-square) uncertainties. Obviously, the unbiased powers are also invariant 
under rotation.

We note that the mean-square value of the signal on the sphere, as represented by the VSH 
coefficients of degree $l$, is given by $P_l$ (or $\hat P_l$ in the unbiased case) divided by $4\pi$.
Another useful measure of the strengths of the toroidal and spheroidal harmonics is the mean 
power per harmonic, or $C^{\rm T}_l = P^{\rm T}_l/(2l + 1)$ and 
$C^{\rm S}_l = P^{\rm S}_l/(2l + 1)$, where $2l+1$ is the number of coefficients of degree $l$.
Unbiased estimates of the mean powers are obtained from  
Eqs.~(\ref{hat-P-l-t})-(\ref{hat-P-l-s}) through division by $2l+1$.


\section{Acceleration of the Solar System}
\label{sect-acceleration}

We obtain the effect of the Solar System acceleration from the VSH fit to the vector field of 
quasar proper motions. However, in \gdr4 this effect dominates any systematics in the 
proper motions so clearly that it is also seen in simple statistics of the proper motions --
something that was out of reach in \gdr3, and we illustrate this with a few examples.

\subsection{Acceleration from the VSH fits}
\label{subsect-acc}

As described in great detail by \citetads{2021A&A...649A...9G}, the spheroidal harmonic 
of degree $l=1$ (known as the `glide') is directly related to the acceleration of the Solar System 
barycentre relative to the rest frame of remote quasars. In that publication, the readers also 
find a historical overview of the problem, the theoretical background, and an overview of 
the modern astrophysical expectation of the value. We recall that the acceleration $\ve{a}$ 
can be computed from the glide vector as $\ve{a}=c\ve{g}$, where $c$ is the velocity of light. The components of the glide vector are obtained from the VSH coefficients as:
\begin{eqnarray}
  g_x&=&-\sqrt{3\over 4\pi}\,s_{1,1}^\Re\,,\\
  g_y&=&+\sqrt{3\over 4\pi}\,s_{1,1}^\Im\,,\\
  g_z&=&+\sqrt{3\over 8\pi}\,s_{1,0}\,.
\end{eqnarray}
These formulas are valid in any coordinate system, so $x$, $y$, $z$ could refer to either
the equatorial of galactic system, provided that the VSHs are defined in the same system.
From Eq.~(\ref{Ps}) we have the rotationally invariant $|\ve{g}|^2=(3/8\pi)P_1^{\rm S}$.

\begin{figure*}[h]
\begin{center}
\includegraphics[width=0.85\hsize]{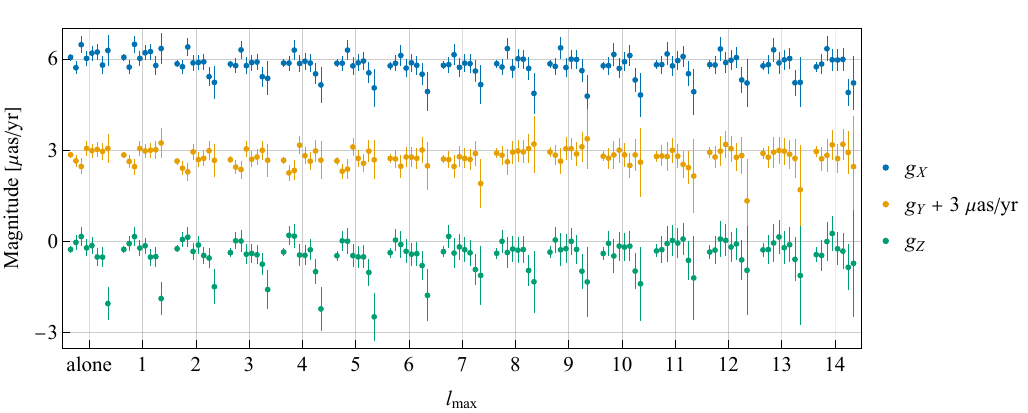}
\caption{Components $g_X$, $g_Y$, and $g_Z$ of the Solar System acceleration in galactic 
coordinates from fits to the proper motions of \gcrf{4} quasars. Values are plotted 
versus the maximal VSH degree $l_{\rm max}$ (`alone' means that only the three glide coefficients 
were fitted). For better visibility $g_Y$ is shifted by $+3\,\mu$as\,yr$^{-1}$. For each 
$l_{\rm max}$ and component, eight values are plotted with their $\pm1\sigma$ 
uncertainties. The leftmost points show the values obtained when all the \gcrf{4} sources are 
used; for the subsequent points the quasars were subdivided by magnitude $G^*$ in
the bins (from left to right)
  $G^*\le18.0$,
  $18.0 < G^* \le 18.5$,
  $18.5 < G^* \le 19.0$,
  $19.0 < G^* \le 19.5$,
  $19.5 < G^* \le 20.0$,
  $20.0 < G^* \le 20.5$,
  $G^*> 20.5$.}
\label{fig:all-split-G*}
\end{center}
\end{figure*}

\begin{figure*}[h]
\begin{center}
\includegraphics[width=0.83\hsize]{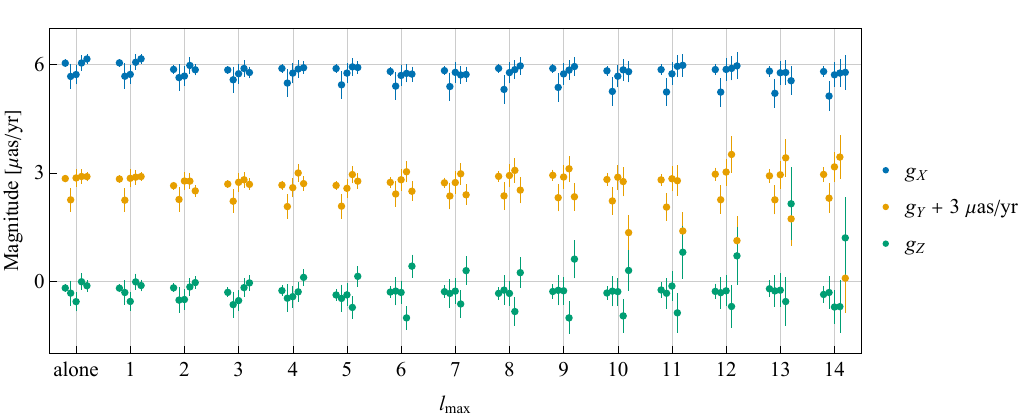}
\caption{Components $g_X$, $g_Y$, and $g_Z$ of the Solar System acceleration in galactic coordinates from fits to the proper motions of \gcrf{4} quasars with $G^* \le 20.5$. 
Values are plotted versus the maximal VSH degree $l_{\rm max}$ (`alone' means that only 
the three glide coefficients were fitted). 
For better visibility $g_Y$ is shifted by $+3\,\mu$as\,yr$^{-1}$. For each 
$l_{\rm max}$ and component, five values are plotted with their $\pm1\sigma$ uncertainties.
The leftmost points is for the whole sample ($G^* \le 20.5$); subsequent points show the results 
for the quartiles in $\tilde\nu_{\rm eff}$ as given in Table~\ref{tab:gaiacrf4-characteristics}.}
\label{fig:all20.5-split-pseudocolor}
\end{center}
\end{figure*}

\begin{figure}[ht!]
\begin{center}
 \includegraphics[width=\hsize]{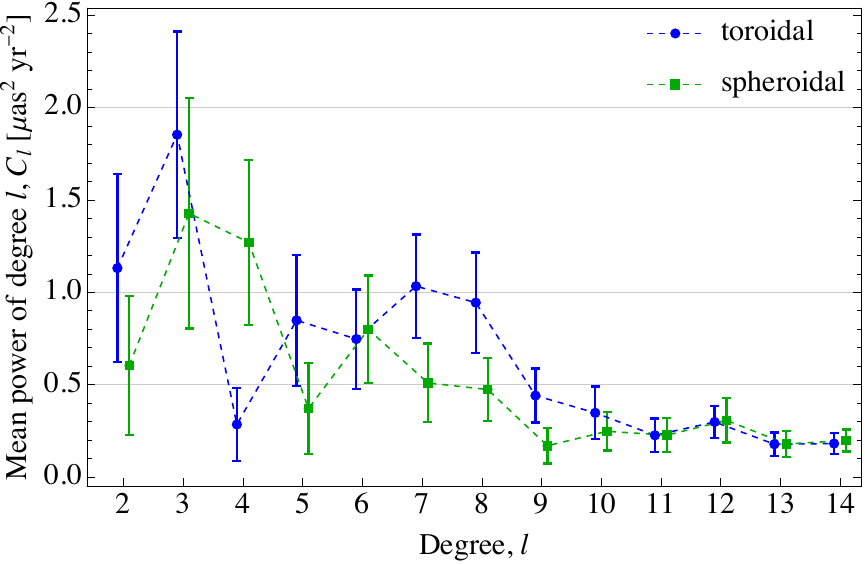}
 \caption{Mean toroidal (blue) and spheroidal (green) powers $C_l^{\rm T}$ and $C_l^{\rm S}$ 
 from a VSH fit to the \gcrf{4} quasars with $G^*\le20.5$. Only powers of orders $2\le l\le 14$ are 
 shown for a VSH fit with $l_{\rm max}=14$. The error bars show the $\pm1\sigma$ uncertainties
 calculated from the full covariance matrix on the assumption that the $2l + 1$ contributing VSH 
 coefficients have Gaussian errors. To enhance visibility, a slight horizontal shift was applied to 
 the plotted points.}
\label{fig:ClTS}
\end{center}
\end{figure}

To begin with, we fit the VSH expansion in Eq.~(\ref{Vexpandreal}) for various $l_{\rm max}$ 
to the full sample of \gcrf{4} quasars, and to subsets in bins of 0.5\,mag in $G^*$. The results 
for the galactic components are given in Fig.~\ref{fig:all-split-G*} versus the maximal degree 
both for the complete sample of 2\,827\,696 sources and for the the different magnitude bins.
For $l_{\rm max}\ge 3$ the values are quite stable and in most cases consistent with
a constant value (per component), to within the corresponding uncertainties. However, for the
faintest sources ($G^*>20.5$) there is a moderate deviation from the other magnitude bins 
and from the full sample. Noting that sources with $G^*>20.5$ show considerably larger 
systematic errors in other studies \citep{DR4-DPACP-208,DR4-DPACP-207}, we decided to 
remove the sources with $G^*>20.5$ from further investigation. Although 40.68\% of the
sources in \gcrf{4} (or 1\,150\,379 sources) have $G^*>20.5$, they only contribute $\sim\!3$\% 
of the total statistical weight of the proper motions. Therefore, removing these faint 
sources does not noticeably degrade the formal uncertainties of the fit, but could reduce the
systematic errors.

Continuing our analysis, now using only the `bright' ($G^*\le20.5$) subset of 1\,677\,317 
sources, Fig.~\ref{fig:all20.5-split-pseudocolor} shows the galactic components of the glide 
for this subset and split according to the quartiles in effective wavenumber 
$\tilde\nu_{\rm eff}$. One can see that the glide components remain stable as a
function of the effective wavenumber. Thus, by restricting the analysis to the bright subset 
of \gcrf{4}, the glide estimate shows no clear trend with either magnitude or colour. This
is quite encouraging, because magnitude and colour are otherwise prominent factors on which 
the systematic errors in \gdr{4} astrometry depend \citep{DR4-DPACP-208,DR4-DPACP-207}.

Concerning the choice of $l_{\rm max}$, this is a compromise between the random errors,
which increase with $l_{\rm max}$ (as is clearly visible in Figs.~\ref{fig:all-split-G*} and
\ref{fig:all20.5-split-pseudocolor}), and the desire to reduce the impact of unmodelled 
higher-degree ($l>1$) systematics in the quasar proper motions on the glide estimate. 
Figure~\ref{fig:ClTS} shows the mean powers $C^{\rm T}_l$ and $C^{\rm S}_l$ for 
degrees $l=2$ to 14 from a fit using $l_{\rm max}=14$. 
(Results for $l=1$ are not shown in Fig.~\ref{fig:ClTS}: the toroidal dipole, representing
a rotation, depends on the choice of reference frame for the proper motions and is 
therefore irrelevant here; the spheroidal dipole, representing the glide, at a mean power 
$C^{\rm S}_1\simeq 95\,\mu{\rm as}^2\,{\rm yr}^{-2}$, is far outside the plot.)
The mean powers are typically in the range 0.5 to 1.5\,$\mu{\rm as}^2\,{\rm yr}^{-2}$
for degrees up to $l\simeq 9$, but stabilise on a level of 
0.2 to 0.3\,$\mu{\rm as}^2\,{\rm yr}^{-2}$ for higher $l$. This could indicate that
the VSH of higher degree are dominated by uncorrelated random errors, in which
case their inclusion in the fit would contribute noise without reducing the impact of
systematics. Somewhat arbitrarily we decided to use $l_{\rm max}=10$.

The main results for the Solar System acceleration based on the bright \gcrf{4} sample 
are summarised in 
Table~\ref{tab:results}. We show the components of both the glide and the acceleration 
vectors in equatorial and galactic coordinates, as well as their uncertainties and correlations. 
Bootstrap resampling \citep{efron1994introduction} was used to estimate the uncertainties. 
This inflated the uncertainties from the least-squares fit by factors between 1.03 and 1.05.
Figure~\ref{fig:galactic-error-ellipse} illustrates the direction of the measured acceleration 
using the bootstrap resampling results. The unit weight error of the fit used in 
Table~\ref{tab:results} was 1.0777. The outlier algorithm mentioned in Sect.~\ref{sect-vsh} 
(with clip limit $\kappa=3$) eliminates slightly more than 11\,000 sources, or 0.67\% of the
bright sample (see also Table~\ref{tab:results-clip-filter}). We note that a VSH fit with
$l_{\rm max}=10$ including also the faint ($G^*>20.5$) \gcrf4 sources changes the 
amplitude of the glide by only $\simeq\!0.05\,\mu{\rm as}\,{\rm yr}^{-1}$. 

We have tested the sensitivity of the glide estimate to various quality cuts in the data, 
namely:
\begin{itemize}
\item removing sources identified as galaxies by some other \gaia classifier 
(bit 0 of $\gacs{source\_category}$ set to 1 in $\gacs{gaiadr4.gaia\_crf4}$ 
\citep{DR4-DPACP-229};
\item removing sources with $\gacs{sea\_env\_flag}>0$ in table 
$\gacs{gaiadr4.all\_source\_astrometry}$ -- for these sources, the \gaia 
source environment analysis pipeline detected possible extended structure or duplicity (\citeads{2023A&A...679A.158H}, \citealt{DR4-DPACP-283});
\item removing sources with $\gacs{astrometric\_gof\_al}>5$ in table 
$\gacs{gaiadr4.all\_source\_astrometry}$; and 
\item removing sources with $\gacs{unreliable\_astrometry}={\rm true}$ in table 
$\gacs{gaiadr4.all\_source\_astrometry}$. 
\end{itemize}
In all cases $l_{\rm max}=10$ and $\kappa=3$ were used, and in all cases the estimated 
components of the glide agreed with Table~\ref{tab:results} to within a fraction of their 
uncertainties. Thus we consider the estimates in Table~\ref{tab:results} quite robust
against possible systematics related to source structure. This is important because it
appears that quasars with a noticeable structure tend to have a more negative parallax 
bias than other quasars of similar magnitude and colour \citep{DR4-DPACP-207}.

A note of warning is in order here. When looking for possible systematics in \gdr4 astrometry
by comparing different subsets of the data, it is important that the parameters used to split
the sample are, as far as possible, statistically independent of the quantity under study to
avoid selection biases. One example of an inadequate split is discussed in 
Appendix~\ref{sect-badfiltering}. Another example is a colour split using the astrometrically
estimated effective wavenumber $\hat\nu_{\rm eff}$ (given as $\gacs{pseudocolor}$ in the 
$\gacs{gaiadr4.all\_source\_astrometry}$ table). The values of $\gacs{pseudocolor}$ are 
determined as part of the astrometric solution (see Sect.~2.3 of \citealt{DR4-DPACP-208}), 
so one could expect a subtle interplay between $\hat\nu_{\rm eff}$ and proper motions. 
Indeed, we observe significant dependence of the glide on $\gacs{pseudocolor}$. By contrast,
the effective wavenumber $\tilde\nu_{\rm eff}$ used in Fig.~\ref{fig:all20.5-split-pseudocolor}
was derived from \gaia's photometric observations and therefore essentially independent of 
the astrometric parameters (see also a related discussion about an interplay between the pseudocolours and parallaxes in Sect.~3.1 of \citealt{DR4-DPACP-207}).

Comparing to the results of \gedr{3} in Table~2 of \citetads{2021A&A...649A...9G}, one can 
see that the direction of the Solar System acceleration from \gedr3 and \gdr4 agree very well. 
As was the case in \gcrf3, the direction of the acceleration deviates from the direction 
expected from (simple) models of the Galactic potential (see Sect.~4 of 
\citeads{2021A&A...649A...9G}) in the general direction of the LMC and SMC systems,
i.e.\ with negative $Y$ and $Z$ components.

However, the magnitude of the acceleration derived from \gdr4 
($5.83\pm0.14\, \mu{\rm as\,yr}^{-1}$) 
is larger than it was in \gedr3 ($5.05\pm0.35\, \mu{\rm as\,yr}^{-1}$). 
The difference is 2.1 times the 
combined uncertainties, which is formally significant at the 4\% level. 
This tension in the magnitudes probably means that some unaccounted systematic errors in 
the astrometry affect the estimates of the glide and/or its uncertainties. Generally speaking,
the systematic errors in the \gdr4 astrometry are believed to be considerably smaller than
in \gedr3; for the glide estimates, this is also confirmed by Figs.~\ref{fig:all-split-G*} and
\ref{fig:all20.5-split-pseudocolor} in comparison with Figs.~7--9 of \citetads{2021A&A...649A...9G}. 
With some caution, one can therefore hope that the uncertainties given in Table~\ref{tab:results} 
are more realistic than the corresponding values in \gcrf3. We note that the magnitude of the 
glide from \gdr4 is close to the value assumed by the ICRF3 \citepads{2020A&A...644A.159C},
but significantly higher than expected from the theoretical considerations in Sect.~4 of 
\citeads{2021A&A...649A...9G}.

\begin{figure*}[h]
\begin{center}
\adjustbox{valign=c}{\includegraphics[width=0.62\hsize]{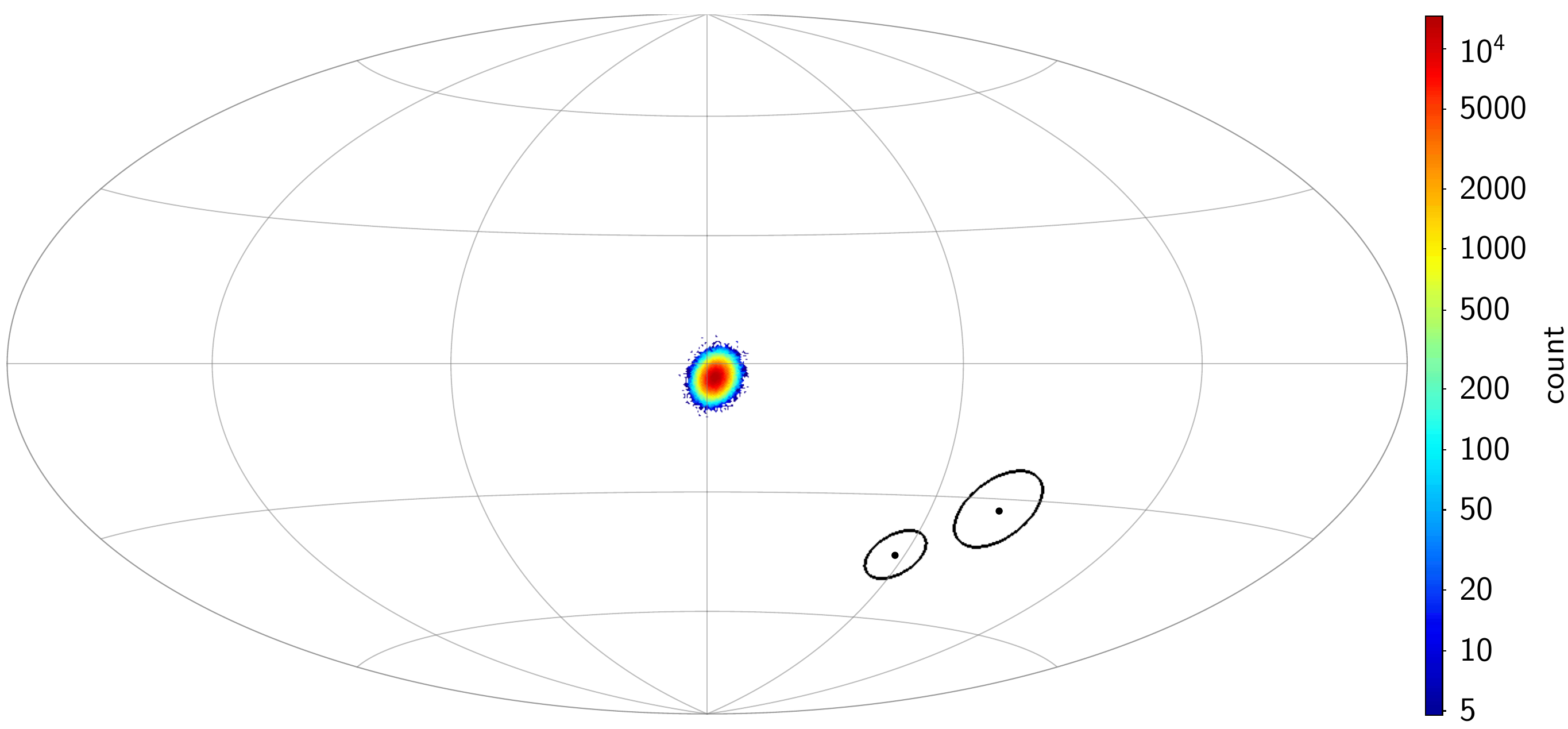}}
\hbox to 5mm{}
\adjustbox{valign=c}{\includegraphics[width=0.33\hsize]{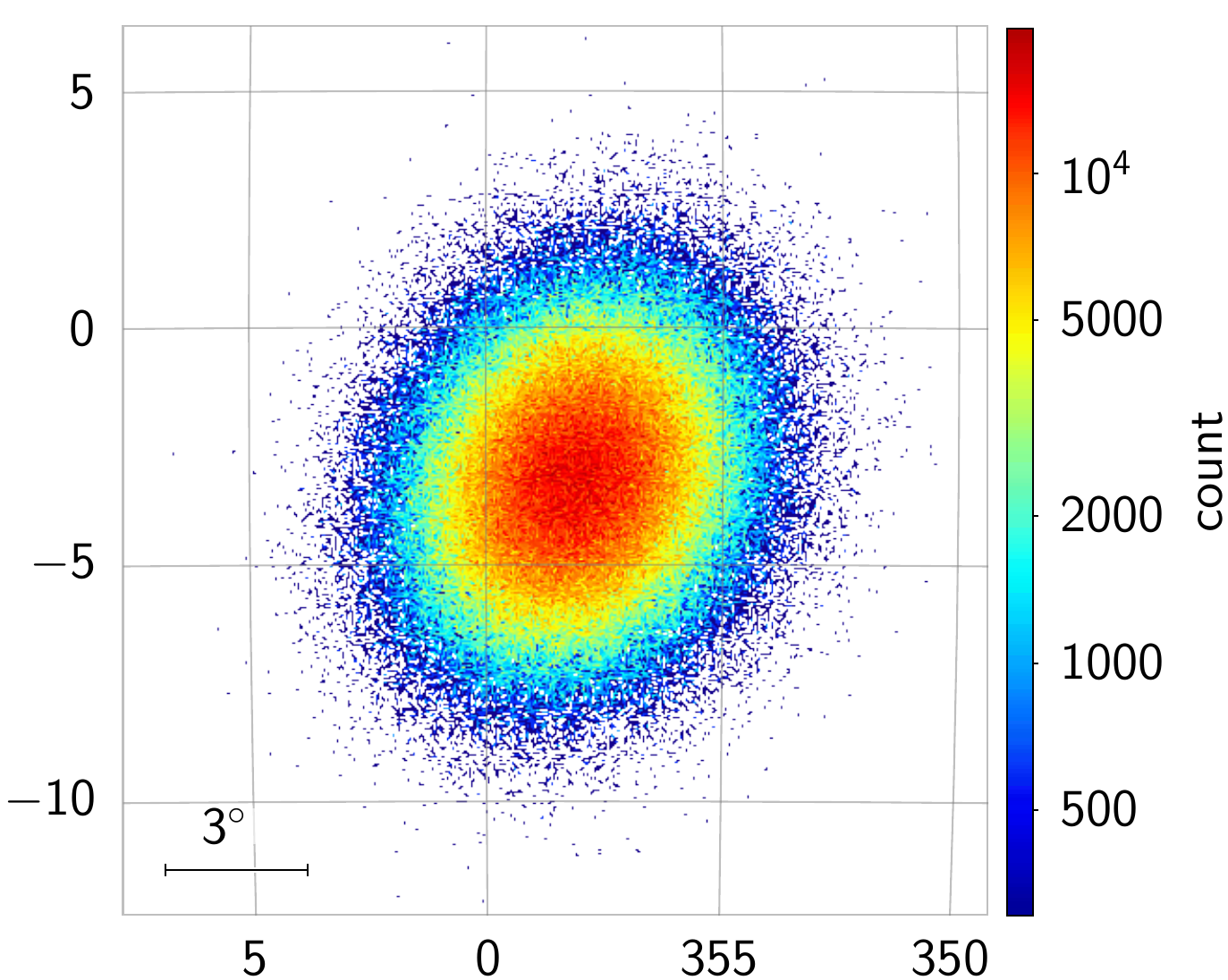}}
  \caption{Visualising the error ellipse belonging to the estimated direction of the
  acceleration in galactic coordinates. The plots are density maps
    of the directions from 300\,000 bootstrap resampling experiments. 
    The color scales are logarithmic.
    {\it Left:} This full-sky map uses a Hammer–Aitoff projection in galactic coordinates, with $l = b = 0$ at the centre, north up, and $l$ increasing from right to left. Counts per pixel using HEALPix level~7 (pixel size 0.210 deg$^2$) are shown. The black dots are the centres of the LMC and SMC while the thin black lines show their approximate boundaries.
    {\it Right:} The zoom of the error ellipse in galactic coordinates at HEALPix level~10 (pixel size $\sim$0.00328 deg$^2$).}
\label{fig:galactic-error-ellipse}
\end{center}
\end{figure*}

\begin{table}
  \caption{Equatorial and galactic components 
  of the estimated acceleration of the Solar System with uncertainties and correlations.
\label{tab:results}}
  \footnotesize\setlength{\tabcolsep}{4pt}
\begin{center}
\begin{tabular}{lrr}
\hline\hline
\noalign{\smallskip}
quantity & value & uncertainty \\[1pt]
\hline
\noalign{\smallskip}
\multicolumn{3}{c}{equatorial components} \\[2pt]
$g_x$ [$\muasyr$] & $-0.13$ & 0.20 \\[2pt]
$g_y$ [$\muasyr$] & $-4.94$ & 0.14 \\[2pt]
$g_z$ [$\muasyr$] & $-3.11$ & 0.16 \\[4pt]
$\alpha$ & $268.5\degr$ & $2.3\degr$ \\
$\delta$ & $-32.2\degr$ & $1.6\degr$ \\[3pt]
\multicolumn{3}{c}{correlations} \\[1pt]
$\rho_{g_x,g_y}$ & $-0.03$ &\\
$\rho_{g_x,g_z}$ & $-0.09$ &\\
$\rho_{g_y,g_z}$ & $-0.13$ &\\[3pt]
$\rho_{\alpha,\delta}$ & $-0.07$ &\\[5pt]
\hline
\noalign{\smallskip}
\multicolumn{3}{c}{galactic components} \\
$g_X$ [$\muasyr$] & $+5.82$ & 0.14 \\
$a_X$ [$\kmsMyr$] & $8.46$ & 0.20 \\[2pt]
$g_Y$ [$\muasyr$] & $-0.19$ & 0.17 \\
$a_Y$ [$\kmsMyr$] & $-0.27$ & 0.24 \\[2pt]
$g_Z$ [$\muasyr$] & $-0.33$ & 0.20 \\
$a_Z$ [$\kmsMyr$] & $-0.48$ & 0.29 \\[3pt]
$l$ & $358.2\degr$ & $1.7\degr$ \\
$b$ & $-3.2\degr$ & $1.9\degr$ \\[3pt]
\multicolumn{3}{c}{correlations} \\[1pt]
$\rho_{g_X,g_Y}$ & $+0.00$ &\\
$\rho_{g_X,g_Z}$ & $-0.04$ &\\
$\rho_{g_Y,g_Z}$ & $-0.16$ &\\[3pt]
$\rho_{l,b}$ & $-0.16$ &\\[5pt]
\hline
\noalign{\smallskip}
$|\,\vec{g}\,|$ [$\muasyr$] & 5.83 & 0.14 \\
$|\,\vec{a}\,|$ [$\kmsMyr$] & 8.48 & 0.20 \\
\phantom{$|\,\vec{a}\,|$} [$10^{-10}\mssquared$] & 2.69 & 0.06 \\[3pt]
\hline
\end{tabular}
\end{center}
\tablefoot{All uncertainties are $\pm1\sigma$ estimates obtained using bootstrap resampling. The absolute values of the acceleration are computed as the Euclidean norm of the estimated vector, and may be biased as discussed in Appendix~A of \citetads{2021A&A...649A...9G}. This bias is, however, very small.}
\end{table}

\subsection{Solar System acceleration in simple sample statistics}

While the VSH fit is the most comprehensive and reliable way to determine the Solar System acceleration (or the glide), consequences of the glide are readily seen also in simple statistics 
and visualisations of the quasar proper motions.

Consider for example the (robust) mean values of the proper motion components in 
$\alpha$ and $\delta$. The glide vector $\ve{g}$ corresponds to the proper motion components
\begin{eqnarray}
  \label{mu-alpha*-g}
  \mu_{\alpha*}^g &=& \vec{g}\cdot\vec{e}_{\alpha} =-g_x \sin\alpha +g_y\cos\alpha\,, \\
    \label{mu-delta-g}
\mu_{\delta}^g &=& \vec{g}\cdot\vec{e}_{\delta} = -g_x \sin\delta\,\cos\alpha -g_y\sin\delta\,\sin\alpha+g_z\cos\delta\,,
\end{eqnarray}
where $\vec{e}_\alpha$ and $\vec{e}_\delta$ are unit vectors in the local directions of increasing
$\alpha$ and $\delta$ (Fig.~1 in \citeads{2012A&A...547A..59M}).
Taking the integral over the whole sphere, one obtains the mean values
\begin{eqnarray}
\overline\mu_{\alpha*}^g &=& {1\over 4\pi} \int_0^{2\pi}d\alpha \int_{-\pi/2}^{\pi/2}d\delta\ \mu_{\alpha*}^g\,\cos\delta=0\,,  \\
\overline\mu_{\delta}^g &=&  {1\over 4\pi} \int_0^{2\pi}d\alpha \int_{-\pi/2}^{\pi/2}d\delta\ \mu_{\delta}^g\,\cos\delta ={\pi\over 4}\,g_z\,.
\end{eqnarray}  
Whereas the mean value of $\mu_{\alpha*}$ is expected to vanish, a mean value of
$\overline\mu_{\delta}^g=-2.53\muasyr$ is expected in $\mu_\delta$ from the value of
$g_z$ in Table~\ref{tab:results}. The unweighted mean values of the proper motion components 
for the \gcrf4 sources with $G^*\le20.5$ are $+0.11$ and $-2.65\muasyr$, respectively,
close to the expected values. The agreement is a bit worse if the full set of \gcrf4 sources are used. 

Even more interesting, perhaps, is the plot of the median proper motion components versus
$\alpha$ and $\delta$ in Fig.~\ref{fig:pmMedians}. The plots show very clearly the expected 
dependences according to Eqs.~(\ref{mu-alpha*-g}) and (\ref{mu-delta-g}) (in the latter case after averaging over $\alpha$), using the glide
components from Table~\ref{tab:results}. These simple statistics demonstrate the impressive
consistency and quality of the \gdr{4} astrometric data.

\begin{figure*}[h]
\begin{center}
  \includegraphics[width=0.48\hsize]{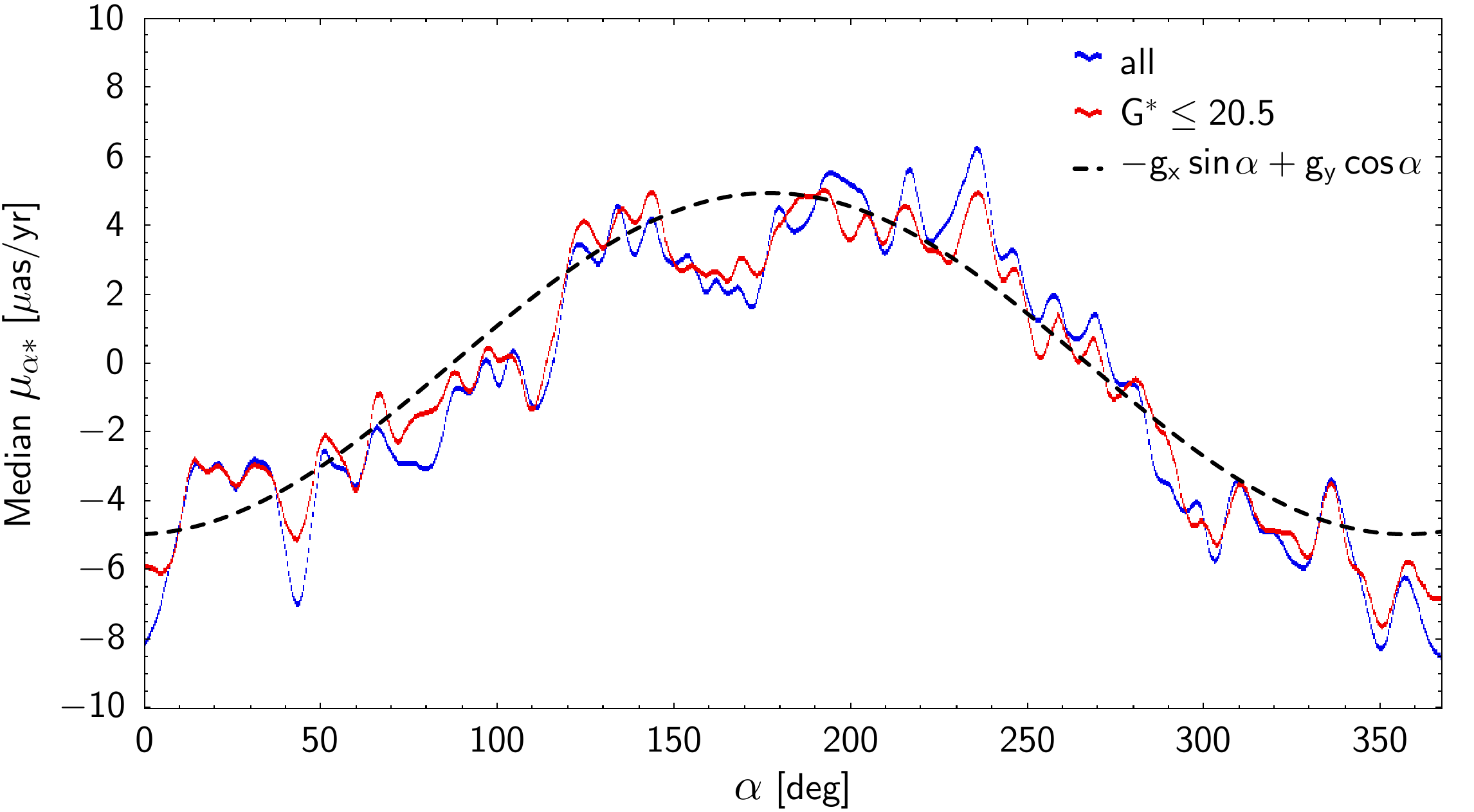}\hbox to 5mm{}
  \includegraphics[width=0.48\hsize]{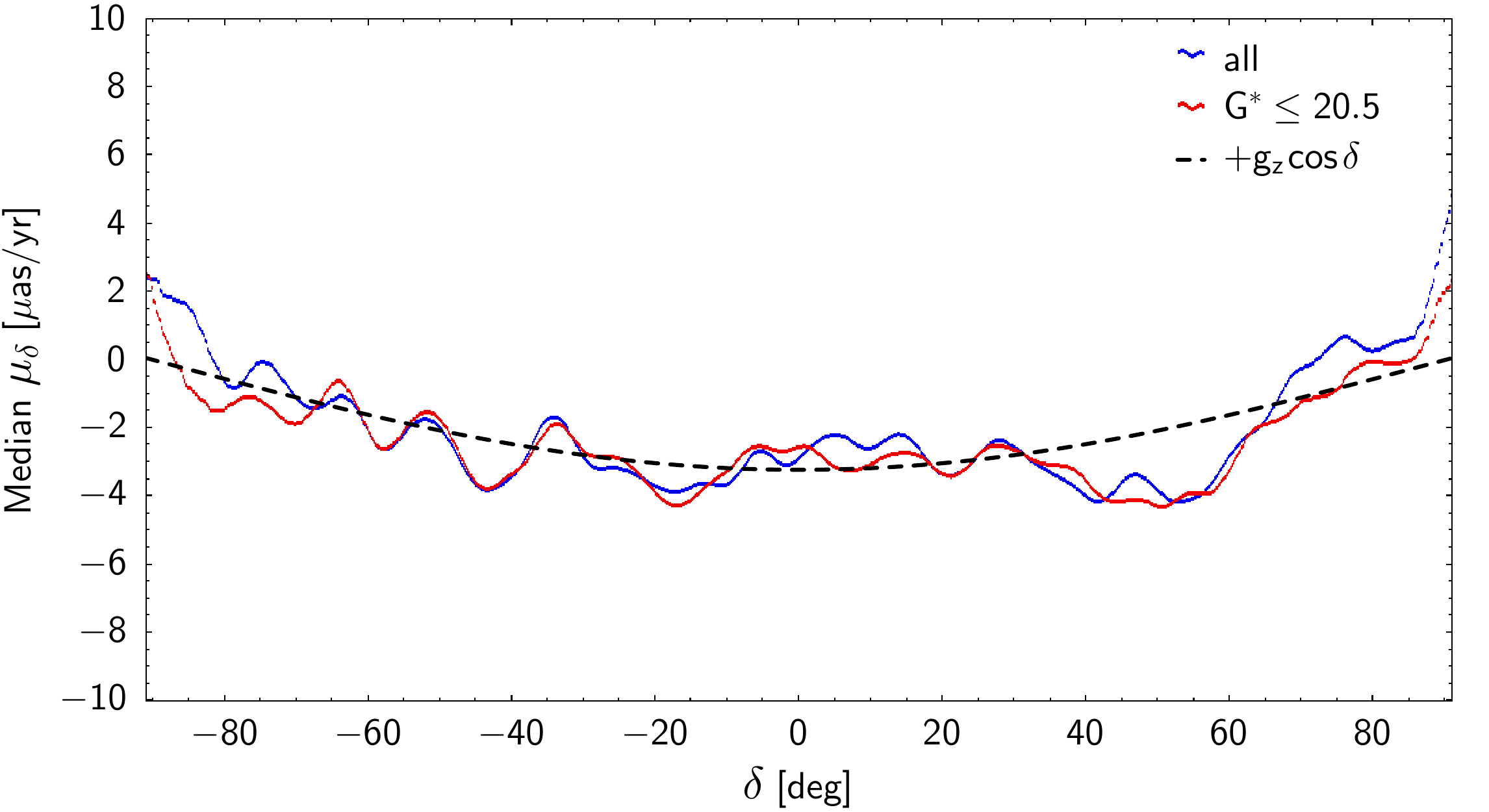}
  \caption{The medians of the proper motion components smoothed by a Gaussian kernel with a characteristic width of $2.5^\circ$. The left panel shows the median of $\mu_{\alpha*}$ as function of $\alpha$ while the right panel shows the median of $\mu_\delta$ as function of $\delta$. The proper motions are obviously averaged over the other coordinate. The results for two sets of sources are shown: the full \gcrf4 is shown in blue, while the results for the sources with $G^*\le20.5$ are in red. The dashed black lines show the expected curves from Eqs.~(\ref{mu-alpha*-g})--(\ref{mu-delta-g}) and the values of the glide components from Table~\ref{tab:results}.}
\label{fig:pmMedians}
\end{center}
\end{figure*}



\begin{table*} \caption{Results of fitting the CPM parameter $\vec{c}$ to different datasets. 
\label{tab:cosmic_parallax_fits}}
\footnotesize\setlength{\tabcolsep}{6pt}
\begin{center}
\begin{tabular}{rrrrrrrrr}
\hline\hline
\noalign{\smallskip}
Fit & Dataset & $N$ & $\hat{c}_x\pm\sigma_{\hat{c}_x}$ & $\hat{c}_y\pm\sigma_{\hat{c}_y}$ 
& $\hat{c}_z\pm\sigma_{\hat{c}_z}$ & $|\hat{\vec{c}}|$ or $\hat{K}$ & $\phi_1$ & $\phi_2$  \\[2pt]
&&& [$\mu$as yr$^{-1}$ Mpc] & [$\mu$as yr$^{-1}$ Mpc] & [$\mu$as yr$^{-1}$ Mpc] 
& [$\mu$as yr$^{-1}$ Mpc] & [$^\circ$] & [$^\circ$] \\
\noalign{\smallskip}\hline\noalign{\smallskip}
1  & $\mathcal C$ & 21\,506 &&&& $-406.8\pm 135.3$  & 95.17 & 180 \\
2  & $\mathcal H$ & 11\,738 &&&& $-206.8\pm\phantom{1} 87.0$ & 95.17 & 180 \\
3  & $\mathcal C$ & 21\,506    & $-403.3\pm 164.4$ & $119.0\pm 103.8$ & $-95.1\pm 139.0$ & $364.9 \pm 147.6$ & 96 & 173 \\
4  & $\mathcal H$ & 11\,738    & $-142.0\pm\phantom{1} 92.1$ & $181.7\pm\phantom{1} 72.0$ & $70.4\pm\phantom{1} 84.3$ & $198.0 \pm\phantom{1} 74.9$ & 141 & 134 \\[1pt]
\hline\noalign{\smallskip}
5  & $\mathcal H$, $D_\mathrm{min} = \phantom{1}5$ Mpc & 11\,733 & $-190.3\pm 116.7$ & $71.8\pm 102.7$ & $149.8\pm 112.5$ & $179.7 \pm 115.5$ & 123 & 136 \\
6  & $\mathcal H$, $D_\mathrm{min} = 10$ Mpc           & 11\,719 & $-300.0\pm 165.7$ & $164.2\pm 123.4$ & $60.0\pm 120.4$ & $265.0 \pm 141.2$ & 118 & 156 \\
7  & $\mathcal H$, $D_\mathrm{min} = 15$ Mpc           & 11\,654 & $-403.9\pm 188.4$ & $126.4\pm 144.8$ & $79.5\pm 139.4$ & $342.5 \pm 169.4$ & 109 & 162 \\
8 & $\mathcal H$, $D_\mathrm{min} = 20$ Mpc            & 11\,493 & $-573.1\pm 226.6$ & $159.1\pm 189.8$ & $-83.8\pm 186.8$ & $498.9 \pm 201.0$ & 97 & 176 \\
9 & $\mathcal H$, $D_\mathrm{min} = 50$ Mpc            & 10\,726 & $-851.2\pm 344.4$ & $120.5\pm 314.3$ & $-203.4\pm 304.7$ & $707.9 \pm 298.5$ & 88 & 173 \\[1pt]
\hline\noalign{\smallskip}
10  & $\mathcal H$, \gdr{3} & 3112 &&&& $-590.4\pm 223.4$ & 95.17 & 180 \\
11  & $\mathcal H$, \gdr{3} & 3112 & $-558.0\pm 232.4$ & $125.5\pm 189.8$ & $-301.5\pm 217.1$ & $540.5 \pm 218.6$ & 84 & 159 \\[1pt]
\hline
\end{tabular}
\end{center}
\tablefoot{The first column enumerates the different fits.
The column `Dataset' indicates the galaxy catalogue from which distances are taken
($\mathcal H$ for HECATEv2 or $\mathcal C$ for Cosmicflows-4), the proper motion 
catalogue (if not \gdr{4}), and the applied distance limit, when relevant.
$N$ is the number of sources with distance information used in the fit.
$\hat{c}_x$, $\hat{c}_y$, and $\hat{c}_z$ are the equatorial components of the fitted vector
$\hat{\vec{c}}$, with their formal uncertainties.
Column~7 gives the (bias-corrected) length of $\hat{\vec{c}}$, or (for fits~1, 2, and 10) 
the fitted multiplicative factor $\hat{K}$ in $\hat{\vec{c}}=\hat{K}\vec{c}|\vec{c}|^{-1}$, 
where $\vec{c}$ is given by Eq.~(\ref{c-expected}). 
$\phi_1$ is the angle between $\hat{\vec{c}}$ and $\vec{g}$ (from Table~\ref{tab:results}),
and $\phi_2$ is the angle between $\hat{\vec{c}}$ and $\vec{c}$.}
\end{table*}

\section{Cosmological proper motion}
\label{sect-cp}

Cosmological proper motion (CPM) is caused by the motion of the Solar System with respect to the 
rest frame of the cosmic microwave background (CMB). Measurements of the CMB dipole imply a 
Solar System velocity vector $\vec{v}_{\rm CMB}$ with amplitude 
$|\vec{v}_{\rm CMB}|=369.82$\,km \,s$^{-1}$ towards the CMB dipole apex at $l=264.021\degr$, 
$b=48.253\degr$ \citep{2020A&A...641A...1P}. For sources at finite distances, this motion induces
an apparent reflex proper motion field, which we parameterise by a distance-scaled vector 
$\vec{c}$, pointing towards the CMB dipole antapex with an amplitude of 
$|\vec{c}|=78.01\,\mu{\rm as\,yr^{-1}}\,{\rm Mpc}$. 
The components of $\vec{c}$ in the equatorial system are
\begin{equation}\label{c-expected}
\left(\,\begin{array}{c}c_x\\c_y\\c_z\end{array}\,\right)=
\left(\begin{array}{r}75.73\\-16.18\\9.43\end{array}\,\right)\ \mu{\rm as\,yr^{-1}\,Mpc}\,.
\end{equation}
For a source at position 
$\vec{u}(\alpha, \delta)$, the reflex proper motion vector is
\begin{equation}
  \vec{\mu}^c =D^{-1}\,\Bigl(\vec{c} - (\vec{c}\cdot\vec{u})\,\vec{u} \Bigr)\,,
\end{equation}
where $D$ is the transverse co-moving distance (or, equivalently, the proper-motion distance)
to the source (\citealt{1999astro.ph..5116H}; \citealt[][Sect.~14.4]{1972gcpa.book.....W})
expressed in Mpc. 
The proper motion components of $\vec{\mu}^c$ in $\alpha$ and $\delta$ are obtained in 
analogy with Eqs.~(\ref{mu-alpha*-g})--(\ref{mu-delta-g}) as
\begin{eqnarray}
\label{mu-alpha*-c}
&&\mu_{\alpha*}^c = D^{-1}\left(-c_x \sin\alpha +c_y\cos\alpha \right)\,,
\\
\label{mu-delta-c}
&&\mu_{\delta}^c = D^{-1}\left(-c_x \sin\delta\,\cos\alpha -c_y\sin\delta\,\sin\alpha+c_z\cos\delta \right)\,.
\end{eqnarray}
Apart from the factor $D^{-1}$, the CPM field thus has the same dipolar angular structure as 
the glide terms in Eqs.~(\ref{mu-alpha*-g})--(\ref{mu-delta-g}) and could, in principle, 
bias our measurement of the Solar System acceleration (Sect.~\ref{sect-acceleration}).
However, thanks to the $D^{-1}$ scaling, only nearby sources are expected to contribute 
appreciably. Furthermore, the expected vector $\vec{c}$ is almost perpendicular to the
measured $\vec{g}$ (the angle is $\simeq 84.83\degr$), which further reduces their
mutual influences.

As with the acceleration of the Solar System, the cosmological proper motion must be inferred 
statistically from a large sample of nearby extragalactic sources. The effect is most relevant for 
nearby sources, that is $D\lesssim 20$ to $40$\,Mpc, where the Hubble flow is significantly 
disturbed by peculiar velocities and local dynamical interactions and distances cannot be reliably 
derived from spectroscopic redshifts. Distance estimates independent of the Hubble law are 
therefore required. In our analysis we use two recent catalogues providing redshift-independent 
distances: Cosmicflows-4 \citep{2023ApJ...944...94T} and 
HECATEv2 \citep{2026MNRAS.548ag522K}. Cosmicflows-4 provides distance moduli as the 
weighted averages of different measurements for 55\,877~galaxies grouped into 38\,065~systems. 
In the analysis below, we used only the data for the brightest individual member of each 
system of galaxies. The galaxy catalogue HECATEv2 contains 82\,656 galaxies, from which 
we selected the 13\,273 objects with a redshift-independent distance (HECATE flag 
\gacs{f\_Dist = 0}). We cross-matched the entries in both catalogues with 
\gacs{gaiadr4.all\_source\_astrometry} and applied the same filtering criteria as adopted for 
all catalogues contributing to \gaia-CRF4 \citep{DR4-DPACP-229}. As in 
Sect.~\ref{sect-acceleration}, we also imposed $G^* \le 20.5$ to mitigate known systematics 
at fainter magnitudes and removed all sources within the Local Group ($D\le 1.5$~Mpc). This 
procedure resulted in two datasets: $\mathcal C$, containing 21\,506 \gaia sources 
cross-matched with Cosmicflows-4 (median $D=250.7$\,Mpc); and $\mathcal H$, containing
11\,738 \gaia sources cross-matched with HECATEv2 (median $D=123.4$\,Mpc).

For the least-squares fits, we extended the VSH design equations by the respective terms 
derived from Eqs.~(\ref{mu-alpha*-c}) and (\ref{mu-delta-c}).
In the following, $\vec{c}$ denotes the expected CPM vector with equatorial
components as given in Eq.~(\ref{c-expected}), while $\hat{\vec{c}}$ is used for the 
estimated vector obtained in the least-squares fits described below and reported in
Table~\ref{tab:cosmic_parallax_fits}.

The CPM parameters were fitted simultaneously with all 
VSH coefficients of degree $l_{\rm max}=10$. Each fit uses the union of
the 1\,677\,317 sources from Sect.~\ref{sect-acceleration} and the cross-matched sources from 
one of the two distance-calibrated samples, $\mathcal C$ or $\mathcal H$. All sources thus 
contributed to the distance-independent VSH terms, while the CPM design-matrix columns were 
populated only for sources $\mathcal C$ or $\mathcal H$. Separate fits were made using 
$\mathcal C$ and $\mathcal H$; the distance estimates from the two catalogues were thus 
neither mixed nor averaged. Results are shown in Table~\ref{tab:cosmic_parallax_fits}. 
The estimates of the amplitude of $\hat{\vec{c}}$ and its standard deviation in the table 
are bias-corrected following Appendix~A of \citetads{2021A&A...649A...9G}. For each fit 
the table also gives two angles: $\phi_1=$ the angle between $\hat{\vec{c}}$ and $\vec{g}$ 
from Table~\ref{tab:results}; and $\phi_2=$ the angle between $\hat{\vec{c}}$ and $\vec{c}$,
the expected CPM direction in Eq.~(\ref{c-expected}).

For each dataset, we fitted the CPM dipole in two ways. In fits 1 and 2, the axis of the 
dipole was constrained to the expected direction along $\vec{c}$; thus, only the scalar
parameter $\hat{K}$ was estimated in $\hat{\vec{c}}=\hat{K}\vec{c}/|\vec{c}|$.
For these fits, only the value and uncertainty of $\hat{K}$ are reported.
A positive value of $\hat{K}$ corresponds to a fitted CPM signal in the expected direction 
of the effect towards the CMB dipole antapex, and negative $\hat{K}$ indicates a CPM signal 
in the opposite direction (and hence $\phi_2=180^\circ$). 

In fits 3 and 4, all three equatorial components of $\hat{\vec{c}}$ were fitted, 
leaving both the amplitude and direction free. As shown in Table~\ref{tab:cosmic_parallax_fits}, 
none of these fits (1--4) yields a detection of the expected CPM signal. All four fits prefer a 
distance-dependent dipole with the opposite sign to the CPM expectation ($\phi_2\ge 134^\circ$).
Due to the large uncertainties of the individual vector components in fits 3 and 4, the angular
separations $\phi_1$ and $\phi_2$ should not be interpreted as tightly constrained quantities, 
but only as an indication of the orientation of the best-fit vector. 

The CPM signal is not the only potential source of a distance-dependent dipole in the proper 
motion field. The motions of nearby galaxies are also affected by peculiar velocities induced by 
large-scale density inhomogeneities in the local universe. These velocities are typically of the 
order of a few hundred km~s$^{-1}$ and generate peculiar proper motions that also scale as 
$D^{-1}$ and can be of the same order as the CPM signal. In an idealised, sufficiently large 
sample of sources with uncorrelated peculiar velocities, the contribution of peculiar velocities 
would average out statistically. In practice, however, these large-scale structures induce 
correlated proper motions, particularly for nearby galaxies. These motions contribute to 
the covariance of the fitted dipole and may bias the result (\citeads{2019MNRAS.486..145H}; 
\citeads{2020ApJ...890..146P}).

In spite of sample $\mathcal C$ containing almost twice as many sources as $\mathcal H$, the latter
sample gives significantly smaller uncertainties in Table~\ref{tab:cosmic_parallax_fits} than 
$\mathcal C$. A closer analysis of the data and the fits shows that 80\% of the statistical weight
is carried by only 60 sources in $\mathcal C$ and 245 sources in $\mathcal H$ with 
$D \le 20$ Mpc. For this reason only $\mathcal H$ is considered in the subsequent analysis.
To assess the influence of these nearby sources, we repeated the fits after successively 
removing all sources with  $D < D_\mathrm{min} = 5, 10, 15, 20,$ and $50$ Mpc. The results 
for dataset $\mathcal H$ are given in Table~\ref{tab:cosmic_parallax_fits} as fits 5--9. They
show increasing, but still statistically insignificant, CPM amplitudes. At the same time, $
\phi_1$ remains far from alignment with the acceleration direction, while $\phi_2$ 
becomes increasingly anti-aligned with the expected CMP antapex direction. (A similar
analysis using dataset $\mathcal C$ gave qualitatively similar results.) Thus, although the 
nearest objects dominate the formal weight of the fit, removing them does not eliminate 
the tendency of the solution to prefer a direction roughly toward the CMB dipole apex. 
However, because the uncertainties also increase in roughly the same proportion, 
this should not be taken as evidence for a physical CPM signal.

As an additional check we cross-matched the HECATEv2 catalogue also with the astrometric 
solution of \gdr{3}. After filtering and restricting the results to five-parameter solutions without
cut in magnitude, the fits show qualitatively similar and statistically insignificant results. 
In these two fits (\#10 and 11 in Table~\ref{tab:cosmic_parallax_fits}) we subtracted the 
distance-independent glide given in Table~\ref{tab:results} from the \gdr{3} proper motions 
before fitting the CPM parameters. The results are broadly consistent with the findings above
and in \citetads{2020ApJ...890..146P} using \gdr{2} data.

We note that the astrometric quality of the sources used to constrain the CPM term is 
substantially worse than that of the main \gcrf{4} sample. Their individual proper motion 
uncertainties have a median value of approximately 500~$\mu$as~yr$^{-1}$, which is 
almost three times larger than that of the \gcrf{4} sources with $G^* \le 20.5$ listed in 
Table~\ref{tab:gaiacrf4-characteristics}. Furthermore, as can be expected for relatively 
nearby galaxies, the \gaia source-environment analysis finds a non-point-like source 
structure, as indicated by \gacs{sea\_env\_flag != 0}, for more than 90\% of the sources 
in both datasets $\mathcal C$ and $\mathcal H$. These properties suggest that the fitted 
distance-dependent dipole is unlikely to represent the CPM signal itself. Instead, it is more 
plausibly associated with a combination of the CPM effect with residual astrometric 
systematics, the inhomogeneous sky distribution of the galaxy sample, source-structure 
effects, and correlated peculiar motions.

Importantly, however, we find that the inclusion of the CPM parameters does not affect the 
estimation of the distance-independent glide term, when both effects are fitted in parallel. 
For the fits 1 to 4, the maximum correlation between the CPM and the glide parameters is 
negligible ($|\rho_{\rm max}| \le 0.02$). The recovered glide components agree with the 
values given in Table~\ref{tab:results} to within $0.003~\mu$as yr$^{-1}$. Moreover, the
unconstrained CPM dipole in these fits is separated from the direction of the Solar System 
acceleration by an angle $\phi_1$ of 96\degr\ and 141\degr, respectively. This, together
with the very small correlations and the almost unchanged glide solution, indicates that the 
distance-dependent CPM term  does not measurably bias the acceleration signal determined 
in Sect.~\ref{sect-acceleration} at the accuracy level of \gdr{4}.


\section{Low-frequency gravitational waves}
\label{sect-gw}

The third pattern in the proper motions of quasars that we wish to explore is caused by 
hypothetical low-frequency gravitational waves (GW). Here we consider the GWs with the periods comparable to or
larger than the time span of astrometric data. In this limit, a significant part of the astrometric GW signal goes into astrometric parameters (positions and proper motions). For the general theoretical background 
of the effect we refer to the papers already cited in Sect.~\ref{sect-introduction}. Our detailed 
theoretical results are given in Appendix~\ref{sect-gwpms}. This takes into account the 
effects of a \gaia-like astrometric solution. Appendix~\ref{sect-noise} discusses the statistical
inference that can be made from such data concerning the GW energy density. In this present section 
we summarise the main considerations and give the numerical results based on the \gdr{4} data.
 
\subsection{Preliminaries}
\label{subsect-GW-prel}

Although the astrometric effects of GWs affect the proper motions of all astrometric sources, 
it is the quasars that allow to detect the low-frequency GW signature because their averaged 
true proper motions are expected to vanish. Physically, it is unlikely that these GWs are 
dominated by a single GW emitter.
It is nevertheless a natural starting point to ask what we could learn from the VSH expansion
of the quasar proper motions in this situation. We therefore start by assuming a plane
continuous GW of constant frequency, which is completely described by seven parameters:
the frequency $\nu$, the direction of propagation $(\alpha_\text{gw},\delta_\text{gw})$,
and four strain parameters $h^+_c$, $h^\times_c$, $h^+_s$, and $h^\times_s$
(see Appendix~A.1 of \citeads{2025A&A...695A.172G}). Three aspects of the GW are of 
particular importance here:
\begin{itemize}
\item 
The quasar proper motions are only sensitive to low-frequency GWs, but there is no
sharp cut-off frequency for the sensitivity. Instead, the temporal distribution of the observations
effectively defines an astrometric response function, $R(\nu)$, as illustrated in Fig.~\ref{fig:d2},
depending on the length, $T$, of the interval of observations.
The GW effect on the proper motions only gives an estimate of the response-weighted 
GW energy density. In the following, the response-weighted quantity is denoted with an
overline, as in ${\overline\Omega}_{\rm gw}$.
\item
The sensitivity also depends on the phase of the GW within the time interval of observations,
$t\in [t_0-T/2,t_0+T/2]$. As explained in \citetads{2025A&A...695A.172G}, 
it is only the sine components of the GW (when the phase is counted relative to the mean epoch 
of observations, $t_0$) that affect the proper motions; the cosine components affect the
mean positions at $t_0$ but not the proper motions. This phase sensitivity is accounted for
already in the definition of the four strain parameters of the GW, where $h^+_c$ and 
$h^\times_c$ represent the cosine components of the GW relative to $t_0$, for which
the response function is zero at all frequencies, while $h^+_s$ and $h^\times_s$
represent the sine components, for which the response function is given by $R(\nu)$.
The sine component of various quantities is indicated with a super- or subscript $s$, as
in ${\overline\Omega}^s_{\rm gw}$ or in the vector field $\vec{V}_s$ introduced in
Eq.~(\ref{lin-pm}). We may refer to ${\overline\Omega}^s_{\rm gw}$ as the partial 
response-weighted energy density, as opposed to the total response-weighted energy density 
${\overline\Omega}_{\rm gw}={\overline\Omega}^c_{\rm gw}+{\overline\Omega}^s_{\rm gw}$.
\item
Finally, we note that in the VSH expansion of the vector field describing the GW effect on 
the proper motions, the quadrupole components (degree $l=2$) represent $5/6$ of the 
total power of the vector field, while the dipole components ($l=1$) are exactly zero and 
the higher degrees ($l>2$) contribute a rapidly decreasing fraction of the remaining $1/6$
of the total power. We therefore restrict our analysis to what can be learnt about the GW 
from the 10 quadrupole components $t_{2,0}$, $t_{2,m}^{\Re}$, $t_{2,m}^{\Im}$, 
$s_{2,0}$, $s_{2,m}^{\Re}$, $s_{2,m}^{\Im}$ ($m=1,\,2$), although a VSH expansion of
the quasar proper motion field to a much higher degree is needed for the error assessment.
\end{itemize}

\begin{figure}
\begin{center}
\includegraphics[width=1\hsize]{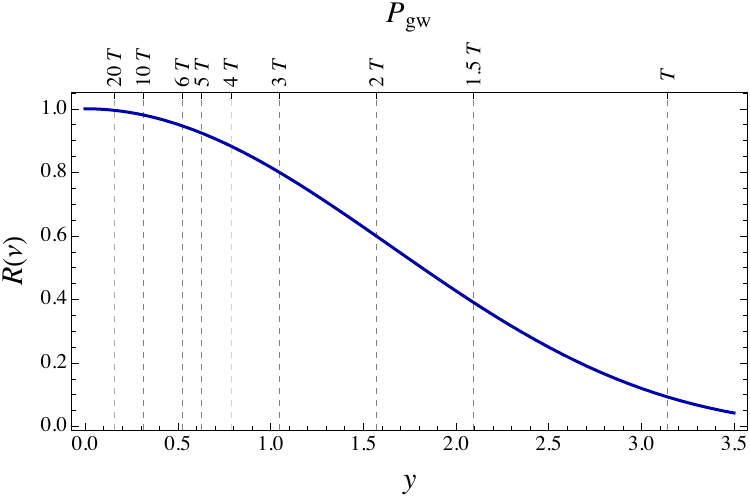}  
\caption{Astrometric response function $R(\nu)$ for the effect of a GW of frequency $\nu$
on the measured proper motions (see Appendix~\ref{sect-gwpms} for details).
It is plotted against the dimensionless quantity $y=\pi\nu T$, where $T$ is the length
of the observation interval. The equivalent GW period, $P_{\rm gw} = \pi T/y$, is given on 
the top axis in units of $T$. For the \gdr4 astrometric solution, $T = 5.28$\,yr 
\citep{DR4-DPACP-208} and $\nu = y/(\pi T)\simeq y\times (1.910\,\text{nHz})$.}
\label{fig:d2}
\end{center}
\end{figure}

Even with the exquisite precision of the \gdr{4} proper motions, it is implausible that
the quadrupole powers obtained in the VSH expansion of the quasar proper motions 
result exclusively from a GW signal. Our goal is therefore to give a statistically valid upper 
estimate of the GW energy density from the \gcrf4 data, taking into account the observational
limitations mentioned above and the random and systematic noise in the data. We adopt a
frequentist approach to the statistical inference problem, aiming to set a 95\% upper
confidence limit on a physically well-defined characteristic of the GWs, namely
${\overline\Omega}^s_{\rm gw}$, the response-weighted sine component of the energy 
density, normalised by the closure density. 
To this end we find that it is necessary to distinguish between three cases: a single GW
(case~A), a superposition of a small number of GWs (case~B), and the 
stochastic gravitational wave background (SGWB; case~C). These cases are separately treated in 
Appendices~\ref{sec-caseA}--\ref{sect-caseC-SGWB} with a summary of the results in
the following subsections. For the SGWB, we argue that the full response-weighted energy density
${\overline\Omega}_{\rm gw}$ can be constrained.

\subsection{Results of the VSH analysis}
\label{subsect-GW-VSH-analysis}

For the GW analysis we need the toroidal and spheroidal quadrupole VSH coefficients, 
as well as their covariance matrices, from the proper motions of quasars in \gdr4. The
same subset of `bright' \gcrf4 sources with $G^*\le20.5$ was used as for the analysis in
Sect.~\ref{sect-acceleration}. VSH expansions were made up to maximal degree 
$l_{\rm max}=14$.

Even if in principle only the quadrupole coefficients are needed for the GW analysis, it is
important to look at the higher VSH harmonics for an understanding of the random and
systematic errors. Figure~\ref{fig:ClTS} shows the mean toroidal and spheroidal powers 
$C_l^{\rm T}$ and $C_l^{\rm S}$ for degrees $2\le l\le 14$, computed from the VSH fit 
with $l_{\rm max}=14$.  
A comparison with the corresponding plot for \gcrf3, Fig.~10 of \citetads{2022A&A...667A.148G}, 
demonstrates the dramatic progress achieved since \gdr{3}: overall, the mean powers for $l>1$
are smaller by at least one order of magnitude. A certain dominance of the toroidal components 
was noticed already in \gdr3 \citepads[][Sect.~3.4]{2022A&A...667A.148G} and hints to a 
specific kind for systematic error in the proper motions. This will be discussed further in 
\citet{DR4-DPACP-229}.

Figure~\ref{fig:P2T-P2S-lmax} shows the mean toroidal and spheroidal quadrupole powers 
$C_2^{\rm T}$ and $C_2^{\rm S}$ versus the maximal order in the range $2\le l_{\rm max}\le14$. (Higher $l_{\rm max}$ 
are problematic because of the scarcity of objects in \gcrf4 along the galactic plane; see
Fig.~\ref{fig:all-density-galactic}.) In general, the quadrupole powers seen in 
Fig.~\ref{fig:P2T-P2S-lmax} may appear less stable, as functions of $l_{\rm max}$, than 
the glide coefficients displayed in Figs.~\ref{fig:all-split-G*} and \ref{fig:all20.5-split-pseudocolor}.
One should keep in mind, however, that the whole VSH fit is massively dominated by the effect 
of the Solar System acceleration represented by the spheroidal dipole
with $C_1^{\rm S}\simeq 95\,\mu{\rm as}^2\,{\rm yr}^{-2}$, which is more than 50 times 
higher than the mean quadrupole VSH powers discussed here. The mean spheroidal 
quadrupole power $C_2^{\rm S}$ is relatively stable and remains below the toroidal 
power $C_2^{\rm T}$ for all $l_{\rm max}$. However, also the toroidal quadrupole power
is relatively stable for $l_{\rm max}\ge8$.

The dependence of the VSH powers on degree $l$ shown in Fig.~\ref{fig:ClTS} is obviously 
completely different from the expected dependence for a single GW signal, given by 
Eq.~(\ref{P-TS}). As discussed in Appendix~\ref{sect-gwpms}, a superposition of GWs or 
SGWB gives arbitrary sequences of VSH powers versus $l$. In principle, therefore, 
the observed VSH powers could result from some specific superposition of GWs or from a 
specific realisation of the SGWB. The observed VSH powers could also come from some other
cosmological effects, for example caused by the anisotropic expansion of the Universe 
\citepads{2009PhRvD..80f3527Q,2012PhR...521...95Q}. However, the higher-degree VSH 
powers are implausibly large for all these interpretations. Most probably, we see here 
systematic errors in the \gdr4 astrometry that are unrelated to GW effects. In this situation, 
we can use the quadrupole VSH powers computed with a relatively high $l_{\rm max}$
to compute conservative upper estimates for the GW energy density. 
Based on Fig.~\ref{fig:P2T-P2S-lmax} we adopt the VSH expansion for $l_{\rm max}=10$,
which is also consistent with the analysis in Sect.~\ref{sect-acceleration}.
The fitted values of all ten quadrupole VSH coefficients, and the corresponding covariance 
matrix, are given in Table~\ref{tab:quadrupoleCoefficients}.

\subsection{Interpretation of the results}
\label{subsect-GW-VSH-interpr}

As discussed in Appendix~\ref{sect-gwpms}, the interpretation of the quadrupole coefficients 
and their covariance matrix is different depending on the case considered (A, B, or C).
In Appendices~\ref{sec-caseA}--\ref{sect-caseC-SGWB} we examine what can be learnt 
from ideal, noiseless data; the additional statistical complications from including observational
noise are covered in Appendix~\ref{sect-noise}. 

For a single GW (case~A) it is possible to give an upper estimate of the partial response-weighted 
energy density, ${\overline\Omega}^s_{\rm gw}$, characterising the sine component of the 
GW signal that affects proper motions (Appendix~\ref{sec-caseA}). This follows from the
direct proportionality between $\nu h_s$ and the induced proper motion effect $\delta\vec{\mu}$
in Eq.~(\ref{lin-pm}): a measurement of the mean-squared perturbation
$\langle|\delta\vec{\mu}|^2\rangle$ over the celestial sphere gives $R(\nu)(\nu h_s)^2$, 
which is proportional to ${\overline\Omega}^s_{\rm gw}$. 

The situation is much more complex if we are dealing with the superposition of a small 
number of GWs (case~B). In Appendix~\ref{sec-caseB} we argue that the proper motions of 
quasars in principle cannot provide an upper estimate of the partial response-weighted 
energy density in this case. This is a consequence of the different ways the energy densities 
and the proper motion fields are combined for the superposed GWs: the energy densities by 
summing up $R(\nu)(\nu h_s)^2$, the proper motions by linearly adding the corresponding 
vector fields. Consider for simplicity just two superposed GWs: the mean-squared 
proper motion perturbation $\langle|\delta\vec{\mu}_1+\delta\vec{\mu}_2|^2\rangle$ 
clearly does not constrain $(\nu_1 h_{s,1})^2+(\nu_2 h_{s,2})^2$, because the two vector 
fields could (partially or wholly) cancel each other.

If there are many superposed GWs it could nevertheless be possible to make a statistical 
statement about the energy density by invoking the central limit theorem. In 
Appendix~\ref{sect-caseC-SGWB} we use this to obtain an upper estimate for the 
response-weighted energy density of the SGWB (case~C). The resulting estimate involves 
the so-called `cosmic variance' \citepads{2023PhRvD.107d3018A} and is different from 
the corresponding estimate for a single GW. Moreover, thanks to the phase mixing of 
the many GWs, the sine and cosine components of the strain parameters are
expected to contribute equal power, which means that the total response-weighted
energy density ${\overline\Omega}_{\rm gw}$ can be constrained.

We now apply the frequentist statistical framework developed in Appendix~\ref{sect-noise} 
to obtain upper confidence limits on the low-frequency GW energy density, based on the
quadrupole components of the \gcrf{4} proper motions reported in 
Sect.~\ref{subsect-GW-VSH-analysis}. Because no useful estimates can be obtained
in case~B, only cases~A and B are discussed below.
 
For a single GW (case~A) the energy density is given by Eq.~(\ref{omega-s-0.00043})
in terms of the true (noiseless) quadrupole power. In this equation one can equally use 
the toroidal, spheroidal, or half the total quadrupole power, because they are all the same 
for a single GW in the absence of noise. For noisy data we use the prescriptions 
in Appendix~\ref{sec-QeigQell} to calculate a 95\% confidence upper limit of the
true power. This will in general be different if the toroidal, spheroidal, or total power is 
used. For the present data this gives three different estimates of
the upper confidence limit. Here we prefer to compute the $Q_{\rm eig}$ estimate from the spheroidal quadrupole 
power $P_2^{\rm S}$). This gives the following 95\% confidence upper limit for 
the response-weighted partial energy density of the GW:
\begin{equation}
\label{1GW-upper-estimate}
h_{70}^2\,{\overline\Omega}^s_{\rm gw}\le0.0028\,.
\end{equation}
We recall that ${\overline\Omega}^s_{\rm gw}$ is defined by Eqs.~(\ref{overline-Omega-s}) 
and (\ref{Omega-gw-s}), that $h_{70}=H_0/\bigl(70\ {\rm km}\,{\rm s}^{-1}\,{\rm Mpc}^{-1}\bigr)$ 
with $H_0=$ the Hubble constant, and that Eq.~(\ref{1GW-upper-estimate}) only gives 
information on the component of the GW that affects the proper motions.

For the SGWB we use Eqs.~(\ref{omega-5})--(\ref{omega-10}) and (\ref{EP2X})--(\ref{EP2}) 
in combination with the 95\% confidence upper limit for the cosmic variance discussed in 
Appendix~\ref{sec-cosmic-variance-upper}. Using the full 10-dimensional vector of quadrupole VSH 
coefficients in Table~\ref{tab:quadrupoleCoefficients} we obtain the following 95\% confidence upper limit for the response-weighted energy density of the SGWB for the GW frequencies $\nu\lesssim6.00$\,nHz:
\begin{equation}
\label{sgwb-upper-estimate}
h_{70}^2\,{\overline\Omega}_{\rm gw}\le0.0073\,.
\end{equation}
\noindent
Equation~(\ref{response-weighted-Omegagw-SGWB}) gives the definition of 
${\overline\Omega}_{\rm gw}$. 
Equations~(\ref{1GW-upper-estimate})--(\ref{sgwb-upper-estimate}) represent the main results 
of our GW analysis of the proper motions of the \gcrf4 quasars.

\begin{figure}[ht!]
\begin{center}
 \includegraphics[width=\hsize]{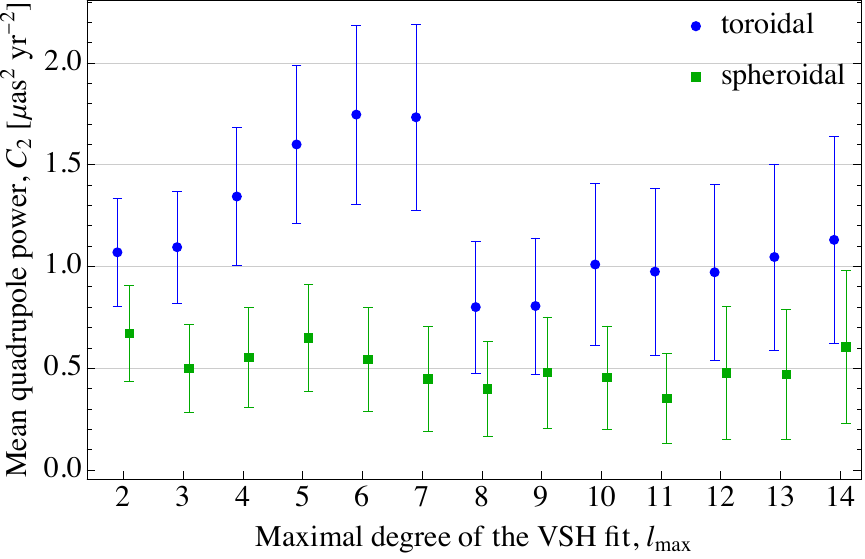}
 \caption{Mean toroidal (blue) and spheroidal (green) quadrupole powers $C_2^{\rm T}$ and 
 $C_2^{\rm S}$ from a series of VSH fits to the \gcrf{4} quasars with $G^*\le20.5$ with increasing
 maximal fitted degree $l_{\rm max}$. The error bars show the $\pm1$ standard deviation 
 calculated from the full covariance matrix on the assumption that the $2l + 1=5$ contributing 
 VSH coefficients have Gaussian errors. To enhance visibility, a slight horizontal shift was applied 
 to the plotted points.}
\label{fig:P2T-P2S-lmax} 
\end{center}
\end{figure}

\newcommand{\num}[1]{{$\texttt{#1}$}}
\begin{table*}[ht!]
  \caption{Toroidal and spheroidal quadrupole coefficients (the first line) and their covariance matrix (subsequent lines) from the VSH fit of the proper motions of the \gcrf4 sources with $G^*\le20.5$ in equatorial coordinates. The maximal degree in the VSH fit was $l_{\rm max}=10$. The coefficients in the first row are given in $\mu{\rm as}\,{\rm yr}^{-1}$, and the covariance matrix in the subsequent rows is given in $\mu{\rm as}^2{\rm yr}^{-2}$.
  \label{tab:quadrupoleCoefficients}}
{    
\footnotesize
\setlength{\tabcolsep}{4pt}
\centering
\resizebox{\ifdim\width>\linewidth\linewidth\else\width\fi}{!}{\begin{tabular}{rrrrrrrrrrr}
\hline\hline
\noalign{\smallskip}  
& $t_{2,0}$ & $\sqrt{2}\,t_{2,1}^\Re$ & $\sqrt{2}\,t_{2,1}^\Im$ & $\sqrt{2}\,t_{2,2}^\Re$ & $\sqrt{2}\,t_{2,2}^\Im$ & $s_{2,0}$ & $\sqrt{2}\,s_{2,1}^\Re$ & $\sqrt{2}\,s_{2,1}^\Im$ & $\sqrt{2}\,s_{2,2}^\Re$ & $\sqrt{2}\,s_{2,2}^\Im$ \\[3pt]
\hline
\noalign{\smallskip}
& \num{1.378} & \num{0.429} & \num{-0.990} & \num{-0.742} & \num{1.197} & \num{-0.232} & \num{-0.321} & \num{0.832} &  \num{-1.106} & \num{0.435} \\[1pt]
\hline
\noalign{\smallskip}
$t_{2,0}$ & \num{2.36e-01} \\[1pt]
$\sqrt{2}\,t_{2,1}^\Re$ & \num{6.70e-03} & \num{1.66e-01} \\[1pt]
$\sqrt{2}\,t_{2,1}^\Im$ & \num{7.82e-02} & \num{1.07e-02} & \num{2.78e-01} \\[1pt]
$\sqrt{2}\,t_{2,2}^\Re$ & \num{6.32e-02} & \num{-4.98e-02} & \num{5.02e-02} & \num{1.54e-01} \\[1pt]
$\sqrt{2}\,t_{2,2}^\Im$ & \num{1.68e-02} & \num{3.85e-02} & \num{6.35e-03} & \num{9.65e-03} & \num{2.34e-01} \\[1pt]
$s_{2,0}$ & \num{6.52e-03} & \num{8.82e-03} & \num{-6.95e-03} & \num{-2.69e-04} & \num{2.19e-02} & \num{1.81e-01} \\[1pt]
$\sqrt{2}\,s_{2,1}^\Re$ & \num{-1.63e-02} & \num{-1.07e-03} & \num{-2.29e-02} & \num{-2.46e-03} & \num{3.17e-03} & \num{1.86e-02} & \num{1.63e-01} \\[1pt]
$\sqrt{2}\,s_{2,1}^\Im$ & \num{9.70e-03} & \num{1.82e-02} & \num{1.04e-02} & \num{1.00e-02} & \num{4.42e-02} & \num{3.38e-02} & \num{1.52e-02} & \num{2.16e-01} \\[1pt]
$\sqrt{2}\,s_{2,2}^\Re$ & \num{5.13e-03} & \num{-3.37e-04} & \num{-9.84e-03} & \num{-4.11e-03} & \num{7.52e-03} & \num{2.05e-02} & \num{-5.07e-02} & \num{-5.58e-03} & \num{1.76e-01} \\[1pt]
$\sqrt{2}\,s_{2,2}^\Im$ & \num{-3.55e-02} & \num{-1.44e-02} & \num{-7.41e-02} & \num{-1.74e-02} & \num{-8.84e-03} & \num{1.53e-02} & \num{9.53e-02} & \num{1.10e-02} & \num{-6.03e-03} & \num{3.35e-01} \\[2pt]
\hline
\end{tabular}}}
\end{table*}

\subsection{Spatial covariance curves}
\label{subsect-GW-covariances}

An alternative representation of a GW signal in proper motions is the so-called spatial correlation 
functions. The classical Hellings--Downs (HD) correlation function \citepads{1983ApJ...265L..39H} 
characterises the effects of the GWs in pulsar timing observables and is widely used for the search 
of GWs in pulsar timing (residuals). The astrometric analogue of the HD curve was first 
derived by \citetads{2011PhRvD..83b4024B} and then further discussed by several authors 
(\citeads{2021FrASS...8....9K}; \citeads{2018PhRvD..97l4058M}; \citeads{2024JCAP...05..030C}). 
Some attempts to use the astrometric HD covariance curve (which should actually be called the 
Hellings--Downs--Book--Flanagan curve) to constrain the SGWB energy density were undertaken 
by \citetads{2025ApJ...982L..46D} and \citetads{2026A&A...714A.249A}. After a detailed 
consideration and testing we decided not to follow this approach here. There are three main
reasons for this decision.

First, the astrometric covariance curve is strictly equivalent to and can be directly derived from 
the VSH expansion of the astrometric GW effects given for example. in Sect.~6 of 
\citetads{2018CQGra..35d5005K}. There is strictly no information in the astrometric covariance 
curve that is not present in the corresponding VSH expansion 
(e.g.\ \citeads{2011PhRvD..83b4024B}; \citeads{2024JCAP...05..030C}). 
Moreover, in agreement with the rotational invariance of the spatial covariance curves, they can 
be computed from only the powers of the VSH expansion \citep{KlionerLindegrenMeichsner2027}. 
A stable direct fit of a VSH expansion requires a relatively large number of sources with a
sufficiently homogeneous sky distribution of their statistical weights. This is not the case for 
pulsar timing and VLBI astrometry, which both have at most a few thousand sources. However, 
\gaia astrometry is in a substantially better situation, as illustrated by 
Figs.~\ref{fig:all-density-galactic} and \ref{fig:all-weight-galactic}. Therefore, generally 
speaking, the astrometric HD curve is less attractive for \gaia data.

The second reason is that the astrometric HD curve itself should be investigated in greater detail 
with respect to its variation due to both the source sample and, even more importantly, cosmic 
variance. This topic is being investigated in great detail for the original pulsar timing HD 
(e.g.\ \citeads{2019PhRvD..99f3002Q}; \citeads{2023PhRvD.107d3018A}; 
\citeads{2023PhRvD.108d3026A}; \citeads{2026PhRvL.137f1003D}). A first study of the effect 
of cosmic variance on the astrometric HD curve has been done \citepads{2024JCAP...05..030C}, 
but more detailed investigations are needed.

A third and final reason is that our preliminary and limited analysis of the \gdr4 astrometry,
using the HD curve, showed that this approach does not improve the GW-related upper limits 
quoted above. This statement is based on our understanding of how the observational data 
can and cannot be treated (see in particular Appendix~\ref{sect-badfiltering}, which is also 
relevant for higher-order VSH signals). More detailed studies of the use of the 
HD curve for \gaia astrometry will certainly be conducted in the future.

\section{Conclusions}
\label{sect-conclusions}

Using the proper motions of the \gcrf4 quasars, we investigated three global patterns encoding 
three different physical effects: a distance-independent dipole pattern (glide) resulting from 
the acceleration 
of the Solar System barycentre relative to the rest frame of the Universe; a distance-dependent 
dipole pattern from cosmological proper motions, that is the distance-dependent reflex proper 
motions caused by the motion of the Solar System relative to the Cosmic Microwave Background 
Radiation; and the higher-degree patterns created by low-frequency gravitational waves 
perturbing the observed quasar proper motions.

The acceleration of the Solar System barycentre was detected already in the \gedr3 data, but
with \gdr4 this pattern is now detected on the 40$\sigma$ level (Table~\ref{tab:results}). 
Concerning the quoted uncertainties of the acceleration, the estimates given here are based
on a VSH expansion of the proper motion field up to degree 10, resulting in considerably
more conservative estimates than for the \gedr3 results. High stability of the results against 
the selection of sources by magnitude or colour has been demonstrated 
(Figs.~\ref{fig:all-split-G*} and \ref{fig:all20.5-split-pseudocolor}). The systematic part of the 
vector field of the \gcrf4 proper motions is so strongly dominated by the effect of the 
Solar System acceleration, that even simple statistics as shown in 
Fig.~\ref{fig:pmMedians} immediately reveal the signal. 
The new measurement is in general agreement with the measurement from \gedr3 
\citepads{2022A&A...667A.148G}, although a moderate tension in the amplitude of the 
acceleration at the level of 2$\sigma$ is noted. This is presumably due mainly to systematic 
errors in the \gedr3 proper motions. Nevertheless, the \gcrf4 data will be further scrutinised 
to assess the possible effect of other systematics on this measurement.

The distance-dependent cosmological proper motion is still beyond the reach of the \gdr4 
astrometry. However, the uncertainty of the best fit is around the expected magnitude of the 
effect of $\sim\!78\,\mu{\rm as}\,{\rm yr}^{-1}\,{\rm Mpc}$. We demonstrated that the 
cosmological proper motion does not affect the distance-independent glide at the level 
important for \gdr4 (and also at the expected accuracy of \gdr5). On the other hand, given 
the expected improvements in astrometric accuracy, the formal uncertainty of the parameter 
could drop to about $30\,\mu{\rm as}\,{\rm yr}^{-1}\,{\rm Mpc}$ for \gdr5, enabling a more 
serious discussion of the cosmological proper motion in that release. Obviously, an important 
topic here is to identify a consolidated and reliable set of nearby extragalactic sources to be 
used for future discussions of the effect.

Regarding the GW energy density, we have re-derived, in Appendix~\ref{sect-gwpms}, many
of the theoretical considerations known from the literature and incorporated important aspects 
of a realistic \gaia-like astrometric solution into this discussion. We demonstrated that the 
analysis of quasar proper motions can only provide limited information about the 
response-weighted GW energy density. The astrometric response factor depicted in 
Fig.~\ref{fig:d2} depends on the GW frequency. It explicitly appears in the expressions for the GW 
energy density given by Eqs.~(\ref{overline-Omega-s}) and 
(\ref{response-weighted-Omegagw-SGWB}). For a given single GW, the proper motions are 
only affected by the sine component of the GW signal and can therefore only provide a partial constraint 
on the GW energy density. Furthermore, we demonstrate that in the case when the 
low-frequency GW background is dominated by a moderate number of loud GW sources, 
no information on the GW energy density can be inferred from an analysis of proper motions. 
In the physically unlikely situation that the low-frequency GW background is dominated by 
just one GW source, it is possible to constrain the response-weighted partial GW energy 
density as given by Eq.~(\ref{1GW-upper-estimate}) for the \gdr4 astrometry. 
In the case of Stochastic Gravitational Wave Background, the formulas derived for a single 
GW remain valid statistically \citepads{1997ApJ...485...87G}. In Appendix~\ref{sect-caseC-SGWB} 
we elaborate on the exact meaning of this statement and argue that the statistical inference 
that should be applied in this case is very different from the one applicable in the case of a 
single GW. Equation~(\ref{sgwb-upper-estimate}) gives our 95\% confidence upper limit for 
the response-weighted energy density of the Stochastic Gravitational Wave Background with 
frequencies $\nu\lesssim6.00$\,nHz.

The discussion of the GW effects in proper motions of quasars can in the future be improved
in two directions. From Eq.~(9) of \citetads{2025A&A...695A.172G} one can see that a 
significant part of the GW signal with GW periods $\lesssim\!2$ time spans of the data
remains in the residuals of astrometric solution. These residuals give an access also to 
the cosine part of the GW signal and can be used to extract additional information in this 
frequency range. Another approach is to use the extended source models described in 
Sect.~3.2 of \citet{DR4-DPACP-208} to determine acceleration and jerk parameters,
which also provide access to the cosine part of the GW signal. These and other ideas will be 
studied in the future.

\gdr5, expected around 2031, represents the final step in the \gaia data processing. 
The major progress achieved in \gdr4 astrometry compared to \gedr{3} fosters the hope 
that we are on the track to exploit the full scientific potential of the final \gaia astrometric 
solution. With an expected improvement in the accuracy of the proper motions by a factor 
of $\sim\!2.8$, \gdr5 will certainly permit significant improvements to the discussions in 
this work and could reveal further astrophysical effects lurking in the \gaia astrometry.

\begin{acknowledgements}
This work has made use of data from the European Space Agency (ESA)
mission {\it Gaia} (\url{https://www.cosmos.esa.int/gaia}), processed
by the {\it Gaia} Data Processing and Analysis Consortium (DPAC,
\url{https://www.cosmos.esa.int/web/gaia/dpac/consortium}). Funding
for the DPAC has been provided by national institutions, in particular
the institutions participating in the {\it Gaia} Multilateral
Agreement.  The authors gratefully acknowledge the computing time made
available to them on the high-performance computer at the NHR Center
of TU Dresden. This center is jointly supported by the Federal
Ministry of Research, Technology and Space of Germany and the state
governments participating in the NHR (\url{https://www.nhr-verein.de/unsere-partner}).
This work has extensively used TOPCAT (Tool for OPerations on Catalogues And Tables,
\citeads{2005ASPC..347...29T}). MATLAB \citep{MATLAB} and {\sl Mathematica} \citep{Mathematica} were used
for computations, analysis and visualisations.
This work made use of \texttt{Astropy}:\footnote{https://www.astropy.org} 
a community-developed core Python package and an ecosystem of tools and resources for astronomy
\citep{astropy:2013, astropy:2018, astropy:2022}, the \texttt{Numpy} library \citep{harris2020array},
the \texttt{Scipy} library \citep{2020SciPy-NMeth}, the \texttt{Astroquery} library
\citep{2019AJ....157...98G}, the \texttt{Pandas} library \citep{mckinney-proc-scipy-2010},
and the \texttt{Matplotlib} graphics environment \citep{Hunter:2007}.
\end{acknowledgements}

\bibliographystyle{aa}

\begin{appendix}
\nolinenumbers
  

\section{Sensitivity of the acceleration estimate to the outlier filtering}
\label{sect-badfiltering}

The least-squares fits in this paper use the robust algorithm described in
Appendix~E.1--E.3 of \citetads{2022A&A...667A.148G}. When fitting VSH coefficients to
proper motions, it takes into account the correlation between the two proper motion
components, as given in \gdr{4}, but assumes that the proper motion errors of 
different sources are uncorrelated. For source $i\in{\cal I}$ (where ${\cal I}$ is the
set of sources potentially used in the fit), the deviation from the fit is measured by the 
Mahalanobis distance 
\begin{equation}\label{eq:Xmu}
X_i\equiv\sqrt{\Delta\vec{\mu}_i'\,\vec{C}_i^{-1}\,\Delta\vec{\mu}_i}\,.
\end{equation}
$\vec{C}_i$ is the $2\times 2$ covariance matrix of the proper motion components
of the source and
\begin{equation}\label{eq:Delta_mu}
\Delta\vec{\mu}_i = \begin{pmatrix} 
\mu_{\alpha*,i}-\overline{\mu}_{\alpha*,i}\\
\mu_{\delta,i}-\overline{\mu}_{\delta,i}
\end{pmatrix}\,
\end{equation}
is the residual vector, with $\overline{\mu}_{\alpha*,i}$, $\overline{\mu}_{\delta,i}$ 
denoting the fitted proper motion components. The least-squares solution minimises
\begin{equation}\label{eq:chi2}
X^2 = \sum_{i\in{\cal I}_{\rm used}} X_i^2\, ,
\end{equation}
where ${\cal I}_{\rm used}\subseteq{\cal I}$ is the subset of sources actually used in fit.
Minimising $X^2$ is equivalent to the standard chi-squared minimisation in weighted 
least-squares fitting. The only non-standard feature of the algorithm is the way 
${\cal S}_{\rm used}$ is determined, that is the outlier detection. The algorithm uses 
the median value $X_{0.5}$ of $X_i$ for all sources ($i\in{\cal I}$) as a measure of the 
overall scale of the deviations and rejects sources for which $X_i>\kappa X_{0.5}$, where 
$\kappa>0$ is the chosen clip limit. Normally $\kappa=3$ is used. 
Because the $X_i$ depends on the fitted parameters, which in turn depend on 
${\cal I}_{\rm used}$, the fit and outlier detection must be iterated until ${\cal I}_{\rm used}$
is stable. The algorithm includes a stopping rule in case the iterations oscillate cyclically
between different subsets.
 
The fits described in the main part of this paper always used $\kappa=3$, which rejected
0.67\% of the sources. Theoretically, if $\Delta\vec{\mu}_i\sim N(0,\vec{C}_i)$, we
expect $X_i$ to be approximately chi-squared distributed with 2 degrees of freedom, 
in which case $X_{0.5}=(\ln 4)^{1/2}\simeq 1.1774$ and the rejected fraction should be approximately $\exp(-\kappa^2\ln 2)\simeq 0.20$\% for $\kappa=3$. Because 
$\vec{C}_i$ are slightly underestimated (as indicated by the unit weight error of the
fits, see below), and because the error distribution is not quite Gaussian, a larger fraction 
is actually rejected. The same algorithm and the same clip limit $\kappa=3$ was used in 
the frame rotator of the astrometric solutions for \gaia EDR3 and DR4 
(\citeads{2021A&A...649A...2L}; \citealt{DR4-DPACP-208})
as well as in the calculation of the Solar System acceleration in \gaia EDR3 
\citepads{2021A&A...649A...9G}.

It is interesting to see how sensitive the fitted Solar System acceleration  
$\vec{g}=(\,g_x,\,g_y\,g_z)$ is to the choice of clip limit. Although the \gcrf{3} sample
is expected to be very clean, it will inevitably contain some distant Galactic stars
that could bias the estimation of $\vec{g}$. These contaminants should be more
common among the higher values of $X_i$ and a smaller clip limit could therefore
give a slightly cleaner sample, and a less biased estimate of the acceleration.
Table~\ref{tab:results-clip-filter} shows the fits obtained for different values of 
$\kappa$, all the way down to $\kappa=1$, which removes half the sample.
In these fits the full sample ${\cal I}$ consists of the $N=1\,677\,317$ sources 
with $G^*\le20.5$. The fit with $\kappa=3$ corresponds to the adopted estimate 
shown in Table~\ref{tab:results}. The formal uncertainties in Table~\ref{tab:results-clip-filter} 
differ slightly from the final ones in Table~\ref{tab:results}, which were obtained by 
bootstrapping.

\begin{table*}[t]
  \caption{Fitted Solar System acceleration for different values of the clip limit $\kappa$
  in the filter $X_i<\kappa X_{0.5}$.
\label{tab:results-clip-filter}}
  \footnotesize\setlength{\tabcolsep}{4pt}
\begin{center}
\begin{tabular}{lrrrrrrr}
\hline\hline
\noalign{\smallskip}
$\kappa$ & $N_{\rm used}$ & $N_{\rm out}$ & UWE & $|\ve{g}|$ & $g_x\pm\sigma_{g_x}$ & $g_y\pm\sigma_{g_y}$ & $g_z\pm\sigma_{g_z}$ \\[2pt]
\hline
&&&&&&&\\[-5pt]
1.0  &   838659  & 838658 & 0.595 & $5.487$ & $-0.201 \pm 0.274$ & $-4.570 \pm 0.192$ & $-3.031 \pm 0.214$\\     
1.5  &  1314940  & 362377 & 0.820 & $5.721$ & $-0.387 \pm 0.220$ & $-4.813 \pm 0.153$ & $-3.067 \pm 0.172$\\       
2.0  &  1556200  & 121117 & 0.967 & $5.876$ & $-0.163 \pm 0.200$ & $-4.979 \pm 0.140$ & $-3.116 \pm 0.156$\\
2.5  &  1641279  &  36038 & 1.044 & $5.845$ & $-0.148 \pm 0.194$ & $-4.964 \pm 0.136$ & $-3.083 \pm 0.152$\\     
3.0  &  1666122  &  11195 & 1.078 & $5.834$ & $-0.125 \pm 0.192$ & $-4.936 \pm 0.135$ & $-3.108 \pm 0.150$\\
3.5  &  1674038  &   3279 & 1.093 & $5.839$ & $-0.178 \pm 0.195$ & $-4.909 \pm 0.136$ & $-3.157 \pm 0.152$\\     
4.0  &  1677307  &     10 & 1.102 & $5.828$ & $-0.237 \pm 0.196$ & $-4.889 \pm 0.137$ & $-3.164 \pm 0.153$\\
4.5  &  1677317  &      0 & 1.102 & $5.814$ & $-0.235 \pm 0.196$ & $-4.876 \pm 0.137$ & $-3.158 \pm 0.153$\\     
5.0  &  1677317  &      0 & 1.102 & $5.814$ & $-0.235 \pm 0.196$ & $-4.876 \pm 0.137$ & $-3.158 \pm 0.153$\\[2pt]
\hline
\end{tabular}
\end{center}
\tablefoot{All fits are done with $l_{\rm max}=10$ for the $N=1\,677\,317$ \gcrf{4} sources 
with $G^*\le20.5$. $\kappa$ is the clip limit for the outlier elimination algorithm, $N_{\rm used}$ 
is the number of sources actually used in the fit (with $X_i<\kappa X_{0.5}$) and 
$N_{\rm out}=N-N_{\rm used}$ is the number of sources removed as outliers.
UWE is the unit weight error of the fit from 
Eq.~(\ref{eq:uwe}). Subsequent columns give the amplitude $|\vec{g}|$ of the fitted glide 
vector $\vec{g}$ and its components with formal $\pm1\sigma$ uncertainties from the fit, 
all expressed in $\mu$as\,yr$^{-1}$.}
\end{table*}

\begin{table*}
  \caption{Fitted Solar System acceleration for different values of $p$ in the filter $Y_i<p$.
\label{tab:results-pm-filter}}
  \footnotesize\setlength{\tabcolsep}{4pt}
\begin{center}
\begin{tabular}{lrrrrrrr}
\hline\hline
\noalign{\smallskip}
$p$ & $N_{\rm used}$ & $N_{\rm out}$ & UWE & $|\ve{g}|$ & $g_x\pm\sigma_{g_x}$ & $g_y\pm\sigma_{g_y}$ & $g_z\pm\sigma_{g_z}$ \\[2pt]
\hline
&&&&&&&\\[-5pt]
1.0 &    589320 & 1087997 & 0.480 & $1.103$ & $-0.104 \pm 0.171$ & $-1.032 \pm 0.120$ & $-0.376 \pm 0.134$\\     
1.5 &   1038286 &  639031 & 0.685 & $2.401$ & $-0.146 \pm 0.180$ & $-2.012 \pm 0.126$ & $-1.302 \pm 0.141$\\     
2.0 &   1366428 &  310889 & 0.848 & $3.642$ & $-0.098 \pm 0.185$ & $-3.114 \pm 0.130$ & $-1.886 \pm 0.144$\\     
2.5 &   1547337 &  129980 & 0.961 & $4.698$ & $-0.124 \pm 0.189$ & $-4.014 \pm 0.133$ & $-2.438 \pm 0.148$\\       
3.0 &   1627277 &   50040 & 1.029 & $5.314$ & $-0.131 \pm 0.191$ & $-4.502 \pm 0.134$ & $-2.819 \pm 0.149$\\
3.5 &   1657925 &   19392 & 1.065 & $5.610$ & $-0.173 \pm 0.191$ & $-4.731 \pm 0.134$ & $-3.009 \pm 0.149$\\
4.0 &   1669436 &    7881 & 1.084 & $5.742$ & $-0.145 \pm 0.193$ & $-4.835 \pm 0.135$ & $-3.093 \pm 0.151$\\
4.5 &   1674503 &    2814 & 1.094 & $5.785$ & $-0.176 \pm 0.195$ & $-4.869 \pm 0.137$ & $-3.119 \pm 0.152$\\
5.0 &   1677317 &       0 & 1.102 & $5.814$ & $-0.235 \pm 0.196$ & $-4.876 \pm 0.137$ & $-3.158 \pm 0.153$\\[2pt]
\hline
\end{tabular}
\end{center}
\tablefoot{All fits are done with $l_{\rm max}=10$ for the $N=1\,677\,317$ \gcrf{4} sources 
with $G^*\le20.5$. $p$ defines the proper motion filter $Y_i<p$ used in the fit, where
$Y_i$ is given by Eq.~(\ref{eq:Ymu}). $N_{\rm used}$ is the number of sources actually 
used in the fit (with $Y_i<p$) and $N_{\rm out}= N-N_{\rm used}$ is the number of sources 
removed for the fit. UWE is the unit weight error of the fit from 
Eq.~(\ref{eq:uwe}). Subsequent columns give the amplitude $|\vec{g}|$ of the fitted glide 
vector $\vec{g}$ and its components with formal $\pm1\sigma$ uncertainties from the fit, 
all expressed in 
$\mu$as\,yr$^{-1}$.}
\end{table*}

The fits in Table~\ref{tab:results-clip-filter} are stable within a fraction of their uncertainties
for $\kappa\gtrsim 2$, over which range $|\vec{g}|$ changes by about 1\%. 
The largest variation is observed in $g_x$ between $\kappa=3$ and 4 and amounts 
to $0.112\,\mu$as\,yr$^{-1}$, less than 60\% of the uncertainty in $g_x$.
These differences are similar to the changes described in Sect.~\ref{subsect-acc} from
various quality cuts and confirm that the glide parameters obtained with $\kappa=3$ 
are quite robust. However, for $\kappa<2$ the fits deviate more strongly from the adopted 
values and in particular $|\vec{g}|$ diminishes significantly with the more aggressive clipping.

Table~\ref{tab:results-clip-filter} also reports the unit weight error (UWE) obtained in
the different fits. This is the square root of the reduced chi-squared goodness-of-fit,
\begin{equation}\label{eq:uwe}
\text{UWE} = \sqrt{\frac{X^2}{2N_{\rm used}-N_{\rm par}}}\,,
\end{equation}
where $2N_{\rm used}$ is the number of data points used (i.e.\ two proper motion components
per source) and $N_{\rm par}$ is the number of fitted parameters. For the VSH fits with
$l_{\rm max}=10$ we have $N_{\rm par}=2l_{\rm max}(l_{\rm max}+2)=240$. 
For well-behaved data we expect $\text{UWE}\simeq 1.0$ if the $\vec{C}_i$ are correctly 
estimated and the model fits the data reasonably well. The values in the table indicate that
the uncertainties in $\vec{C}_i$ are underestimated by 7--10\%, which is in line with
other estimates for the \gdr4 data \citep{DR4-DPACP-208}.

The selection of sources for both \gaia-CRF3 and \gaia-CRF4 
\citep{2022A&A...667A.148G,DR4-DPACP-229} used a range of different criteria to create
a sample with minimal contamination from Galactic and other unsuitable sources.
One of the criteria was that the proper motion components should be small compared
with their uncertainties. This criterion used the Mahalanobis distance from zero proper motion, 
\begin{equation}\label{eq:Ymu}
Y_i = \sqrt{\begin{pmatrix}\,\mu_{\alpha*,i} && \mu_{\delta,i}\end{pmatrix}\,
\vec{C}_i^{-1}  \begin{pmatrix}\,\mu_{\alpha*,i} \\  \mu_{\delta,i} \end{pmatrix}}\,,
\end{equation}
and required $Y_i<5$, which is thus satisfied for all \gcrf{4} sources. In contrast to 
$X_i$, this statistic does not depend on the fit and can be precomputed for all sources,
and it is therefore convenient for the selection of potential \gaia-CRF candidates.
($Y_i$ was called $X_\mu$ in \citeads{2022A&A...667A.148G}, but the notation was changed 
here to avoid confusion with $X_i$.)

Given that the glide components $\overline{\mu}_{\alpha*,i}$ and $\overline{\mu}_{\delta,i}$ 
in Eq.~(\ref{eq:Delta_mu}) are less than 6\muasyr in absolute value, whereas the median 
uncertainties in proper motion are about 150\muasyr, we expect that differences between 
$X_i$ and $Y_i$ in general should be very small; indeed their median values for the 
$G^*\le 20.5$ sample are very similar: 1.267760 and 1.268558, respectively. This small
difference reflects the subtlety of the effect, but is highly significant in view of the
large number of sources and the high quality of the data.

In general the optimum filtering of outliers is a compromise between two conflicting
desiderata: to reduce accidental errors by increasing the sample size, and to reduce
bias caused by contaminants by stronger filtering. For the acceleration estimate
$\kappa=3$ is probably to optimal, as judged for example from the uncertainties in 
Table~\ref{tab:results-clip-filter}, which have a minimum for this clip limit in all three 
components of $\vec{g}$. Moreover, the corresponding $\text{UWE}=1.078$ is 
close to the unit weight error of the parallaxes in the $G^*\le 20.5$ sample, which is 
1.073 after correction for the tentative parallax bias \citep{DR4-DPACP-207}. 
These values are presumably representative for the overall underestimation of the 
astrometric uncertainties in the quasar sample.

It is very important that the outlier rejection algorithm is centred on the fit in order
to avoid selection bias. This is illustrated in Table~\ref{tab:results-pm-filter} where
estimates of $\vec{g}$ are computed exactly as in Table~\ref{tab:results-clip-filter},
except that the filtering $Y_i<p$ was used for different values of $p$ (instead of
$X_i<\kappa X_{0.5}$).
With $p=5$ no source was removed because all \gcrf{4} sources by construction 
have $Y_i<5$. Results are therefore the identical in the last line of the tables.
However, for smaller values of $p$ the estimated components become appreciably 
smaller, and the solutions are clearly biased towards zero at least for $p<4$.
This is not unexpected, because in the limit $p\rightarrow 0$ one must obtain
$\vec{g}=0$. What is surprising, however, is that already a seemingly `reasonable' 
filtering with (say) $p=3$, which removes only 3\% of the sources, produces a 
very significant bias. The results in
Table~\ref{tab:results-pm-filter} could serve as warning to users of the \gaia data
that great care must be taken in the handling of outliers when looking for subtle
effects in large data samples.

We stress that the use of the filter $Y_i<5$ in the construction of \gcrf{4} did not 
lead to any loss of data and did not introduce a selection bias in the glide. We checked 
explicitly that if the proper motions in Eq.~(\ref{eq:Ymu}) were corrected for the expected 
glide (using the values from Table~\ref{tab:results}), around $\sim\,$50 of the current 
\gcrf{4} sources would be removed by the filter, while another $\sim\,$50 sources 
that are currently not in \gcrf{4} would be included instead. 
These numbers are too small to influence the VSH fits at a level important for \gdr4.
For \gcrf{5}, however, where the uncertainties in proper motions are expected to be a 
factor $\sim\,$2.8 smaller, it will be necessary to take into account the glide already 
in the initial selection of the sample.


\section{Quasar proper motions induced by continuous gravitational waves}
\label{sect-gwpms}

\def\tsp{\phantom{\scriptscriptstyle{.}}}

The aim of this appendix is to re-derive and expand upon the standard formulas for the energy density of gravitational waves measured from astrometric observations, which were first derived by \citetads{1997ApJ...485...87G} and have since been discussed and improved in various ways, e.g., by \citetads{2011PhRvD..83b4024B}. Our main objective is to incorporate aspects related to the \gaia-like astrometric solution into this discussion. We also propose statistical inference procedures that are appropriate for estimating the gravitational wave energy density from proper motions.

\subsection{General considerations}

In the literature one often sees the claim that continuous gravitational waves (GW) with periods 
$P_{\rm gw}$ greater than the time span $T$ of astrometric observations are completely absorbed 
by the proper motions (and positions) of the astrometric sources.  
However, \citetads{2025A&A...695A.172G} demonstrated that the reality is considerably more 
complicated. A \gaia-like astrometric solution represents a least-squares (LSQ) solution of the 
available observational data determining not only the standard astrometric parameters, but also the 
attitude and calibration parameters of the instrument as nuisance parameters. 
\citetads{2025A&A...695A.172G} simulated a signal of a continuous GW with a fixed frequency 
in \gaia-like astrometric observations (assuming $T=5.0$\,yr) and computed a standard 
astrometric solution that treats the GW signal as a special kind of noise. Simulating a random 
set of GWs, the authors analysed the resulting astrometric solutions. In particular, their Fig.~3 
shows the typical magnitudes of the GW effects in the positions, proper motions, parallaxes, 
attitude parameters, and the astrometric residuals. One can see that also for $P_{\rm gw}\ge T$
 the GW signal affects all these quantities. Thus, for $P_{\rm gw}=T$ the astrometric effects 
of a GW are by no means dominated by changes in the proper motions and positions: all other 
parameters of the astrometric solution are significantly perturbed as well. It is only for 
considerably longer GW periods, say $P_{\rm gw}\gtrsim 4T$, that almost all the GW effects 
go to the proper motions and positions. Figure~4 of \citetads{2025A&A...695A.172G} 
shows the sky distribution of the astrometric parameters for $P_{\rm gw}=4T$, and the 
expected quadrupole patterns in the errors of both proper motions and positions are indeed 
visible.

A useful model for the effects in positions and proper motions for GWs with $P_{\rm gw}\gtrsim T$ 
is Eqs.~(1)--(2) of \citetads{2025A&A...695A.172G}. Here the effects of the parallax are neglected 
and a simple linear regression is computed over an infinite number of observations uniformly 
distributed over the time interval of observations. Figure~3 of that paper shows that the model
is a reasonable approximation for the effects in positions and proper motions for 
$P_{\rm gw}\gtrsim T$. In this paper we are only interested in the effects in proper motions. 
Combining Eqs.~(2), (A.11), (A.14), and (A.25) of \citetads{2025A&A...695A.172G} with Eq.~(38) 
and the related discussion in \citetads{2018CQGra..35d5005K} yields the following formula for 
the vector field of the GW perturbations in proper motion:
\begin{equation}
  \label{lin-pm}
  \delta\vec{\mu}=
  \begin{pmatrix}
    \Delta\mu_{\alpha*}\\
    \Delta\mu_\delta
  \end{pmatrix}
  =2\pi\nu\,d(y)\,\vec{D}\vec{h}_s=2\pi\nu\,d(y)\,\vec{V}_s\,,
\end{equation}
where
\begin{equation}
  \label{lin-h}
  \vec{h}_s=
  \begin{pmatrix}
    h^+_s\\
    h^\times_s
  \end{pmatrix}\, 
\end{equation}
contains the sine components of the GW strain parameters (see Sect.~\ref{subsect-GW-prel}), 
$\nu$ is the frequency of the GW, $y=\pi\nu T$, and $d(y)$ is a function (in the range 0 to 1)
describing the response of the proper motions to a GW signal of a given frequency $\nu$:
\begin{equation}
  d(y)={3\over y^3}\left(\sin y-y\cos y\right)
=1-{1\over 10}\,y^2+{1\over 280}\,y^4+O(y^6)\,.
\end{equation}
$\vec{D}$ is a $2\times 2$ matrix which depends only on the direction of GW propagation
$(\alpha_{\rm gw},\delta_{\rm gw})$ and the position of the source under consideration.
The explicit form of $\vec{D}$ is not needed for the present discussion (see Appendix~A.1 of 
\citealt{2025A&A...695A.172G} for exact definitions of this and other quantities). 
The vector field $\vec{V}_s=\vec{D}\vec{h}_s$ is discussed in Sect.~6 of 
\citet{2018CQGra..35d5005K}. It has the following toroidal ($\widetilde{P}^{\,\rm T}_l$) 
and spheroidal ($\widetilde{P}^{\,\rm S}_l$) powers; 
\begin{eqnarray}
\label{P-TS-0}
&&\widetilde{P}^{\,\rm T}_1=\widetilde{P}^{\,\rm S}_1=0\,,
\\
\label{P-TS}
&&\widetilde{P}^{\,\rm T}_l=\widetilde{P}^{\,\rm S}_l=2f_l^2 h_s^2\,,\ l\ge2\,,
\\
&&h_s^2=|\vec{h}_s|^2=\left(h^+_s\right)^2+\left(h^\times_s\right)^2\,,
\\
\label{fl}
&&f_l=(-1)^l\,{2\over l\,(l+1)}\,\sqrt{(2l+1)\,\pi\over(l-1)\,(l+2)},\ l\ge2\,. 
\end{eqnarray}
\noindent
A well-known property of the vector field $\vec{V}_s$ is that the quadrupole harmonic with 
$l=2$ contains $5/6$ of the total power of this vector field (\citeads{1997ApJ...485...87G};
\citeads{2011PhRvD..83b4024B}; see also Eq.~52 of \citeads{2018CQGra..35d5005K}):
\begin{equation}
\label{P2-ratio}
{\widetilde{P}_2^{\,\rm T}+\widetilde{P}_2^{\,\rm S}\over\sum\limits_{l=2}^\infty(\widetilde{P}_l^{\,\rm T}+\widetilde{P}_l^{\,\rm S})}={5\over 6}\,.
\end{equation}
The perturbation $\delta\vec{\mu}$ thus depends on only two of four strain parameters 
of the GW introduced for example in Appendix~A.1 of \citet{2025A&A...695A.172G}. 
$h^+_s$ and $h^\times_s$ describe the part of the GW signal that is proportional to the 
sine of the GW signal phase relative to the mean epoch of observation,
$t_0$ (where the observations cover the interval $[t_0-T/2,\,t_0+T/2]$). 
The other two strain parameters, $h^+_c$ and $h^\times_c$, describe the cosine part of
the GW signal, which only affects the mean source positions.

The tilde in $\widetilde{P}^{\,\rm T}_l$ and $\widetilde{P}^{\,\rm S}_l$ indicates that these 
are the VSH powers of the vector field $\vec{V}_s$ directly associated with the sine component of
the GW. We proceed now to discuss the VSH powers of the vector field of $\delta\vec{\mu}$, 
which are denoted $P^{\rm T}_l$, $P^{\rm S}_l$, and $P_l=P^{\rm T}_l+P^{\rm S}_l$ 
without a tilde. For the quadrupole powers ($l=2$) we have from Eq.~(\ref{lin-pm}), 
(\ref{P-TS}), and (\ref{fl}):
\begin{equation}
\label{energy-vs-overlineP2}
P_2=(2\pi\nu)^2\,R(\nu)\,\left(\widetilde{P}_2^{\,\rm T}+\widetilde{P}_2^{\,\rm S}\right) 
= {5\pi\over 9}\,{(2\pi\nu)}^2\,R(\nu)\,h_s^2\,,
\end{equation}
where $R(\nu)=d^2(\pi\nu T)$ is the astrometric response factor depicted in Fig.~\ref{fig:d2}. 
From the properties of the VSH powers of $\vec{V}_s$ we have $P_2^{\rm T}=P_2^{\rm S}=P_2/2$. 
Thanks to the linear relation between the vector fields $\vec{V}_s$ and $\delta\vec{\mu}$ in 
Eq.~(\ref{lin-pm}), the VSH powers $P_l^{\rm T}$ and $P_l^{\rm S}$ of the perturbations in
proper motions $\delta\vec{\mu}$ also satisfy Eq.~(\ref{P2-ratio}). We stress, however, that 
Eq.~(\ref{energy-vs-overlineP2}) holds true independently of the ratio given by Eq.~(\ref{P2-ratio}).

The well-known result for the energy density $T_{\rm gw}$ of a continuous, monochromatic 
plane gravitational wave with frequency $\nu$ can be derived from the standard Isaacson 
stress-energy tensor:
\begin{eqnarray}
&&T_{\rm gw}={c^2\over 32\pi G}\,{(2\pi\nu)}^2\,h^2\,,
\\
&&h^2=h_s^2+h_c^2\,,
\\
&&h_c^2=\left(h^+_c\right)^2+\left(h^\times_c\right)^2\,.
\end{eqnarray}
where the strain parameters $h^+_c$ and $h^\times_c$ describe the part of the GW signal 
that is an even function of $t-t_0$ as discussed above. Following many authors, including 
\citetads{1997ApJ...485...87G}, we express the GW energy density as its ratio to the closure 
density of the Universe \hbox{$T_{\rm cl}=3c^2{(8\pi G)}^{-1}H_0^2$}; thus
\begin{eqnarray}
\label{Omega-gw}
&&\Omega_{\rm gw}=T_{\rm gw}/T_{\rm cl}=\Omega^c_{\rm gw}+\Omega^s_{\rm gw}\,,
\\
\label{Omega-gw-c}
&&\Omega^c_{\rm gw}={1\over 12 H_0^2}\,{(2\pi\nu)}^2\,h^2_c\,,
\\
\label{Omega-gw-s}
&&\Omega^s_{\rm gw}={1\over 12 H_0^2}\,{(2\pi\nu)}^2\,h^2_s\,.
\end{eqnarray}
Here $H_0$ is the Hubble constant. Again, it is only $\Omega^s_{\rm gw}$ that affects the proper motions.

From the general considerations above it is clear that the quadrupole coefficients of
the proper motion perturbations, and especially the quadrupole power $P_2$, is the
main observable from which the energy density of the low-frequency GWs can be
derived -- at least in principle, and subject to various constraints set by the process
of observation.

We now investigate what can be learnt from the quadrupole power $P_2$ in the idealised
case of no observational noise. (The case of noisy observations is discussed in 
Appendix~\ref{sect-noise}.) Three cases are distinguished for which we obtain quite 
different answers.

\subsection{Case A: a single gravitational wave}
\label{sec-caseA}

All the formulas above are valid for the case of a single GW. 
Substituting Eq.~(\ref{energy-vs-overlineP2}) into Eq.~(\ref{Omega-gw-s}) we have
\begin{eqnarray}
\label{Omega-s-gw-H0-P2}
&&{\overline\Omega}^s_{\rm gw}={3\over20\,\pi}\,H_0^{-2}\,P_2\,,
\end{eqnarray}
where we introduced the response-weighted partial GW energy density 
\begin{eqnarray}
\label{overline-Omega-s}
&&{\overline\Omega}^s_{\rm gw}=R(\nu)\,\Omega^s_{\rm gw}\,.
\end{eqnarray}
Denoting $h_{70}=H_0/\bigl(70\ {\rm km}\,{\rm s}^{-1}{\rm Mpc}^{-1}\bigr)$ 
and taking into account that, for a single GW, 
$P_2=P^{\rm T}_2+P^{\rm S}_2=2\,P^{\rm T}_2=2\,P^{\rm S}_2$, we find
\begin{equation}
\label{omega-s-0.00043}
h_{70}^2\,{\overline\Omega}^s_{\rm gw}=
0.000437944\ {P^{\rm S}_2\over 1\,\mu{\rm as}^2{\rm yr}^{-2}}\,.
\end{equation}
\noindent
One can equivalently use $P^{\rm T}_2$, $P^{\rm S}_2$ or $P_2/2$ in the right-hand side of this formula. 

For an individual continuous GW, the quasar proper motions cannot be used to compute the 
energy density of that GW, since $h^2$ cannot be computed from $h_s^2$ and thus only 
$\Omega^s_{\rm gw}$, but not $\Omega_{\rm gw}$, can be estimated even if the frequency 
$\nu$ and the response factor $R(\nu)$ for this GW were known. Because 
$\Omega_{\rm gw}^s\le \Omega_{\rm gw}$ this only gives a lower limit estimate of the total 
energy density $\Omega_{\rm gw}$. Moreover, if only proper motions are analysed, there 
is no way to measure the GW frequency $\nu$ and thus no way to know $R(\nu)$. This means 
that proper motions can only be used to estimate the response-weighted partial GW energy 
density ${\overline\Omega}^s_{\rm gw}$, which is by itself a lower estimate of 
$\Omega^s_{\rm gw}$: ${\overline\Omega}^s_{\rm gw}\le\Omega^s_{\rm gw}$. 
This latter aspect can be mitigated if one assumes that $P_{\rm gw}>6T$, so that 
$R(\nu)>0.95$ (see Fig.~\ref{fig:d2}) which can be neglected in some applications. 

Another aspect arises from observational noise, which is always present in real proper motions. 
The statistical inference will be discussed in Appendix~\ref{sect-noise} below. Observational 
noise, and especially the presence of systematic errors, which must also be assumed, means 
that only an upper limit on ${\overline\Omega}^s_{\rm gw}$ can be given. This upper limit 
cannot be used to infer any information on the total energy density $\Omega_{\rm gw}$.

On the other hand, if the random and systematic errors are sufficiently small, and a single
GW of sufficient power dominates the low-frequency domain of the GWs, then it is possible
to derive more than just ${\overline\Omega}^s_{\rm gw}$ from the quasar proper motions. 
Using Eq.~(\ref{lin-pm}) along the lines of Sect.~3.2 of \citet{GeyerGW2026}, it is also
possible to derive the propagation direction $(\alpha_{\rm gw}, \delta_{\rm gw})$ of the GW
as well as the combinations $\nu\sqrt{R(\nu)}\,h^+_s$ and  $\nu\sqrt{R(\nu)}\,h^\times_s$. 
We do not elaborate on this possibility here.

\subsection{Case B: a finite ensemble of gravitational waves}
\label{sec-caseB}

Here we consider the case of a superposition of $N$ plane GWs with different frequencies $\nu_i$, 
strain parameters $h^+_{s,\,i}$, $h^\times_{s,\,i}$, and propagation directions 
$(\alpha_{{\rm gw},\,i},\delta_{{\rm gw},\,i})$. Equation~(\ref{lin-pm}) gives the perturbation in
proper motions induced by a single GW as a function of its parameters. We now need to 
compute the vector sum of $N$ such contributions. To do this, we first need an explicit formula 
for the VSH expansion of the $\vec{V}_s$ appearing in Eq.~(\ref{lin-pm}).

Consider two Cartesian coordinate systems ${\cal S}$ and $\tilde{\cal S}$ of the same handedness. 
The systems are related by a rotation described by a matrix $\vec{R}$, such that for a given 
vector with components $\vec{x}$ in ${\cal S}$, the components $\tilde{\vec{x}}$ of the same
vector in $\tilde{\cal S}$ are given by
\begin{equation}
\label{rotation-def}
\tilde{\vec{x}} =\vec{R}\,\vec{x}\,.
\end{equation}
From the VSH coefficients of a given vector field in ${\cal S}$, one can compute 
the VSH coefficients in $\tilde{\cal S}$ using the well-known formalism of Wigner $D$-matrices 
(e.g.\ Sect.~3 of \citeads{2012A&A...547A..59M}). 
However, we only need the quadrupole components of the VSH expansion, and, 
as described in Sect.~3.2 of \citet{GeyerGW2026}, there is specifically for the quadrupole VSH 
coefficients a more convenient way to transform them from ${\cal S}$ to $\tilde{\cal S}$ than 
by means of the Wigner matrices. It uses the symmetric and trace-free (STF) $3\times3$ 
matrix with components depending on the quadrupole VSH coefficients in ${\cal S}$
\begin{equation}
  \label{matrixQ}
\vec{Q} =
\left(\hspace*{-2pt}
{\arraycolsep=4pt
\begin{array}{rrr}
-g_{20}+\!\!\sqrt{6}\,g_{22}^\Re & -\!\sqrt{6}\,g_{22}^\Im & -\!\sqrt{6}\,g_{21}^\Re \\[3pt]
-\!\sqrt{6}\,g_{22}^\Im & -g_{20}-\!\!\sqrt{6}\,g_{22}^\Re & \sqrt{6}\,g_{21}^\Im \\[3pt]
-\!\sqrt{6}\,g_{21}^\Re & \sqrt{6}\,g_{21}^\Im & 2\,g_{20} \\
\end{array}
}
\right)\,,
\end{equation}
\noindent
where $g_{2m}$ are placeholders for the toroidal $t_{2m}^{(x)}$ or spheroidal $s_{2m}^{(x)}$ 
VSH coefficients. The factor $\sqrt{6}$ comes from the particular normalisation of the VSH used
 here. The matrix
\begin{equation}
  \label{Qtilde}
 \tilde{\vec{Q}}=\vec{R}\,\vec{Q}\,\vec{R}^\prime\,
\end{equation}
then depends on the corresponding VSH coefficients in $\tilde{\cal S}$ in exactly the same way 
as in Eq.~(\ref{matrixQ}). (Here and below, $\vec{A}^\prime$ denotes the transpose of 
matrix $\vec{A}$.) Using Eq.~(\ref{matrixQ}), the VSH coefficients in $\tilde{\vec{S}}$ 
can be read off from the matrix $\tilde{Q}$. For any matrix of the form (\ref{matrixQ}), the corresponding power $P_2$ is obtained as (${\rm Tr}$ stands for the trace of a matrix):
\begin{equation}
\label{P-Q}
P_2={1\over 6}\,{\rm Tr}\left(\vec{Q}\,\vec{Q}\right)\,.
\end{equation}
In the special coordinate system where the direction of the GW is 
$\alpha_{\rm gw}=3\pi/2$, $\delta_{\rm gw}=\pi/2$, the VSH expansion of $\vec{V}_s$ 
is given by Eq.~(48) of \citetads{2018CQGra..35d5005K}: only $g_{22}^\Re$ and $g_{22}^\Im$ 
are non-zero, which simplifies Eq.~(\ref{matrixQ}) in these special coordinates to
\begin{eqnarray}
\label{Q-T-simple}  
&&\vec{Q}^{\rm T}(h^+_s,h^\times_s) = \sqrt{5\pi\over 6}\times\,
\left(\hspace*{-2pt}
{\arraycolsep=4pt
\begin{array}{rrr}
  h^\times_s & -h^+_s & 0 \\[2pt]
  -h^+_s & -h^\times_s & 0\\[2pt]
  0 & 0 & 0 
\end{array}
}
\right)\,,
\\
\label{Q-S-simple}
&&\vec{Q}^{\rm S}(h^+_s,h^\times_s) = \sqrt{5\pi\over 6}\times\,
\left(\hspace*{-2pt}
{\arraycolsep=4pt
\begin{array}{rrr}
  -h^+_s & -h^\times_s & 0 \\[2pt]
  -h^\times_s & h^+_s & 0\\[2pt]
  0 & 0 & 0 
\end{array}
}
\right)\,,
\end{eqnarray}
corresponding to the toroidal and spheroidal VSH coefficients of $\vec{V}_s$. 
Then, using the rotation matrix (see, e.g., Eq.~A.10 of \citeads{2025A&A...695A.172G})
\begin{equation}
\label{matrix-P}
\vec{R}= \left(\hspace*{-3pt}
{\arraycolsep=3pt
\begin{array}{rrr}
-\sin\alpha_{\rm gw} & -\cos\alpha_{\rm gw}\sin\delta_{\rm gw} & \cos\alpha_{\rm gw}\cos\delta_{\rm gw}\\
\cos\alpha_{\rm gw} & -\sin\alpha_{\rm gw}\sin\delta_{\rm gw} & \sin\alpha_{\rm gw}\cos\delta_{\rm gw}\\
0 & \cos\delta_{\rm gw} & \sin\delta_{\rm gw}
\end{array}
}
\hspace*{-3pt}
\right)
\,,
\end{equation}
and Eq.~(\ref{Qtilde}), one gets matrices $\tilde{\vec{Q}}^{\rm X}$ in the coordinate system 
where the GW propagation direction is given by some arbitrary $\alpha_{\rm gw}$ and 
$\delta_{\rm gw}$. Here and below, the superscript ${\rm X}$ is either ${\rm T}$ or ${\rm S}$. 
The matrices $\tilde{\vec{Q}}^{\rm X}$ therefore describe the quadrupole VSH coefficients of 
$\vec{V}_s$ due to one GW, and the corresponding powers $\tilde{P}_2^{\rm X}$ are 
then obtained by means of Eq.~(\ref{P-Q}).

Going back to the effect of $N$ gravitational waves in the proper motions, we need to sum the contributions of $N$ individual GWs in Eq.~(\ref{lin-pm}).
For each of the GWs, we use Eqs.~(\ref{Qtilde}) and (\ref{Q-T-simple})--(\ref{matrix-P}) to get matrices $\tilde{\vec{Q}}^{\rm X}$. Then, summing up the contributions of all $N$ GWs, we get two matrices of the quadrupole toroidal and spheroidal VSH coefficients of the resulting vector field of the proper motion errors:
\begin{equation}
  \label{overline-Q}
\overline{\vec{Q}}^{\rm X}=\sum_{i=1}^N 2\pi\nu_i\,d(y_i)\,\vec{R}_i\,\vec{Q}^{\rm X}_i\,\vec{R}_i^{\prime}\,,
\end{equation}
\noindent 
where $\vec{Q}^{\rm X}_i=\vec{Q}^{\rm X}(h^+_{s,\,i},h^\times_{s,\,i})$ and $\vec{R}_i$
are given by Eqs.~(\ref{Q-T-simple})--(\ref{matrix-P}) and (\ref{matrix-P}) for respective GW. 
The corresponding toroidal and spheroidal powers $P_2^{\rm X}$ can then be computed using Eq.~(\ref{P-Q}).

Using the same software and setup as described in \citetads{2025A&A...695A.172G}, we performed 
a number of numerical simulations of \gaia-like astrometric solutions. In these simulations, each 
with $10^6$ sources and $T=5$\,yr of \gaia-like observational data, we introduced a signal of 
$N$ GWs, with $N$ varying from 2 to 100 with periods $P_{\rm gw}\ge T$. The simulations 
demonstrate that Eq.~(\ref{overline-Q}) accurately reproduces the resulting quadrupole 
VSH coefficients of the proper motion errors.

The total energy density of the $N$ GWs is obtained by summing up the $N$ individuals 
contributions according to Eqs.~(\ref{Omega-gw})--(\ref{Omega-gw-s}). As was the case 
already for one GW, the proper motions of quasars can only be used to discuss the
partial energy density $\Omega^s_{\rm gw}$ given by Eq.~(\ref{Omega-gw-s}). 
Assuming that the $N$ GWs are independent of each other (have random parameters), 
and that the averaging in the definition of the energy density of GWs is computed over 
an infinite time span, we have
\begin{eqnarray}
\label{Omega-gw-s-N}
&&
\Omega^s_{\rm gw}={1\over 12 H_0^2}\,\sum_{i=1}^N{(2\pi\nu_i)}^2\,
\left({\left(h^+_{s,\,i}\right)}^2+{\left(h^\times_{s,\,i}\right)}^2\right)\,.
\end{eqnarray}
The response-weighted partial energy density is similarly obtained as
\begin{eqnarray}
\label{Omega-gw-s-N-d2}
&&
{\overline\Omega}^s_{\rm gw}={1\over 12 H_0^2}\,\sum_{i=1}^N{(2\pi\nu_i)}^2\,R(\nu_i)\,\left({\left(h^+_{s,\,i}\right)}^2+{\left(h^\times_{s,\,i}\right)}^2\right)\,.
\end{eqnarray}
\noindent
Because $0\le R(\nu)\le1$, one obviously has 
$\overline{\Omega}^s_{\rm gw}\le\Omega^s_{\rm gw}$.

For a set of $N$ GWs one can see from Eq.~(\ref{overline-Q}) and the whole logic of summing 
up several vector fields, that no information on the GW energy density can be
obtained from the quadrupole powers, without additional assumptions about the individual 
GWs. This is true even if we only consider $\Omega^s_{\rm gw}$ or 
${\overline\Omega}^s_{\rm gw}$. If the quadrupole powers are interpreted in analogy with the
expressions for a single GW, Eq.~(\ref{Omega-s-gw-H0-P2}), one obtains a value which can
be either greater or less than the GW energy density (response-weighted or not):
\begin{eqnarray}
\label{N-GW-inequality}
&&{3\over 20\pi}\,H_0^{-2}\,\left(P_2^{\rm T}+P_2^{\rm S}\right) \lessgtr \Omega^s_{\rm gw}\,,
\\
\label{N-GW-inequality-R}
&&{3\over 20\pi}\,H_0^{-2}\,\left(P_2^{\rm T}+P_2^{\rm S}\right) \lessgtr {\overline\Omega}^s_{\rm gw}\,.
\end{eqnarray}
Moreover, the toroidal and spheroidal powers are no longer equal: 
$P_2^{\rm T} \lessgtr P_2^{\rm S}$. It is natural to expect that Eq.~(\ref{P2-ratio}) also fails. 
This situation holds even if $d(y_i)=1$ for all the GWs. We have verified these conclusions 
by dedicated numerical simulations.

Therefore, in the case where the GW background is dominated by a moderate number of strong 
GW sources, no information on the GW energy density can be obtained from an analysis of 
quasar proper motions.

\subsection{Case C: Stochastic Gravitational Wave Background}
\label{sect-caseC-SGWB}

\subsubsection{Assumptions} 

For the Stochastic Gravitational Wave Background (SGWB) we consider the simplest case of an 
isotropic unpolarized general-relativistic SGWB (\citeads{2011PhRvD..83b4024B}; 
\citeads{2017LRR....20....2R}; \citeads{2023PhRvD.107d3018A} and references therein). 
We assume that the metric perturbation results from a Gaussian random process triggered by 
the central limit theorem. We assume that this Gaussian random process is zero-mean and 
stationary. Since the proper motions depend linearly on the metric perturbation, the 
corresponding vector field also results from a stationary zero-mean Gaussian random process. 
In this case, $N$ tends to infinity in the formulas in the previous section, the directions of the 
GW should be considered as uniformly distributed over the sky, and the frequency and the 
strain parameters should be independent random variables. For a particular realisation of the 
GW parameters in the SGWB, the VSH coefficients and the corresponding VSH powers are 
random variables. Due to the SGWB isotropy, the assumption of the zero-mean 
Gaussianity, and our particular VSH conventions, the quadrupole VSH coefficients 
$\left(g_{20}, \sqrt{2}\,g_{21}^\Re, \sqrt{2}\,g_{21}^\Im, \sqrt{2}\,g_{22}^\Re, 
\sqrt{2}\,g_{22}^\Im\right)$ are all distributed as $N(0,\Sigma^2)$ with the same variance 
$\Sigma^2$. Here the character `$g$' can be replaced either by `$t$'  or `$s$' to represent 
the toroidal or spheroidal coefficients. The variance $\Sigma^2$ characterises only the 
quadrupole VSH coefficients and would have a different (smaller) value for the VSH 
coefficients of a higher degree (the corresponding relation can be established using 
Eq.~\ref{P-TS}). $\Sigma^2$ is the so-called `cosmic variance', sometimes 
also called `sample variance' \citepads{2023PhRvD.107d3018A}. For one Universe, we have 
one realisation of the SGWB and only one set of random values of the VSH coefficients of the
proper motions. It is this variance $\Sigma^2$ that reflects the response-weighted energy 
density of the SGWB when analysing the quasar proper motions.

The quadrupole VSH coefficients of the vector field of proper motions should be considered 
as 10 independent realisations of the SGWB signal in proper motions, rather than ten 
measurements of some underlying quantity. Making use of the rotational invariance, we 
consider three vectors: two 5-dimensional vectors $\vec{t}_2$ and $\vec{s}_2$, and one 
10-dimensional vector $\vec{p}_2$:
\begin{eqnarray}
&&\vec{t}_2={\left(t_{20}, \sqrt{2}\,t_{21}^\Re, \sqrt{2}\,t_{21}^\Im, \sqrt{2}\,t_{22}^\Re, \sqrt{2}\,t_{22}^\Im\right)}^{\prime}\,,
\\  
&&\vec{s}_2={\left(s_{20}, \sqrt{2}\,s_{21}^\Re, \sqrt{2}\,s_{21}^\Im, \sqrt{2}\,s_{22}^\Re, \sqrt{2}\,s_{22}^\Im\right)}^{\prime}\,,
\\
&&\vec{p}_2=\left(\begin{array}{c} \vec{t}_2\\ \vec{s}_2\end{array}\right)\,.
\end{eqnarray}
Obviously, $\left|\vec{t}_2\right|^2=P_2^{\rm T}$, $\left|\vec{s}_2\right|^2=P_2^{\rm S}$, 
and $\left|\vec{p}_2\right|^2=P_2$ are the rotationally invariant toroidal, spheroidal and 
total VSH powers of degree 2. On the other hand, vectors $\vec{t}_2$ and $\vec{s}_2$ are 
both $\sim N_{5}(0,\vec{I}_{5}\Sigma^2)$ and $\vec{p}_2\sim N_{10}(0,\vec{I}_{10}\Sigma^2)$. 
Here $\vec{I}_k$ is the $k\times k$ identity matrix. Therefore, the corresponding powers are 
taken from the chi-squared distribution with 5 or 10 degrees of freedom: 
$P_2^{\rm X}/\Sigma^2\sim\chi^2_{5}$, $P_2/\Sigma^2\sim\chi^2_{10}$. 
Here, $P_2^{\rm X}$ denotes either the toroidal $P_2^{\rm T}$ or spheroidal $P_2^{\rm S}$ 
quadrupole power. Therefore, the observed VSH powers are random with mathematical 
expectations:
\begin{eqnarray}
\label{EP2X}
&& {\rm E}\left[\,P_2^{\rm X}\,\right]=5\,\Sigma^2\,,
\\
\label{EP2}
&& {\rm E}\left[\,P_2\,\right]=10\,\Sigma^2\,.
\end{eqnarray}

\subsubsection{Response-weighted SGWB energy density}

Generalising Eq.~(\ref{Omega-gw-s-N-d2}) for a continuous distribution of energy density, the response-weighted SGWB energy density can be written as
\begin{eqnarray}
\label{response-weighted-Omegagw-SGWB}
&& {\overline\Omega}_{\rm gw}=\int\limits_{\nu_1\le\nu\le\nu_0}d\ln\nu\,R(\nu)\,\Omega_{gw}(\nu)\,,
\end{eqnarray}
where $\Omega_{\rm gw}(\nu)$ is the SGWB energy density per unit logarithmic frequency 
normalised by the closure energy density of the Universe \citepads{2011PhRvD..83b4024B}. 
The boundaries $\nu_0$ and $\nu_1$ are discussed below. The factor $R(\nu)=d^2(\pi\,\nu\,T)$ 
was already discussed above and describes the response of proper motions derived from 
astrometric observations of duration $T$. This factor represents an important correction to 
the standard formula
used in many previous publications, where the factor $R(\nu)$ is omitted under the integral 
in Eq.~(\ref{response-weighted-Omegagw-SGWB}). Depending on the assumed 
$\Omega_{\rm gw}(\nu)$, the numerical effect of $R(\nu)$ for the integral can be substantial 
and reach a factor of a few in physically relevant cases. For example, for a binary inspiral 
background with $\Omega_{gw}(\nu)\propto \nu^{2/3}$, the ratio ${\overline\Omega}_{\rm gw}$ 
and the corresponding integral without the response weight $R(\nu)$ is below 0.7, with the 
exact value depending on the turnover frequency.

The upper boundary $\nu_0$ for the frequency is not precisely defined. Our model for $R(\nu)$ 
comes from the linear-regression model as in Eq.~(\ref{lin-pm}). That model is a good 
approximation for $\nu$ considerably smaller than $1/T$ but it ignores certain aspects of 
the astrometric solution that become important for $\nu\sim1/T$ and higher. In principle, 
also GWs with $\nu\gtrsim1/T$ have some effect on proper motions even if the effect can 
be expected to be small. Further improvements of the model for the response function 
$R(\nu)$ can be investigated in the future. In this publication, we conservatively write 
$\nu_0\lesssim1/T$. For \gdr4, one has $T = 5.28$\,yr \citep{DR4-DPACP-208}, and 
thus $\nu_0\lesssim6.00$\,nHz.

In principle, proper motions are sensitive to all GW frequencies down to the Hubble 
frequency $\nu_h=h_{70}\times 2.3\times 10^{-18}$\,Hz. However, the standard 
formulas for the astrometric effects from a GW are valid in the so-called distant source 
approximation when the GW wavelength is substantially smaller than the distance from 
the observer to the astrometric sources used in the analysis (see Sects.~II.G and III.E 
of \citetads{2011PhRvD..83b4024B} and Sect.~3 in the Appendix of 
\citetads{2025A&A...695A.172G} for further discussion). For sources at cosmological 
distances this is equivalent to the assumption that the periods of the GW 
$P_{\rm gw}=1/\nu$ are substantially smaller than the lookback times $t_{\rm lb}$ of 
the astrometric sources. In the standard cosmological model, the lookback time can be 
computed from the redshift of a source using standard formulas 
\citep[e.g.,][]{1999astro.ph..5116H}. Some authors relax the original condition and 
set a lower boundary $\nu_1$ in the integral (\ref{response-weighted-Omegagw-SGWB}) 
from the condition that $1/\nu_1$ should be smaller than the lookback time for the first 
redshift quartile. In this way, a significant part of the sources can still be used to constrain 
the GW energy density (\citeads{2018ApJ...861..113D}: \citeads{2023MNRAS.524.3609J}; 
\citeads{2025ApJ...982L..46D}). This sounds reasonable, but it is clear that the observed 
proper motions of quasars are affected also by the GWs of frequencies below this limit, 
even if we cannot compute their effect on the proper motions reliably, using the standard 
approximation for distant sources. Relaxing the distant source approximation makes it 
necessary to analyse the so-called source term in the equations of light propagation 
in the gravitational field of a GW \citepads{2011PhRvD..83b4024B}. The effect of the 
source term does not immediately vanish as soon as the condition $P_{\rm gw}<t_{\rm lb}$ 
is met but start to diminish gradually. A detailed investigation of the lower boundary of 
the GW frequencies is another topic for the future work. Here, we leave the definition of 
$\nu_1\ge\nu_h$ unspecified.

\subsubsection{Upper bound assuming no observational noise}

Statistically, because the individual GWs in the SGWB have random phases, we have 
$h_s^2=h^2/2$ in Eq.~(\ref{energy-vs-overlineP2}). The quasar proper motions therefore
characterise the response-weighted total energy density ${\overline\Omega}_{\rm gw}$ of 
the SGWB (and not only its part related to $h_s$ as in Appendix~\ref{sec-caseA}). As was 
discussed already by \citetads{1997ApJ...485...87G}, Eq.~(\ref{Omega-s-gw-H0-P2}) originally 
derived for a single GW, holds true statistically for the SGWB:
\begin{eqnarray}
\label{omega-5}
&& {\overline\Omega}_{\rm gw}={3\over 5\pi} H_0^{-2}\, {\rm E}\left[\,P_2^{\rm X}\,\right]\,,
\\
\label{omega-10}
&& {\overline\Omega}_{\rm gw}={3\over 10\pi} H_0^{-2}\,{\rm E}\left[\,P_2\,\right]\,.
\end{eqnarray}
\noindent
Dedicated Monte-Carlo simulations using the formulas of Appendix~\ref{sec-caseB},
with a very large number of randomly generated GW parameters, confirm 
Eqs.~(\ref{EP2X})--(\ref{EP2}) and (\ref{omega-5})--(\ref{omega-10}).

Now, from a single measurement of the random variables $P_2^{\rm T}$, $P_2^{\rm S}$, 
and their sum $P_2$, we need to calculate a 95\% confidence upper limit of $\Sigma^2$ 
and hence of the mathematical expectations ${\rm E}\bigl[\,P_2^{\rm X}\,\bigr]$, and 
${\rm E}\left[\,P_2\,\right]$ that can be used in Eqs.~(\ref{omega-5})--(\ref{omega-10}) 
to compute a 95\% confidence upper limit of ${\overline\Omega}_{\rm gw}$. We consider 
here the hypothetical case when the quadrupole VSH coefficients are measured exactly. 
The realistic case including observational noise is discussed in 
Appendix~\ref{sec-cosmic-variance-upper}. In the absence of observational noise, the 
strictest upper estimate of $\Sigma^2$ is obtained from the known distribution of 
$P_2/\Sigma^2\sim\chi^2_{10}$, where $\chi^2_k$ is the chi-squared distribution with 
$k$ degrees of freedom. Then
\begin{equation}
\label{PR-Sigma2-P2}
\Pr_{\Sigma^2}\left(\,\Sigma^2\le {\left(k_{10,\,0.05}\right)}^{-1}\,P_2\,\right)=0.95\,,
\end{equation}
where $k_{10,\,0.05}=F_{10}^{-1}(0.05)$ and $F_k^{-1}(x)$ is the inverse cumulative distribution function of the
chi-squared distribution with $k$ degrees of freedom with
$k_{10, 0.05}\simeq 3.9403$. In the following, we use In the following we will use the shorter no-
tation $k_{k,p}=F_{10}^{-1}(p)$.
Using this and Eq.~(\ref{EP2}) in Eq.~(\ref{omega-10}), one finally gets the 95\% confidence upper limit of ${\overline\Omega}_{\rm gw}$ that considers no observational noise but takes the cosmic variance into account  
\begin{equation}
\label{Omega-gw-estimate}
{\overline\Omega}_{\rm gw} \le {3\over 10\pi} H_0^{-2}\, {10\over k_{10,\,0.05}}\, P_2\,
\end{equation}
\noindent
or, numerically,
\begin{equation}
\label{Omega-gw-estimate-num}
h_{70}^2\,{\overline\Omega}_{\rm gw} \le 0.00111145\, {P_2\over 1\,\mu{\rm as}^2\,{\rm yr}^{-2}}\,.
\end{equation}
\noindent
We note that the estimate in Eq.~(\ref{Omega-gw-estimate}) is a factor 
$10/k_{10,\,0.05}\simeq 2.53788$ less tight than the standard formula valid for a 
single GW as, for example, in Eq.~(\ref{omega-s-0.00043}). This is solely the consequence 
of the cosmic variance. Presumably, Eq.~(\ref{Omega-gw-estimate}) was used by 
\citetads{1997ApJ...485...87G} 
(their reference value was $H_0=100$\,km\,s$^{-1}$\,Mpc$^{-1}$), 
together with an unbiased estimate of $P_2$ (as in our
Eqs.~\ref{hat-P-l-t}--\ref{hat-P-l-s}) derived from the fitted quadrupole VSH coefficients 
and standard errors in their Table~2.

\section{Statistical inference accounting for observational noise}
\label{sect-noise}

We consider the case when the quadrupole VSH coefficients of the quasar proper motions 
are obtained from observations using a standard LSQ fit. The estimates of the VSH coefficients 
$\hat{\vec{p}}_2$ are assumed to be randomly drawn from a 10-dimensional Gaussian 
distribution: $\hat{\vec{p}}_2\sim N_{10}(\vec{p}_2,\vec{C}_{p})$, where $\vec{p}_2$ is 
the vector of (unknown) true values of the coefficients and $\vec{C}$ is the covariance matrix 
from the LSQ solution. Analogously for the toroidal and spheroidal coefficients, one has 
$\hat{\vec{t}}_2\sim N_5(\vec{t}_2,\vec{C}_{\rm T})$ and 
$\hat{\vec{s}}_2\sim N_5(\vec{s}_2,\vec{C}_{\rm S})$, with covariance matrices 
$\vec{C}_{\rm T}$ and $\vec{C}_{\rm S}$ which are the corresponding parts of 
$\vec{C}_p$.
We need two different statistical constructs to deal with the real data.

\subsection{Single GW}
\label{sec-QeigQell}

In the simplest case of a single GW, Eq.~(\ref{omega-s-0.00043}) gives an estimate of the 
response-weighted partial energy density ${\overline\Omega}^s_{\rm gw}$ defined by 
Eqs.~(\ref{Omega-gw-s}) and (\ref{overline-Omega-s}). Measurement noise adds uncertainty 
to the measured quadrupole powers. In this situation it is natural to give a 95\% confidence 
upper limit for the corresponding true values. In this study, we prefer to use the frequentist 
interpretation of the one-sided confidence limit. Computing an exact 95\% confidence upper 
limit for an arbitrary covariance matrix is expensive: it involves a Neyman confidence-set 
construction by solving a complex multi-dimensional optimisation problem for the 
generalised noncentral chi-squared distribution with 5 or 10 degrees of freedom 
(\citealt{Cowan1998}; \citeads{1998PhRvD..57.3873F}). We prefer to use two 
conservative 95\% confidence upper limits, which however are easy to compute.

Consider a generic $k$-dimensional true parameter vector $\vec{x}$, its LSQ estimate 
$\hat{\vec{x}}$ with covariance matrix $\vec{C}$. Assuming Gaussian noise, from 
$\hat{\vec{x}}\sim N_k(\vec{x},\vec{C}\tsp)$ it follows that 
${(\hat{\vec{x}}-\vec{x})}^\prime \vec{C}^{-1} {(\hat{\vec{x}}-\vec{x})} \sim \chi_k^2$, 
so that the $k$-dimensional 95\% confidence ellipse
\begin{equation}
\label{A-0.95}  
{\cal A}_{0.95}(\hat{\vec{x}},\vec{C}\tsp)=
\left\{\vec{z}\in\mathbb R^k:
{(\hat{\vec{x}}-\vec{z})}^\prime \vec{C}^{-1} {(\hat{\vec{x}}-\vec{z})} \le r_{k, 0.95} \right\}\,,
\end{equation}
with $r_{k, 0.95}=F_k^{-1}(0.95)$ has 95\% coverage for \vec{x}. 
(As before, $F_k^{-1}(x)$ is the inverse cumulative distribution function of the
chi-squared distribution with $k$ degrees of freedom.)
Defining
\begin{equation}
\label{Q-ell-def}
{\cal Q}_{\rm ell}(\hat{\vec{x}},\vec{C}\tsp)=\max_{\vec{z}\in {\cal A}_{0.95}} \|z\|^2\,,
\end{equation}
we have for any $\vec{x}$
\begin{equation}
\Pr_{\vec{x}}\left(\,\left|\vec{x}\right|^2 \le {\cal Q}_{\rm ell}(\hat{\vec{x}},\vec{C}\tsp)\,\right)\ge 0.95\,.
\end{equation}
It is easy to see that the maximum in Eq.~(\ref{Q-ell-def}) is reached on the boundary of the 
ellipse. Finding ${\cal Q}_{\rm ell}$ can therefore be converted into a one-dimensional 
problem that is easily solved numerically. Typically, ${\cal Q}_{\rm ell}$ gives a quite 
conservative upper limit, in the sense that the actual coverage is likely to be (much) higher 
than 95\%.

Another approach is to consider the (unknown) true unit vector 
$\vec{u}=\vec{x}/|\vec{x}|$ (here we must first assume $|\vec{x}|>0$) and 
the random scalar $Y=\vec{u}^\prime\hat{\vec{x}}$. From 
$\hat{\vec{x}}\sim N_k(\vec{x},\vec{C}\tsp)$ it follows that 
$Y\sim N_k(|\vec{x}|,\vec{u}^\prime\vec{C}\vec{u})$. Therefore, 
$\Pr\bigl(\,|\vec{x}|\le Y+\Phi^{-1}(0.95)\,\bigl(\vec{u}^\prime\vec{C}\vec{u}\bigr)^{1/2}\bigr)=0.95$, 
where $\Phi$ is the cumulative distribution function of the standard normal 
distribution, with $\Phi^{-1}(0.95)\simeq 1.644854$. For any $\vec{u}$ one has 
$Y\le\left|\hat{\vec{x}}\right|$ and $\vec{u}^\prime\,\vec{C}\,\vec{u}\le\lambda_{\rm max}$, 
where $\lambda_{\rm max}$ is the largest eigenvalue of the matrix $\vec{C}$. Thus, if we define
\begin{eqnarray}
\label{Q-eig-def}
&&{\cal Q}_{\rm eig}(\hat{\vec{x}},\vec{C}\tsp)=\left(\left|\,\hat{\vec{x}}\,\right|+\Phi^{-1}(0.95)\sqrt{\lambda_{\rm max}}\,\right)^2\,,
\end{eqnarray}
we have for any $\vec{x}$
\begin{eqnarray}
&&\Pr_{\vec{x}}\left(\,\left|\vec{x}\right|^2 \le {\cal Q}_{\rm eig}(\hat{\vec{x}},\vec{C}\tsp)\,\right)\ge 0.95\,.
\end{eqnarray}
Obviously, this inequality holds also for $\left|\vec{x}\right|=0$.

The 95\% confidence ellipse given by Eq.~(\ref{A-0.95}) encompasses a circle of radius 
$\sqrt{r_{k, 0.95}\lambda_{\rm min}}$ centred on $\hat{\vec{x}}$, where $\lambda_{\rm min}$
is the minimal eigenvalue of $\vec{C}$. Therefore,
$Q_{\rm ell}\ge{\bigl(|\hat{\vec{x}}|+\sqrt{r_{k, 0.95}\lambda_{\rm min}}\,\bigr)}^2$. 
Comparing with Eq.~(\ref{Q-eig-def}), it is seen that 
$Q_{\rm eig}\le Q_{\rm ell}$ if $\kappa\le q_k = r_{k, 0.95}/\bigl(\Phi^{-1}(0.95)\bigr)^2$,
where $\kappa=\lambda_{\rm max}/\lambda_{\rm min}$ is the (spectral) condition number of 
$\vec{C}$. Therefore, if $\kappa$ satisfies the condition above, $Q_{\rm eig}$ gives a tighter 
upper bound than $Q_{\rm ell}$. The ratio $q_k$ amounts to 4.09 and 6.77 for
$k=5$ and $k=10$, respectively.

In our case, the covariance matrix $\vec{C}$ results from an LSQ fit of the quadrupole VSH coefficients using a large set of data points described in Sect.~\ref{sect-selection}. It is natural to expect that the condition number $\kappa(\vec{C})$ is small. One can directly see that the condition $\kappa(\vec{C})\le q_k$ is true for the matrix in Table~\ref{tab:quadrupoleCoefficients}. We will, therefore, use $Q_{\rm eig}$ for the statistical inference in Sect.~\ref{sect-gw}.

As discussed in Sect.~\ref{sec-caseA} for a single GW, $P^{\rm T}_2=P^{\rm S}_2=P_2/2$, 
so the corresponding upper bounds can be computed separately using vectors 
$\vec{t}_2$, $\vec{s}_2$, and $\vec{p}_2$ and the minimal value can be used as a final 
upper bound. This upper bound is still conservative and could be improved, but typically 
only by a modest factor.

The quadrupole powers $P_2^{\rm T}$, $P_2^{\rm S}$, and $P_2$ computed with any realistic 
astrometric catalogue reflect some systematic errors together with a possible real GW. 
This aspect is also covered by the upper estimates discussed above: they give a 95\% confidence 
upper limit for the response-weighted partial energy density of the GW under the assumption 
that the quadrupole power used for the estimate is caused exclusively by a GW.

\subsection{Stochastic GW background}
\label{sec-cosmic-variance-upper}

Eqs.~(\ref{Omega-gw-estimate}) and (\ref{Omega-gw-estimate-num}) give an answer for the 
response-weighted energy density of the SGWB under the condition that the VSH power $P_2$ 
is known exactly. In reality we get some measured VSH coefficients from a LSQ fit together with 
their covariance matrix. A suitable statistical procedure should take into account both the 
measurement covariance $\vec{C}$ and the additional cosmic variance $\vec{I}_k\Sigma^2$ 
discussed in Appendix~\ref{sect-caseC-SGWB}. Thus, a model for the generic $k$-dimensional 
parameter vector $\vec{x}$ is $\hat{\vec{x}}\sim N_k(\vec{x},\vec{C}+\Sigma^2\,\vec{I}_k)$, 
which contains two unknown constant parameters, $\vec{x}$ and $\Sigma^2$, while 
$\hat{\vec{x}}$ and $\vec{C}$ are given. The goal is to give a 95\% confidence upper limit 
of $\Sigma^2$. If the measured VSH parameters are only caused by the observational noise 
and the SGWB, the true values $\vec{x}$ should be zero. However, systematic errors in proper 
motions cannot be excluded and also certainly exist in the \gdr4 data. Therefore, we look 
for a function ${\cal U}={\cal U}(\vec{x},\vec{C}\tsp)$ such that 
\begin{equation}
\label{Pr-U}
\Pr_{\vec{x},\,\Sigma^2}\left(\,\Sigma^2 \le {\cal U}\,\right)\ge 0.95\,.  
\end{equation}
for any $\vec{x}\in{\mathbb R}^k$ and any $\Sigma^2\ge0$. Here the probability refers to 
repeated measurements, in which both $\vec{x}$ and $\Sigma^2$ are held fixed. Some 
partial and related results can be found in the literature (e.g. \citealt{DasGuptaPortnoy2024}; 
\citealt{2017LRR....20....2R}; \citeads{1998PhRvD..57.3873F}). In some limits the problem 
becomes relatively simple (e.g.\ no observational noise, $\vec{C}=0$). We were however not
able to find in the literature a treatment of the general case. 

We first consider $\vec{x}=0$. In the context of the SGWB, this corresponds to the situation 
that the astrometric solution has no systematic errors, but only Gaussian zero-mean observational 
noise. The true value $\vec{x}$ then corresponds to the ensemble mean of the VSH coefficients 
that indeed vanishes. From $\hat{\vec{x}}\sim N_k(0,\vec{C}+\vec{I}_k\Sigma^2)$, for any 
candidate value $u$ for $\Sigma^2$, we define
\begin{equation}
T(u)=\hat{\vec{x}}^\prime {\left(\vec{C}+\vec{I}_k u\right)}^{-1} \hat{\vec{x}}\,.
\end{equation}
Consider the eigenvalue decomposition $\vec{C}=\vec{Q}\,\vec{\Lambda}\,\vec{Q}^\prime$, 
where $\vec{\Lambda}={\rm diag}(\lambda_1,\lambda_2,\dots,\lambda_k)$, $\lambda_i>0$ 
are the eigenvalues of $\vec{C}$ and $\vec{Q}$ the orthogonal matrix whose columns are 
the orthonormal eigenvectors of $\vec{C}$. Then the eigenvalue decomposition of the full 
covariance matrix reads $\vec{C}+\vec{I}_ku=\vec{Q}\,\vec{\Lambda}_u\,\vec{Q}^\prime$ 
with $\vec{\Lambda}_u={\rm diag}(\lambda_1+u,\lambda_2+u,\dots,\lambda_k+u)$. 
Introducing $\vec{y}=\vec{Q}^\prime\hat{\vec{x}}$, we have
\begin{equation}
T(u)=\vec{y}^\prime\,\vec{\Lambda}_u^{-1}\,\vec{y}=\sum_{i=1}^k\frac{y_i^2}{\lambda_i+u}\,.
\end{equation}
For any fixed observation $|\hat{\vec{x}}|>0$ we have $|\vec{y}|>0$ and $T(u)$ is obviously 
a strictly decreasing function of $u\ge0$.

At the true variance $u=\Sigma^2$, $T(\Sigma^2)\sim\chi_k^2$ and consequently 
$\Pr\limits_{\Sigma^2}(\tsp{}T(\Sigma^2)\ge r_{k,\,0.05})=0.95$, where 
$r_{k,\,0.05}=F_k^{-1}(0.05)$. It only remains to express 
$T(\Sigma^2)\ge r_{k,\,0.05}$ as a restriction on $\Sigma^2$. 
For this we need to find the largest $u\ge0$ for which $T(u)\ge r_{k,\,0.05}$. 
Two cases should be considered:
\begin{itemize}
\item 
If $T(0)\le r_{k,\,0.05}$, the observed vector $\hat{\vec{x}}$ is already small for its covariance 
$\vec{C}$. In this case we put ${\cal U}=0$ and state that the one-sided 95\% confidence upper 
limit for $\Sigma^2$ is zero. 
\item
If $T(0)>r_{k,\,0.05}$, since $T(u)$ is strictly decreasing, it crosses the level $r_{k,\,0.05}>0$ 
exactly once at some $u=u^*$ for which $T(u^*)=r_{k,\,0.05}$.
Hence the candidate values $u$ satisfying $T(u)\ge r_{k,\,0.05}$ are exactly $0\le u\le u^*$. 
In particular, for the true variance we have $T(\Sigma^2)\ge r_{k,\,0.05}$, which is equivalent 
to $\Sigma^2\le u^*$. Therefore, the upper boundary in Eq.~(\ref{Pr-U}) is ${\cal U}=u^*$,
where $T(u^*)=r_{k,\,0.05}$. 
\end{itemize}
The equation $T(u^*)=r_{k,\,0.05}$ has exactly one positive solution (since $r_{k,\,0.05}>0$, 
$T(u)$ is a strictly decreasing function of $u$, and $\lim\limits_{u\to\infty}T(u)=0$). 
The solution $u^*$ can be bracketed by 
$0 < u^* \le u_{\rm up}=|\vec{y}|^2/r_{k,\,0.05}=|\hat{\vec{x}}|^2/r_{k,\,0.05}$ 
and found by any numerical root-finding method (e.g.\ bisection).

If some unknown systematic errors are present and $\vec{x}\neq0$, the same estimate 
${\cal U}(\hat{\vec{x}},\vec{C}\tsp)=u^*$ still satisfies Eq.~(\ref{Pr-U}). This is so because
a fixed systematic offset $\vec{x}\neq0$ decreases the probability of obtaining a small value 
of $T(u)$. Since $\hat{\vec{x}}\sim N_k(\vec{x},\vec{C}+\vec{I}_k\Sigma^2\tsp)$ at the true 
variance $u=\Sigma^2$, $T(\Sigma^2)\sim\chi_k'^2(\lambda)$, where $\chi_k'^2(\lambda)$ 
is the noncentral $k$-dimensional chi-squared distribution with noncentrality parameter 
$\lambda=\vec{x}^\prime {\bigl(\vec{C}+\vec{I}_k\Sigma^2\bigr)}^{-1}\vec{x}>0$. 
The noncentral chi-squared distribution $\chi_k'^2(\lambda)$ is stochastically increasing 
in its noncentrality parameter (that is, increasing the noncentrality parameter $\lambda$ 
makes larger values more probable). Consequently, 
$\Pr\limits_{\vec{x},\,\Sigma^2}(T(\Sigma^2)<r_{k,\,0.05})\le 0.05$ for any $\vec{x}$ 
(while the equality here is reached for $\vec{x}=0$ since in this case $\lambda=0$ and, 
therefore, $T(\Sigma^2)\sim\chi_k^2$). Since $T(u)$ is decreasing, the upper bound 
${\cal U}$ is smaller than the true variance $\Sigma^2>0$ if and only if 
$T(\Sigma^2)<r_{k,\,0.05}$: 
$\Pr\limits_{\vec{x},\,\Sigma^2}({\cal U}<\Sigma^2)=\Pr\limits_{\vec{x},\,\Sigma^2}
(T(\Sigma^2)<T({\cal U})=r_{k,\,0.05})\le 0.05\,.$ 
Hence, Eq.~(\ref{Pr-U}) with ${\cal U}(\hat{\vec{x}},\vec{C}\tsp)=u^*$ holds true also for 
arbitrary $\vec{x}$. Clearly, that the upper estimate ${\cal U}=u^*$ becomes increasingly 
conservative when $|\vec{x}|$ increases. 

We note that for $\vec{C}=0$ and $\vec{x}=0$, one has 
${\cal U}={|\hat{\vec{x}}|}^2/r_{k,\,0.05}$ in agreement with Eq.~(\ref{PR-Sigma2-P2}), 
where we consider $\vec{x}=\vec{p}_2$ with $k=10$ and $|\hat{\vec{x}}|^2=P_2$.

The upper estimate ${\cal U}$ can be calculated directly for the 10-dimensional vector 
$\vec{p}_2$ of the quadrupole VSH coefficients. One can also compute the upper estimates 
separately for two 5-dimensional vectors $\vec{t}_2$ and $\vec{s}_2$ and combine the 
estimates via the Bonferroni inequality into a single combined upper estimate. However, 
for our particular case of \gdr4 data, this does not bring any improvements and we omit 
further discussion here.
 
\end{appendix}

\end{document}